\documentclass[12pt,twoside,english]{article}
\usepackage[T1]{fontenc}
\usepackage{amsmath}
\usepackage{amssymb}
\usepackage{stmaryrd}
\usepackage{graphicx}

\makeatletter

\providecommand{\tabularnewline}{\\}

\newcommand{\lyxaddress}[1]{
	\par {\raggedright #1
	\vspace{1.4em}
	\noindent\par}
}

\usepackage{a4wide}
\usepackage{graphicx}
\usepackage{fancyhdr}
\usepackage{amsmath}
\usepackage{subfigure}
\usepackage{setspace}
\usepackage{xcolor}
\usepackage{lmodern} 
\usepackage{verbatim} 
\usepackage{siunitx}
\usepackage[colorlinks=true, linkcolor=blue, urlcolor=blue, citecolor=blue]{hyperref}
\usepackage{nicefrac}
\numberwithin{equation}{section}

\newcommand{\vek}[1]{\mathchoice{\displaystyle\boldsymbol#1}
{\textstyle\boldsymbol#1}{\scriptstyle\boldsymbol#1}
{\scriptscriptstyle\boldsymbol#1}}
\newcommand{\mat}[1]{\mathchoice{\displaystyle\mathbf#1}
{\textstyle\mathbf#1}{\scriptstyle\mathbf#1}
{\scriptscriptstyle\mathbf#1}}

\newcommand{\ManUndef}{\vek \Gamma_{\!\!\vek X}^{ij}}
\newcommand{\ManDef}{\vek \Gamma_{\!\!\vek x}^{ij}}

\newcommand{\ShapeFcts}{B_{i}}
\newcommand{\ManIJ}{\vek \Gamma_{\!i\!j}}
\newcommand{\ManIJAB}{\Gamma_{\!i\!j}^{ab}}

\newcommand{\DivOmega}{\mathrm{Div}_{\Omega}} 
\newcommand{\divOmega}{\mathrm{div}_{\Omega}} 
\newcommand{\DivGammaIJ}{\mathrm{Div}_{\ManIJ}} 
\newcommand{\divGammaIJ}{\mathrm{div}_{\ManIJ}} 
\newcommand{\GradOmega}{\mathrm{Grad}_{\Omega}} 
\newcommand{\gradOmega}{\mathrm{grad}_{\Omega}} 
\newcommand{\GradGammaIJ}{\mathrm{Grad}_{\ManIJ}} 
\newcommand{\gradGammaIJ}{\mathrm{grad}_{\ManIJ}} 
\newcommand{\GradGammaDirIJ}{\mathrm{Grad}^{\mathrm{dir}}_{\ManIJ}} 
\newcommand{\gradGammaDirIJ}{\mathrm{grad}^{\mathrm{dir}}_{\ManIJ}} 
\newcommand{\GradGammaCovIJ}{\mathrm{Grad}^{\mathrm{cov}}_{\ManIJ}} 
\newcommand{\gradGammaCovIJ}{\mathrm{grad}^{\mathrm{cov}}_{\ManIJ}} 

\newcommand{\ScalProd}{\boldsymbol{\cdot}} 
\newcommand{\ScalProdMat}{\boldsymbol{:}} 

\newcommand{\epsLength}{\varepsilon_{\vek\Gamma_{\!\vek x}}}
\newcommand{\epsEnergy}{\varepsilon_{\Pi}}
\newcommand{\epsRes}{\varepsilon_{\mathrm{res}}}

\newcommand{\MPa}{\si{\mega\pascal}}
\newcommand{\MNm}{\si{\mega\joule}} 

\makeatother

\usepackage{babel}
\begin{document}
\title{A General Theory for Continuously Embedded Fibers in Hyperelastic
Materials based on Level Sets}
\author{T.P. Fries}
\maketitle

\lyxaddress{\begin{center}
Institute of Structural Analysis\\
Graz University of Technology\\
Lessingstr. 25/II, 8010 Graz, Austria\\
\texttt{www.ifb.tugraz.at}\\
\texttt{fries@tugraz.at}
\end{center}}
\begin{abstract}
We propose a new concept for the continuous embedding of multiple
fiber families within three-dimensional solids undergoing large deformations.
Each fiber family is represented implicitly by a pair of level-set
functions that defines the geometry and provides the differential
operators required to formulate the fiber mechanics. Both bulk and
fibers are modeled as hyperelastic, with each fiber family featuring
independent constitutive parameters. Mechanical quantities such as
stress and strain tensors are defined for the bulk and for each fiber
family, and the coupled problem is formulated in strong and weak form,
suitable for tailored finite element analyses. Numerical studies show
the relationship between discrete and continuous fiber embeddings
and verify optimal convergence rates. The method accommodates a wide
spectrum of anisotropic materials with embedded fibers, including
fiber-reinforced composites, biomaterials, and textiles.

\end{abstract}
\newpage\tableofcontents{}\newpage{}

\section{Introduction\label{X_Introduction}}

Three-dimensional continua with embedded fibers are an important class
of materials with anisotropic mechanical behaviour; there exists a
vast body of literature covering the mechanical modeling. Applications
are fiber-reinforced composites \cite{Clyne_2019a,Chawla_2019a},
biomaterials \cite{Gasser_2006a,Holzapfel_2000b,Holzapfel_2025a},
and textiles \cite{Paul_2019a,Madeo_2016a} among many others. Important
aspects of the modeling are related to the \emph{geometry} and \emph{mechanics}
of the fibers and the embedding bulk material (sometimes called matrix
material or ground substance), and the \emph{numerical methods} for
the analysis. Related to geometrical aspects, one may distinguish
\begin{itemize}
\item discrete \cite{Bauer_2017a,Sky_2024a} or continuous \cite{Boisse_2008a,Gasser_2006a,Madeo_2016a}
fiber embeddings, the latter often referred to as fiber families,
\item straight or curved fibers with constant or varying density; for woven
materials, it is common to use two orthogonal, often straight, fiber
families \cite{Boisse_2008a,Klarbring_2017a,Schulte_2020a},
\item the dimensionality of the embedding bulk solids which may be two-dimensional
flat or curved (membranes \cite{Klarbring_2017a}, shells \cite{Duong_2022a,Duong_2022b,Steinbrecher_2025a,Bauer_2017a}),
or three-dimensional; in addition, there may also be staggered layers
of different bulk solids with individual fiber embeddings \cite{Chiaia_2025a,Holzapfel_2025a}.
\end{itemize}
Concerning the mechanical modeling, one may consider
\begin{itemize}
\item (hyper)elastic \cite{Gasser_2006a}, viscoelastic \cite{Holzapfel_2001a},
plastic \cite{Kerfriden_2020a} material behaviour of the fibers,
\item bending and torsion of the fibers opposed to only stretching \cite{Steigmann_2012a,Steigmann_2015a,Steinbrecher_2020a},
\item fiber contributions only in tension opposed to also compression \cite{Holzapfel_2015a},
\item contact, friction, or pull-out of the fibers,
\item disperse fiber models \cite{Gasser_2006a,Holzapfel_2015a}, where
selected directions for the fibers are given, however, in all other
directions, there is also a noticeable contribution of the fibers
to the overall, coupled behaviour of the fiber-reinforced bulk material,
\item infinitesimal versus finite deformations/strains of the fibers and
bulk solid, related to geometrically (non-)linear models,
\item models in the frame of Cosserat theory \cite{Sky_2024a,Steinbrecher_2022a}.
\end{itemize}
With respect to the numerical methods used for the approximations
of the coupled fiber-bulk models, major aspects are
\begin{itemize}
\item the employed test and trial functions, e.g., resulting from classical
finite elements (linear or higher-order), isogeometric analysis \cite{Bauer_2017a,Duong_2022b,Schulte_2020a},
or other methods.
\item the (non-)linearity of the mechanical model, resulting into the need
for iterative solution methods (Newton-Raphson) or not.
\item variants to enforce the coupling, e.g., conformal meshing versus fictitious
domain methods \cite{Sky_2024a,Kerfriden_2020a,Steinbrecher_2020a,Steinbrecher_2022a}
for discrete fibers.
\end{itemize}
Within this spectrum of topics related to fibers, the present work
focuses on the embedding of \emph{arbitrarily curved} fiber families
\emph{with varying density} into three-dimensional bulk solids, undergoing
large deformations. Then, the fibers are one-dimensional, possibly
curved manifolds in three spatial dimensions, hence, featuring co-dimension
\emph{two}. It is therefore possible to geometrically define a fiber
family based on pairs of level-set functions such that \emph{intersections}
of isosurfaces are implicit representations of the embedded fibers.
For the mechanical modeling of the fibers, based on the level-set
functions, tangential differential operators (such as gradients and
divergence) are defined, from which mechanical quantities such as
stress and strain tensors are derived. The fiber models are then coupled
to classical models \cite{Holzapfel_2000a,Wriggers_2008a} of the
otherwise isotropic and homogeneous bulk material, resulting in a
coupled, anisotropic behaviour. Herein, the coupled model is formulated
in a finite deformation framework, both fibers and bulk are hyperelastic
and undergo large displacements.

The present work builds on a number of preliminary works from our
group. Starting point is the formulation of mechanical models on curved
manifolds, such as membranes and shells, based on the Tangential Differential
Calculus (TDC) \cite{Delfour_2011a,Hansbo_2014a,Hansbo_2015a}---without
the need for curvilinear coordinates and Christoffel symbols, being
at the core of \emph{classical} differential calculus \cite{Bischoff_2017a,Calladine_1983a,Ciarlet_1997a,Chapelle_2011a,Ibrahimbegovic_1993a}.
The resulting TDC-based models are applicable to explicitly and implicitly
defined geometries, see \cite{Schoellhammer_2019b,Neumeyer_2026b}
for shells and \cite{Fries_2020a} for ropes and membranes. Corresponding
fictitious domain methods for these applications, often labeled Cut
FEM \cite{Burman_2014a,Burman_2010a,Burman_2012a} or Trace FEM \cite{Olshanskii_2017a,Reusken_2015a,Grande_2018a},
with implicit geometry definitions are proposed in \cite{Schoellhammer_2020a,Fries_2021a}.
The next major step was the extension of the mechanical models towards
the simultaneous analysis of mechanical models on \emph{all} curved
level sets over a geometric bulk domain, see \cite{Fries_2023a,Fries_2023b,Kaiser_2023a}
for membranes and \cite{Kaiser_2022a,Kaiser_2024a,Kaiser_2024b,Neumeyer_2026b}
for curved, shear-rigid or shear-deformable beams and shells, respectively.
In parallel, similar developments have been made in transport and
incompressible flow models on curved level sets \cite{Fries_2018a,Fries_2024a,Kaiser_2025a,Kaiser_2027a},
inspired by \cite{Adalsteinsson_2003a,Dziuk_2008a,Dziuk_2008b}. Recently,
steps have been made towards coupling the mechanical models on the
curved manifolds to the mechanical behaviour of some material in the
bulk domain (which before served geometric purposes only): For curved,
hyperelastic membranes, fibers are embedded in \cite{Kaiser_2027b},
and a first conceptual attempt was already proposed in a flat, two-dimensional
plate in \cite{Fries_2023a}. In those works, the embedding solid
was \emph{two}-dimensional, therefore, the embedded fibers featured
only a co-dimension of one and were implied by \emph{one} level-set
function.

Instead, the present work extends this direction towards embedded
fibers in \emph{three}-dimensional solids, which is relevant and original
because the fibers have co-dimension \emph{two} in this setup, leading
to a substantially different approach in the geometric and mechanical
definitions. It is the first work were \emph{pairs} of level-set functions
geometrically imply and mechanically model embedded fiber families
coupled to a bulk solid. The advantages of the present approach are
(i) the geometry of the fiber families is very general and naturally
allows for varying curvature and density (opposed to many approaches
that rely on straight fiber geometries or those defined via unit vector
fields), (ii) finite deformations are enabled, based on a very consistent
and formally elegant description of the mechanical quantities related
to the fibers and bulk, (iii) the generality of the material modeling,
naturally enabling all types of hyperelastic models, (iv) the fact
that classical higher-order finite elements naturally apply to the
proposed framework and optimal convergence rates are confirmed. 
Another advantage is that fibers via intersections of isosurfaces are easily identified and plotted, possibly with their respective mechanical properties (e.g., Cauchy stress), whereas fibers defined via given (unit) vector fields require some streamline generation to explicitely identify selected fibers which is hardly ever done.

The paper is organized as follows: Section \ref{X_Preliminaries}
outlines the concept for implying embedded fiber families based on
two level-set functions each. The definition of the geometries and
associated differential operators with respect to the one-dimensional,
curved manifolds is given. The mechanical modeling in a finite deformation
setting is outlined in Section \ref{X_MechanicalModel}. Mechanical
quantities such as deformation gradients, Cauchy-Green tensors, strain
energy functions, various stress and strain tensors are formulated
for the fibers and the bulk material. The respective models are then
coupled in Section \ref{X_CoupledModelAndWeakForm} to describe the
mechanical behaviour of hyperelastic solids with embedded fibers.
They are defined in strong and weak formulations, suitable for finite
element implementations. Numerical results are presented in Section
\ref{X_NumericalResults}. The relationship between discrete and continuous
fiber embeddings is outlined and optimal convergence rates are achieved
in different settings. Also, it is confirmed that in the \emph{absence}
of a bulk material, the fiber model is suitable to simultaneously
capture the decoupled, individual mechanical response of all fibers
in the fiber family at once. Finally, outlook and conclusions are
provided in Section \ref{X_Conclusions}.

\section{Implicit definition of fiber families\label{X_Preliminaries}}

The main goal is to embed continuous fiber families into (otherwise,
homogeneous and isotropic) bulk continua. First, the implicit geometric
definition of the fiber families via level-set functions is outlined.
Then, differential operators with respect to the embedded fibers,
as needed for the mechanical modeling in Section \ref{X_MechanicalModel},
are introduced. Furthermore, some general integral theorems are given
as later needed for the weak form of the mechanical model in Section
\ref{X_CoupledModelAndWeakForm}.

\subsection{Implicit geometry definition of fiber families\label{XX_BulkDomainsAndLevelSets}}

\begin{figure}
\centering

\subfigure[$\Omega$ and level sets of $\phi_1$]{\includegraphics[width=0.26\textwidth]{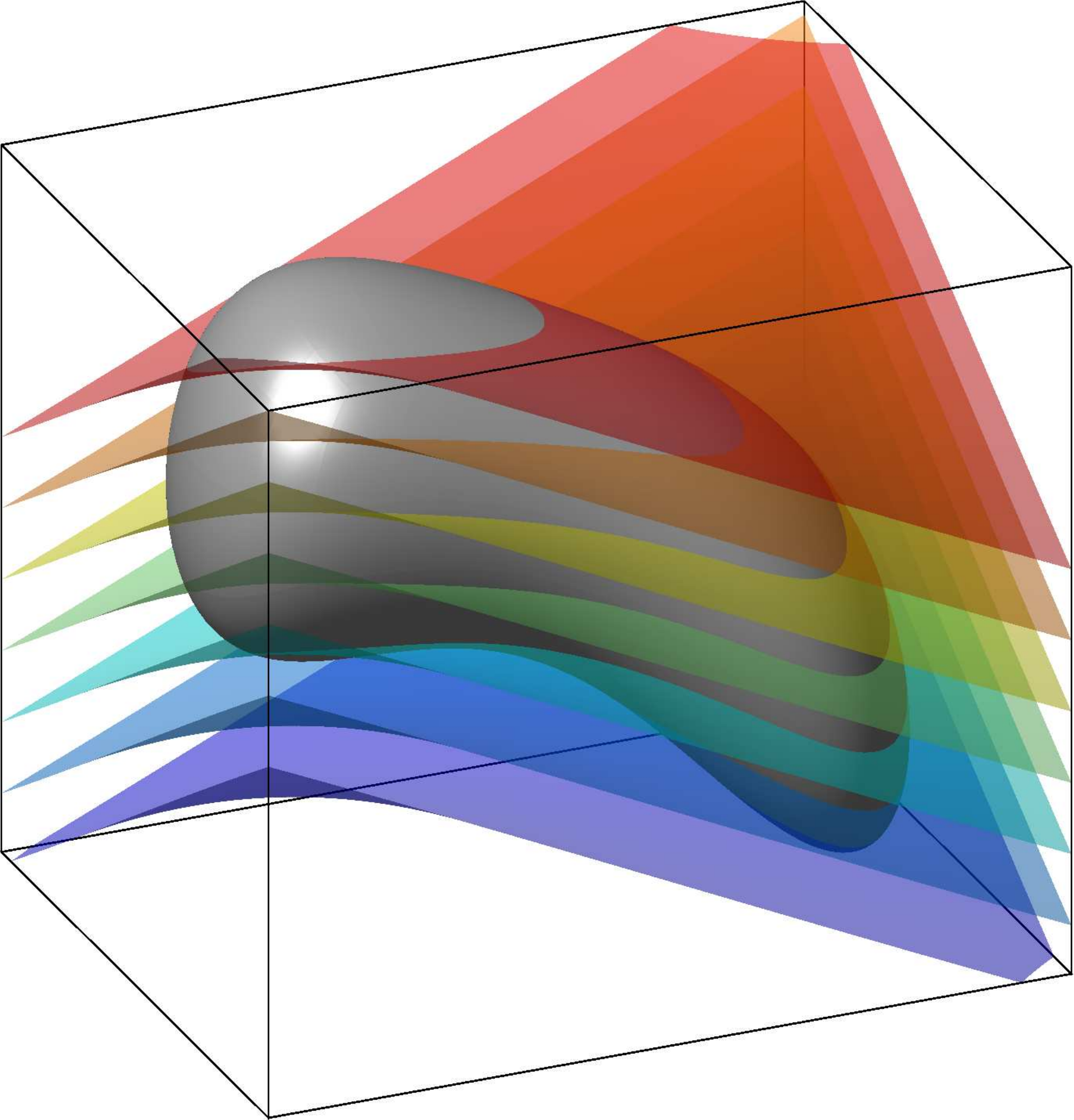}}\qquad\subfigure[$\Omega$ and level sets of $\phi_2$]{\includegraphics[width=0.26\textwidth]{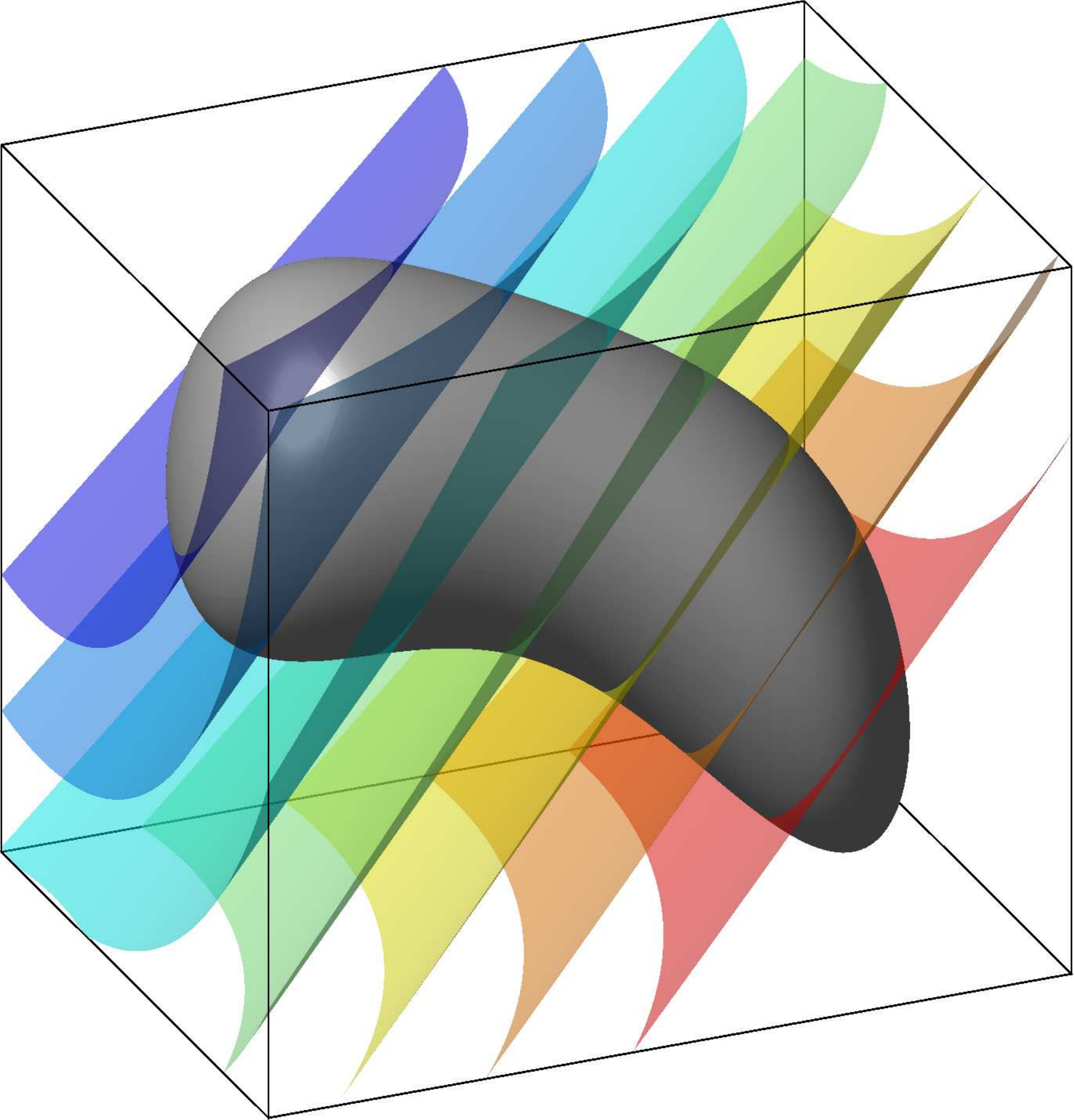}}

\subfigure[level sets of $\phi_1$ inside $\Omega$]{\includegraphics[width=0.26\textwidth]{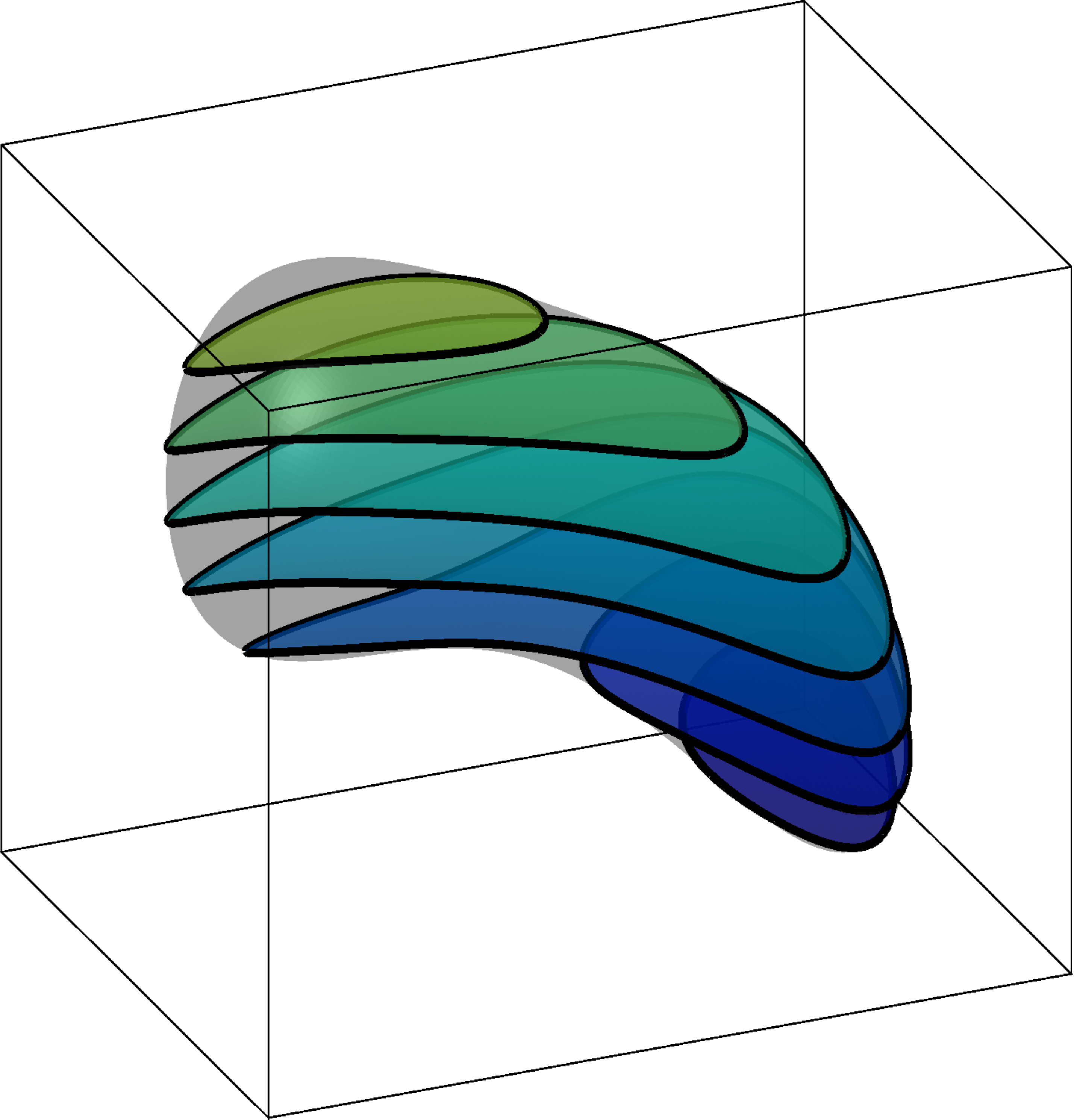}}\qquad\subfigure[level sets of $\phi_2$ inside $\Omega$]{\includegraphics[width=0.26\textwidth]{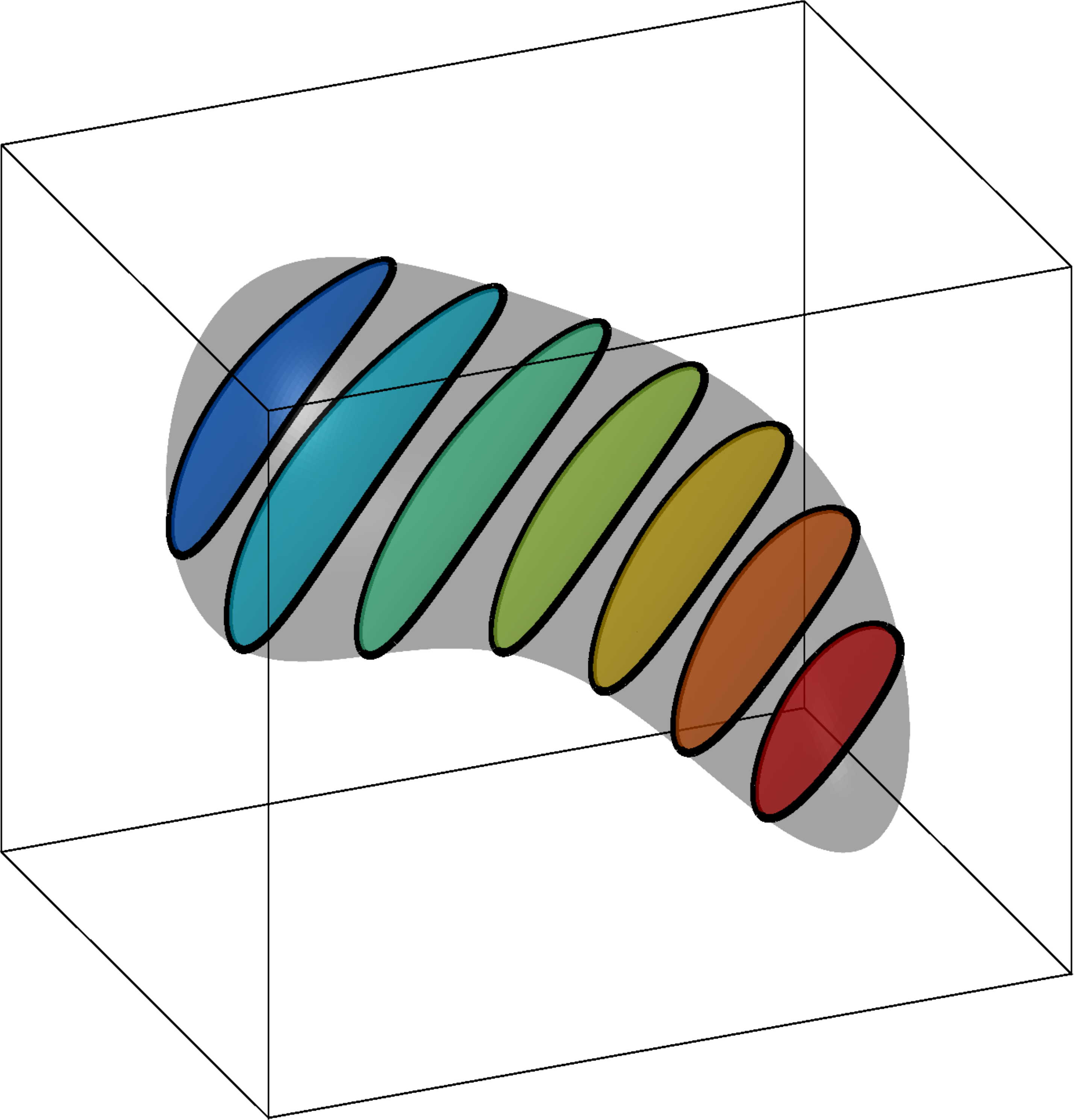}}\qquad\subfigure[$\Gamma^{ab}_{\!12}$ in $\Omega$]{\includegraphics[width=0.26\textwidth]{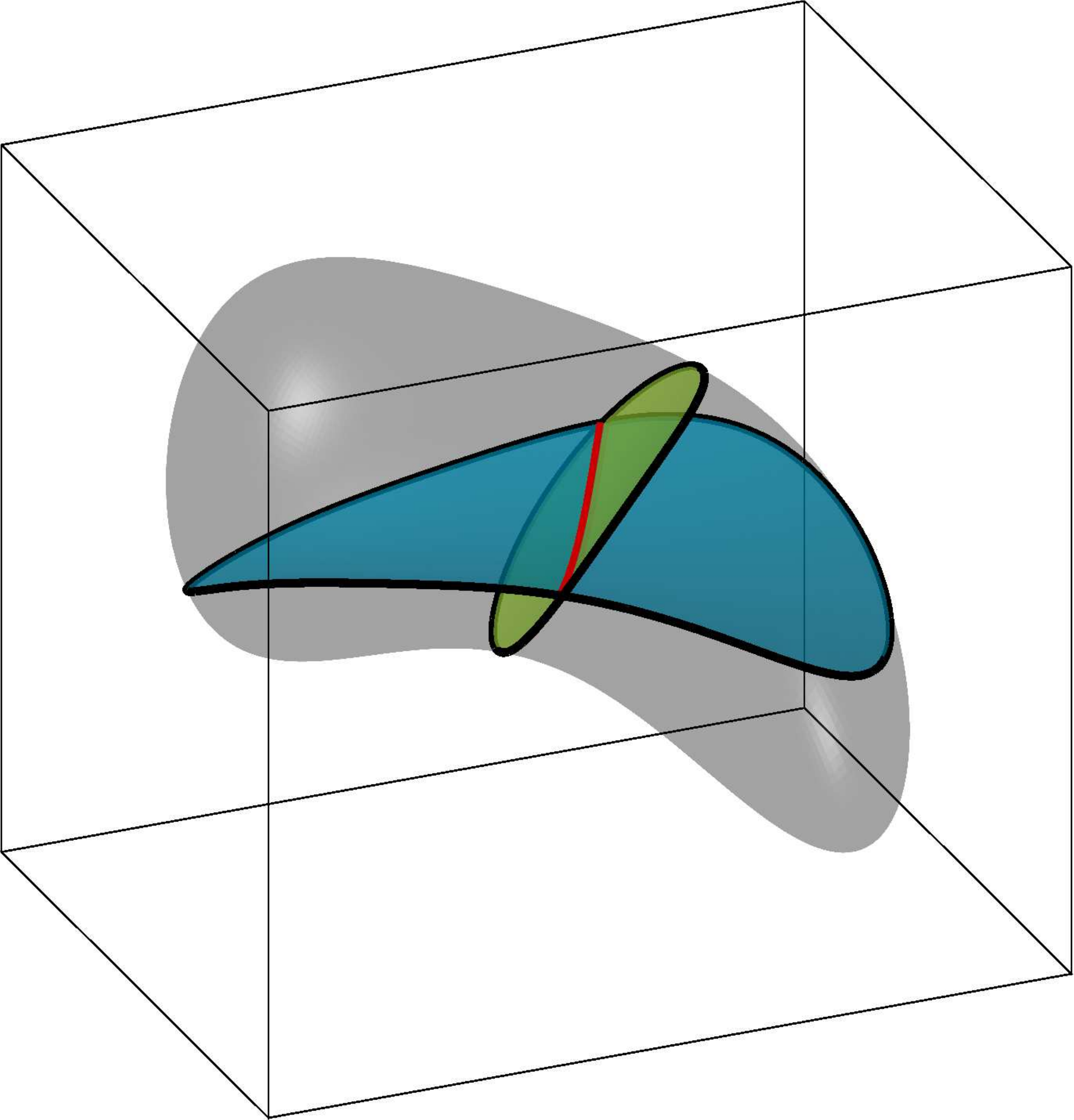}}

\caption{\label{fig:BulkDomainWithLevelSets}The bulk domain $\Omega$ and
two level-set functions $\phi_{1}\!\left(\vek x\right)$ and $\phi_{2}\!\left(\vek x\right)$:
(a) and (b) show selected level sets (isosurfaces) of $\phi_{1}$
and $\phi_{2}$ in $\mathbb{R}^{3}$, (c) and (d) the same \emph{inside}
$\Omega$, (e) shows two level sets with constant values $a$ for
$\phi_{1}$ and $b$ for $\phi_{2}$ and the implied fiber $\Gamma_{\!12}^{ab}$
in red.}
\end{figure}

\begin{figure}
\centering

\subfigure[level sets of $\phi_1$ and $\phi_2$]{\includegraphics[width=0.26\textwidth]{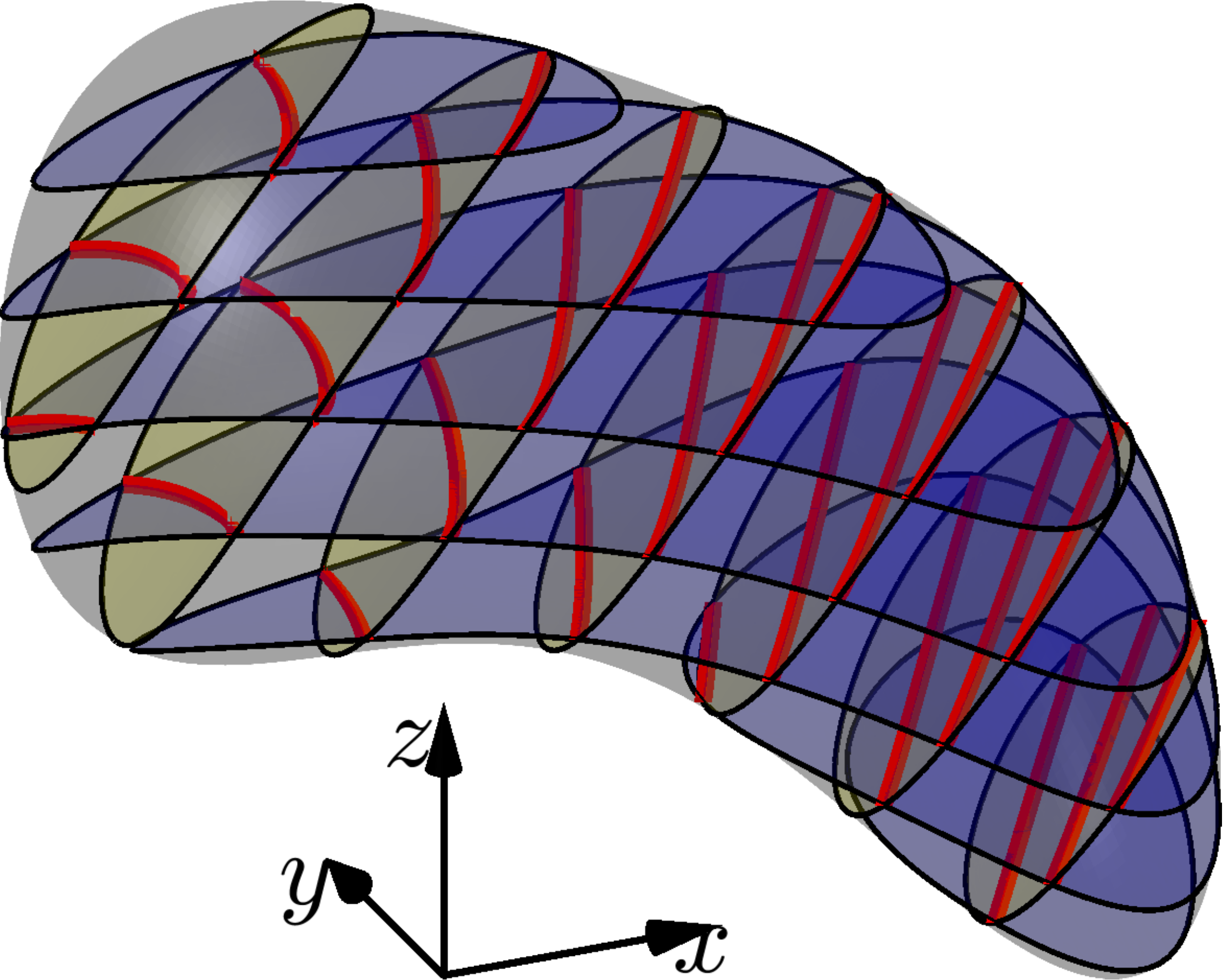}}\qquad\qquad\subfigure[$\vek \Gamma_{\!12}$ in $\Omega$]{\includegraphics[width=0.26\textwidth]{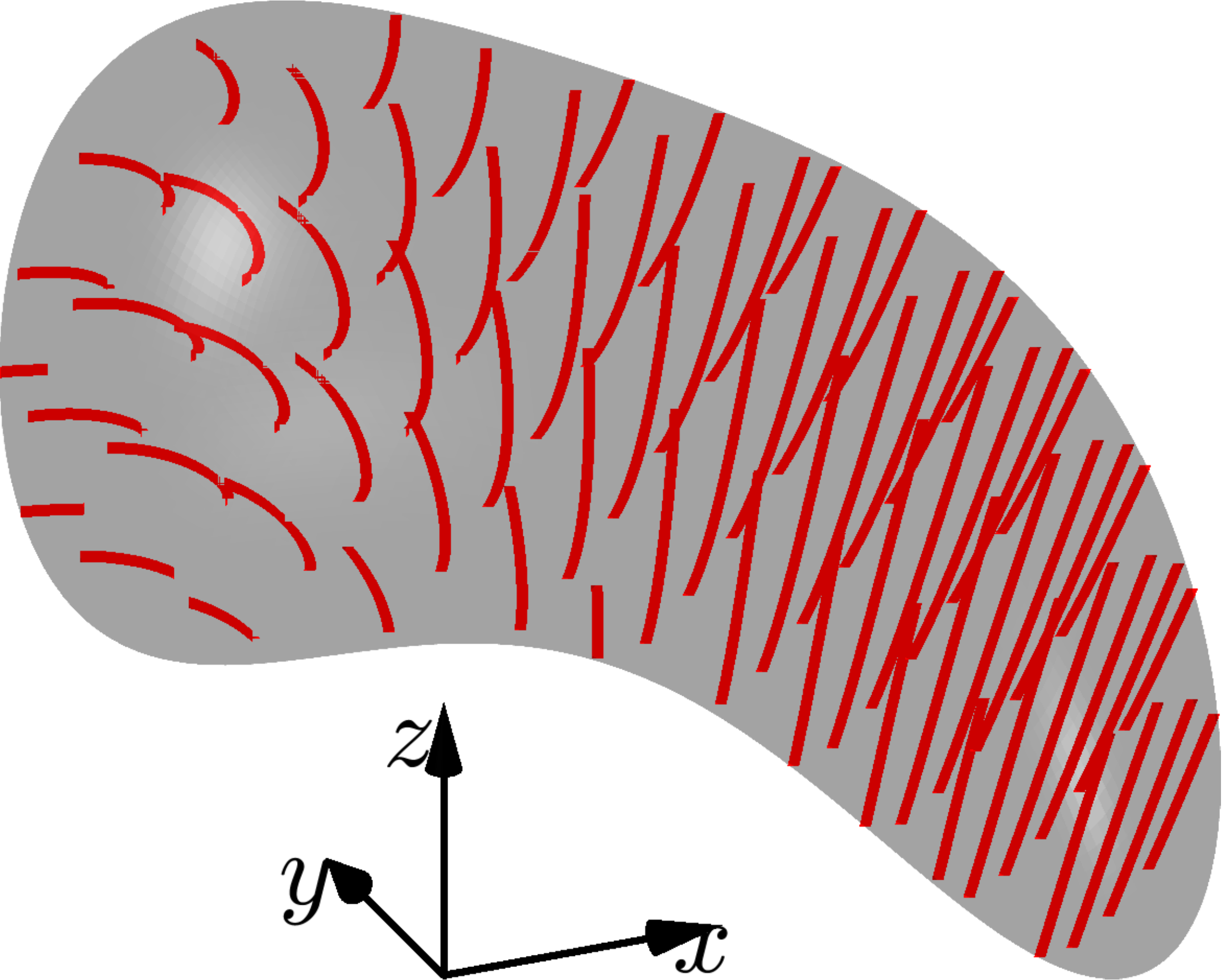}}

\caption{\label{fig:BulkDomainWithFibers}(a) The bulk domain $\Omega$ and
selected isosurfaces of level-set functions $\phi_{1}\!\left(\vek x\right)$
(blue) and $\phi_{2}\!\left(\vek x\right)$ (yellow) inside $\Omega$
and the implied fiber family $\vek\Gamma_{\!12}$ (red lines), (b)
the situation without isosurfaces, showing selected fibers in $\vek\Gamma_{\!12}$
only.}
\end{figure}

Consider a three-dimensional continuum $\Omega\subset\mathbb{R}^{3}$
which is frequently called \emph{bulk domain} below. The boundary
of the bulk domain $\Omega$ is called $\partial\Omega$. Let there
be at least two level-set functions $\phi_{i}\left(\vek x\right):\Omega\rightarrow\mathbb{R}$
with $i\geq2$. Then, each pair $\left\{ \phi_{i},\phi_{j}\right\} $
of two level-set functions $\phi_{i}$ and $\phi_{j}$, $i\neq j$,
may be employed to define a family of fibers in the bulk domain. A
\emph{single} fiber $\ManIJAB$ corresponds to some constant values
$a,b\in\mathbb{R}$ of $\phi_{i}$ and $\phi_{j}$, respectively,
\begin{equation}
\ManIJAB=\left\{ \vek x\in\Omega:\,\phi_{i}(\vek x)=a\,\text{ and }\,\phi_{j}(\vek x)=b,i\neq j\right\} .\label{eq:SingleFiber}
\end{equation}
Hence, it is the intersection of the two isosurfaces for constant
$a$ of $\phi_{1}$ and $b$ of $\phi_{2}$. See Fig.~\ref{fig:BulkDomainWithLevelSets}
for a graphical representation. For the whole fiber family implied
by some pair $\left\{ \phi_{i},\phi_{j}\right\} $ in the bulk domain,
we write
\begin{equation}
\ManIJ=\left\{ \ManIJAB:\,\phi_{i}^{\min}\leq a\leq\phi_{i}^{\max}\,\text{ and }\,\phi_{j}^{\min}\leq b\leq\phi_{j}^{\max},i\neq j\right\} .\label{eq:FiberFamily}
\end{equation}
In this context, $\phi_{i}^{\min}$ is the infimum of $\phi_{i}\left(\vek x\right)$
in $\Omega$ and $\phi_{i}^{\max}$ the supremum. Note that the implied
fibers, being isolines for constant $a$ and $b$ each, are curved,
one-dimensional manifolds bounded by $\Omega$, see Fig.~\ref{fig:BulkDomainWithFibers}.
The set of all bounded fibers $\ManIJ$ coincides with $\Omega$.
The boundary of some fiber (in fact, its end points) is labeled $\partial\ManIJAB$
and is the intersection point of the fiber with the boundary of the
bulk domain $\partial\Omega$, see again Figs.~\ref{fig:BulkDomainWithLevelSets}
and \ref{fig:BulkDomainWithFibers}. As such, the set of all fiber
boundaries $\partial\ManIJ$ coincides with $\partial\Omega$; in
some cases where fibers partially align with $\partial\Omega$, $\partial\ManIJ$
is rather a subset of $\partial\Omega$, see below.

\begin{figure}
\centering

\subfigure[level sets of $\phi_1$]{\includegraphics[width=0.24\textwidth]{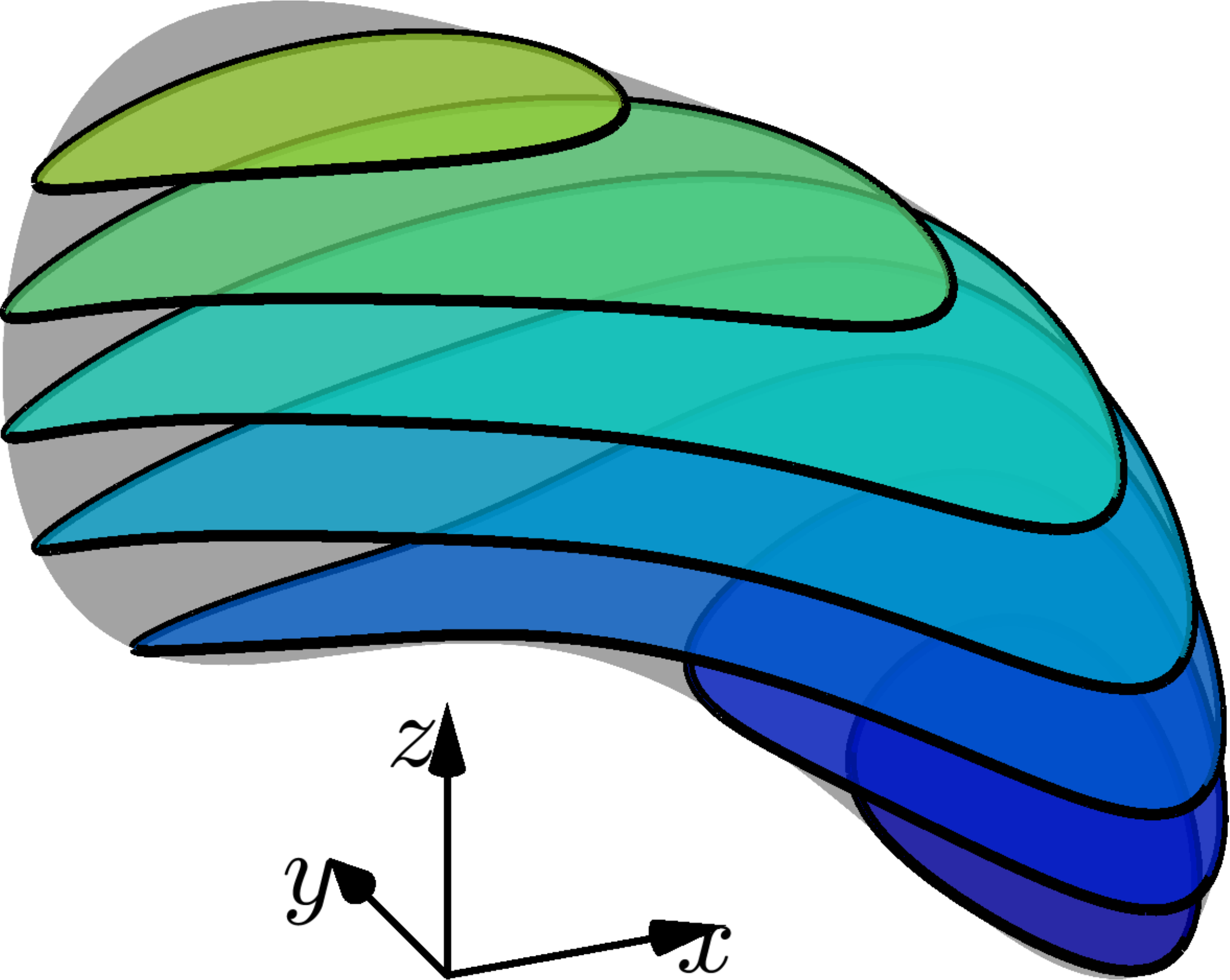}}\hfill\subfigure[level sets of $\phi_2$]{\includegraphics[width=0.24\textwidth]{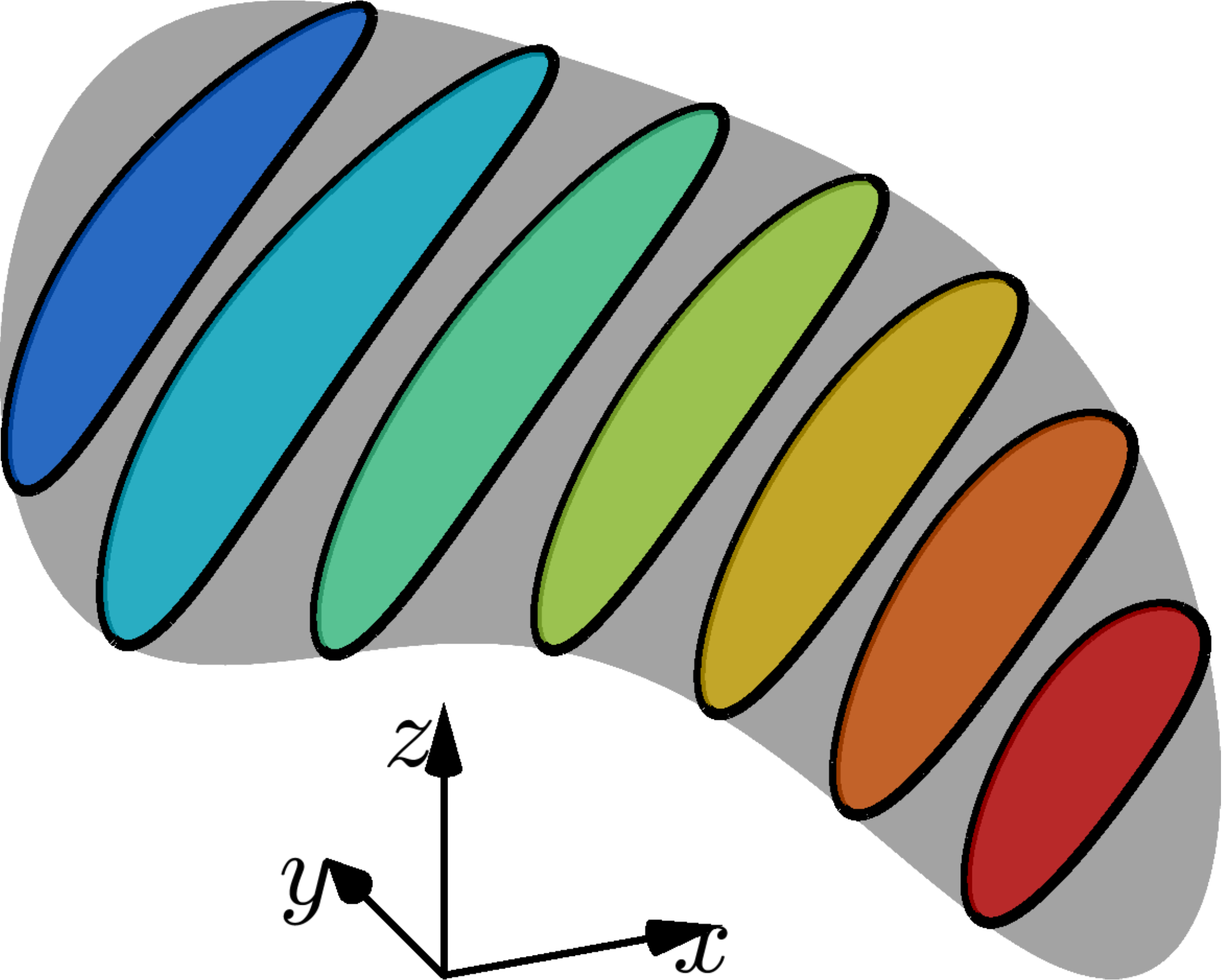}}\hfill\subfigure[level sets of $\phi_3$]{\includegraphics[width=0.24\textwidth]{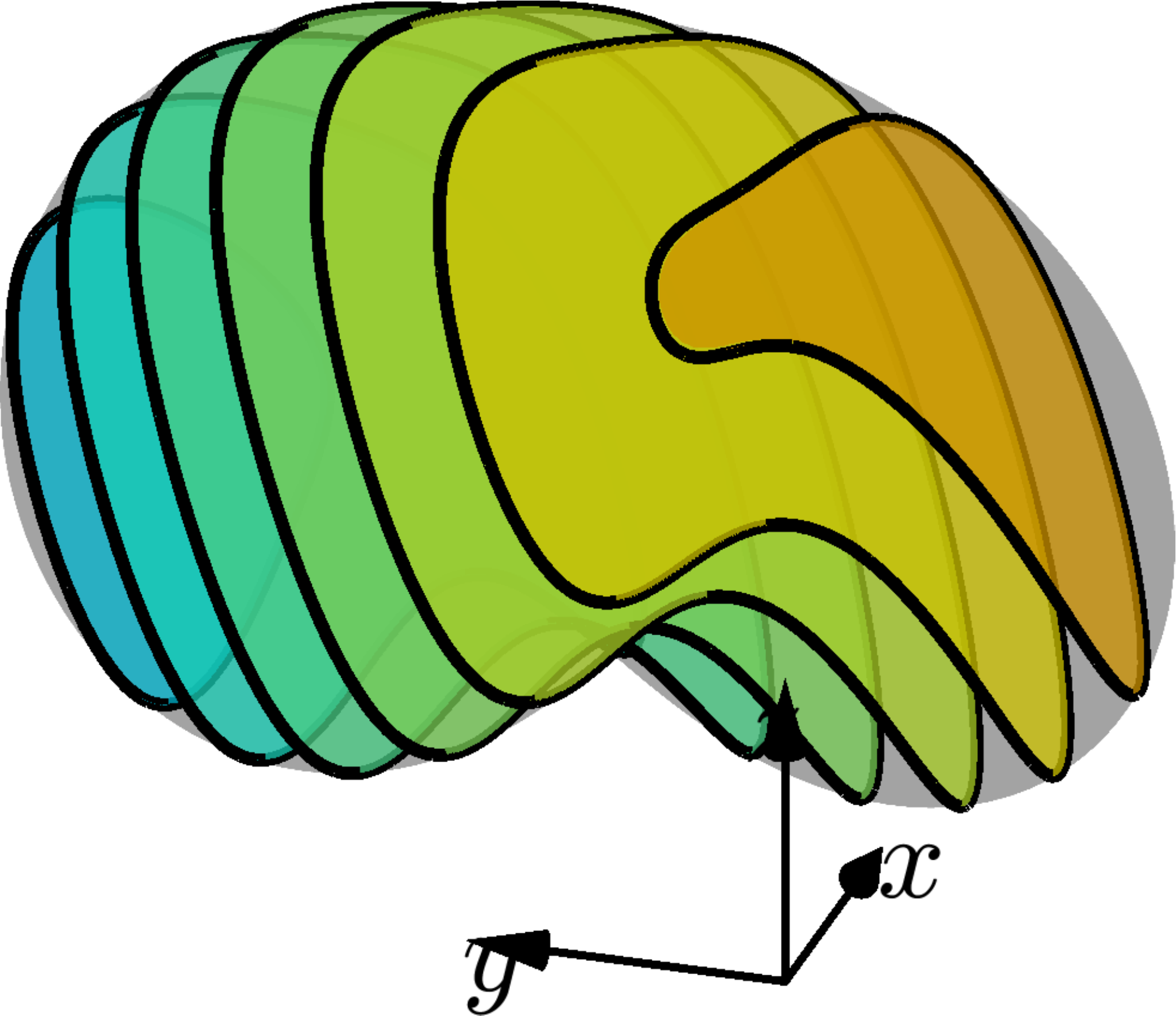}}\hfill\subfigure[$\vek \Gamma_{\!12}$, $\vek \Gamma_{\!13}$, $\vek \Gamma_{\!23}$ in $\Omega$]{\includegraphics[width=0.24\textwidth]{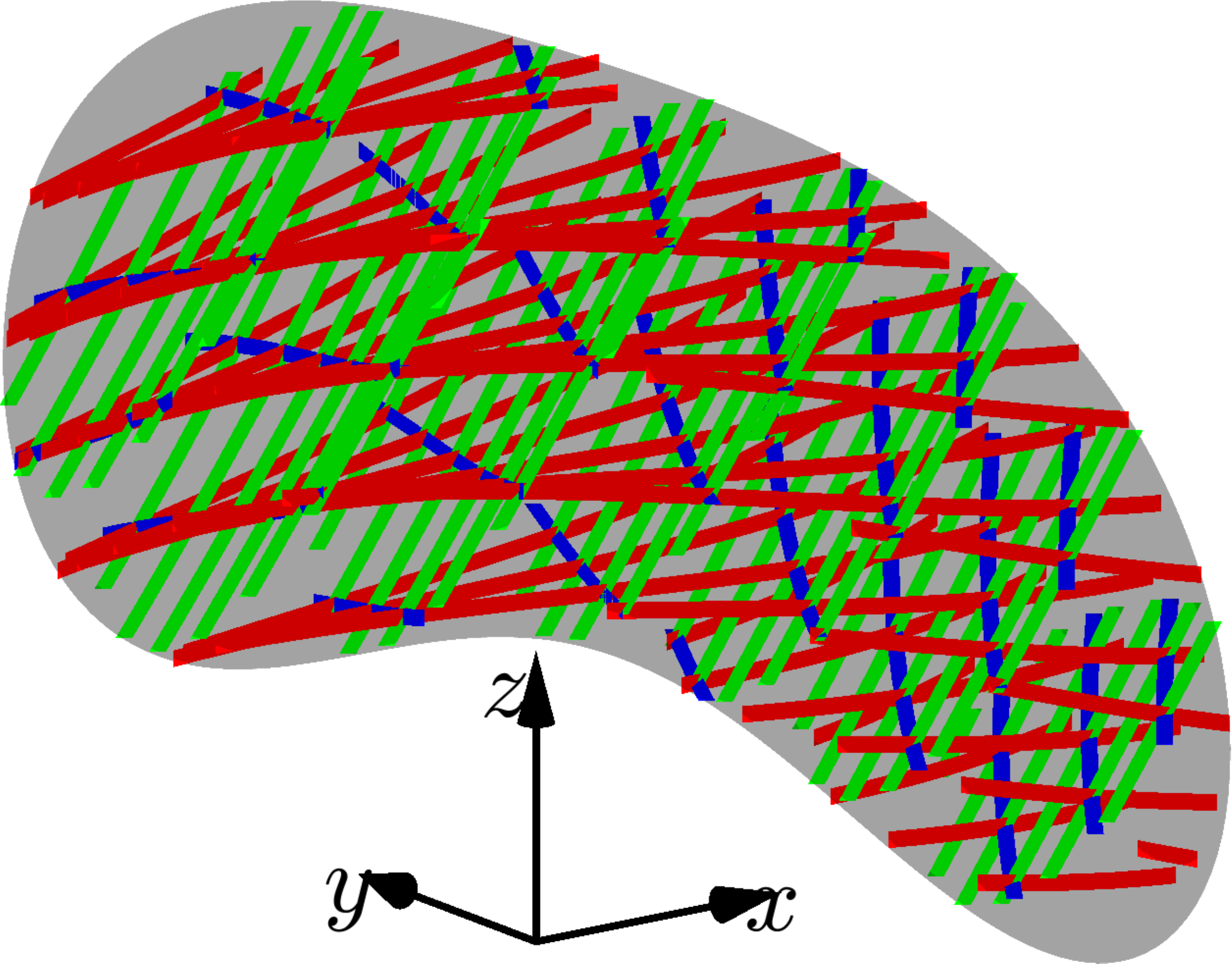}}

\caption{\label{fig:BulkDomainWithFiberFamilies}(a) The bulk domain $\Omega$
and selected isosurfaces of level-set functions (a) $\phi_{1}$, (b)
$\phi_{2}$, and (c) $\phi_{3}$ inside $\Omega$. The implied fiber
families $\vek\Gamma_{\!12}$ (blue), $\vek\Gamma_{\!13}$ (red),
and $\vek\Gamma_{\!23}$ (green) are shown in (d).}
\end{figure}

One may easily imply several fiber families using more than two level-set
functions. In general, $k$ level-set functions may define up to $\nicefrac{1}{2}\cdot k\cdot\left(k-1\right)$
distinct fiber families $\ManIJ$. For example, three level-set functions
may be used to define up to three fiber families $\vek\Gamma_{\!12}$,
$\vek\Gamma_{\!13}$, and $\vek\Gamma_{\!23}$ via pairs $\left\{ \phi_{1},\phi_{2}\right\} $,
$\left\{ \phi_{1},\phi_{3}\right\} $, and $\left\{ \phi_{2},\phi_{3}\right\} $,
see Fig.~\ref{fig:BulkDomainWithFiberFamilies}. Note that the level
sets in every pair $\left\{ \phi_{i},\phi_{j}\right\} $ must not
``coincide'' inside $\Omega$, hence, not feature the same gradients,
i.e., $\lVert\gradOmega\phi_{i}\times\gradOmega\phi_{j}\rVert>0$
for all $\vek x\in\Omega$, $i\neq j$.

\begin{figure}
\centering

\subfigure[$\bar{\Omega}$, $\Omega$, and level sets of $\phi_1$ (blue) and $\phi_2$ (yellow)]{\includegraphics[width=0.2\textwidth]{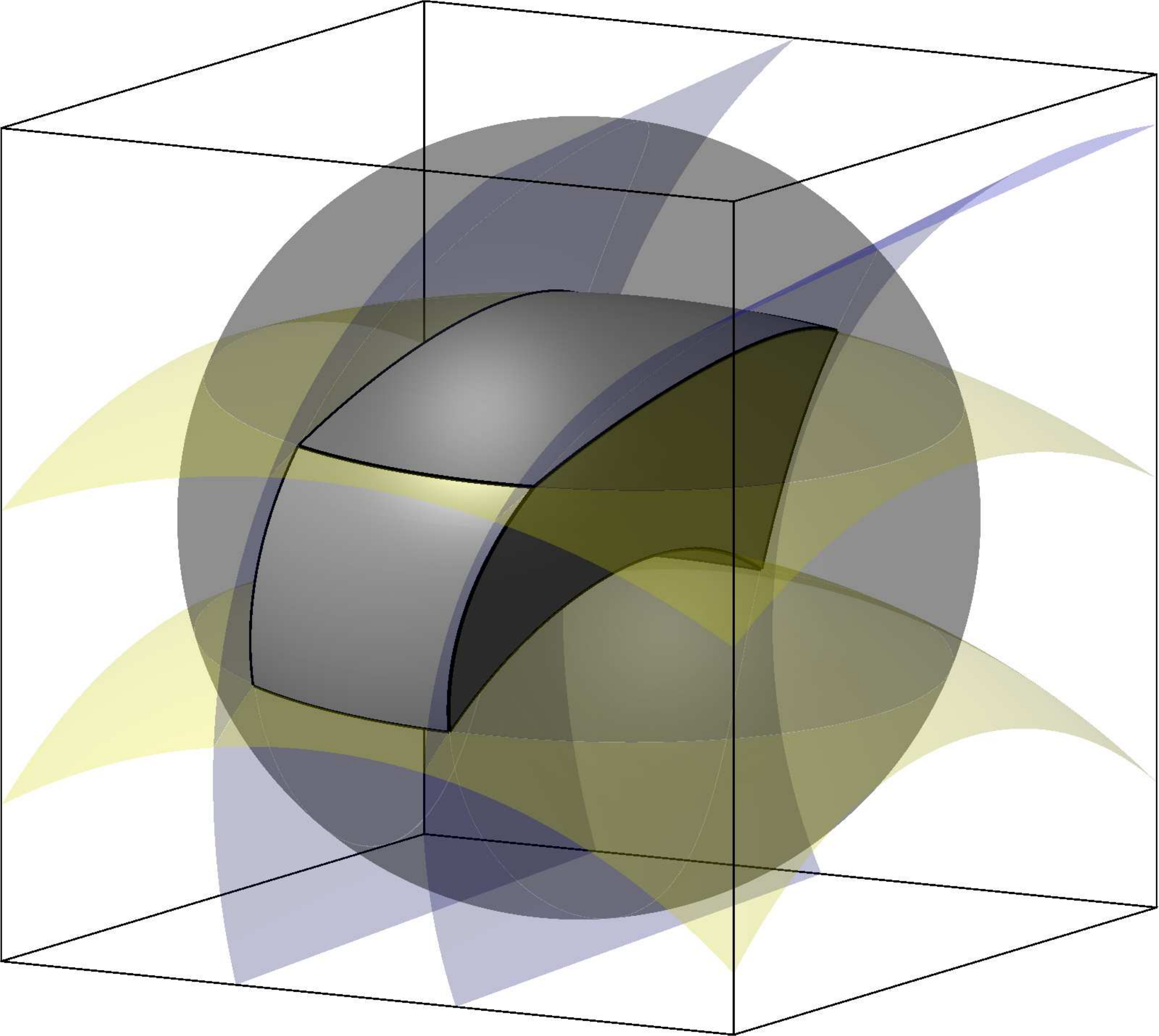}}\hfill\subfigure[level sets of $\phi_1$ in $\Omega$]{\includegraphics[width=0.19\textwidth]{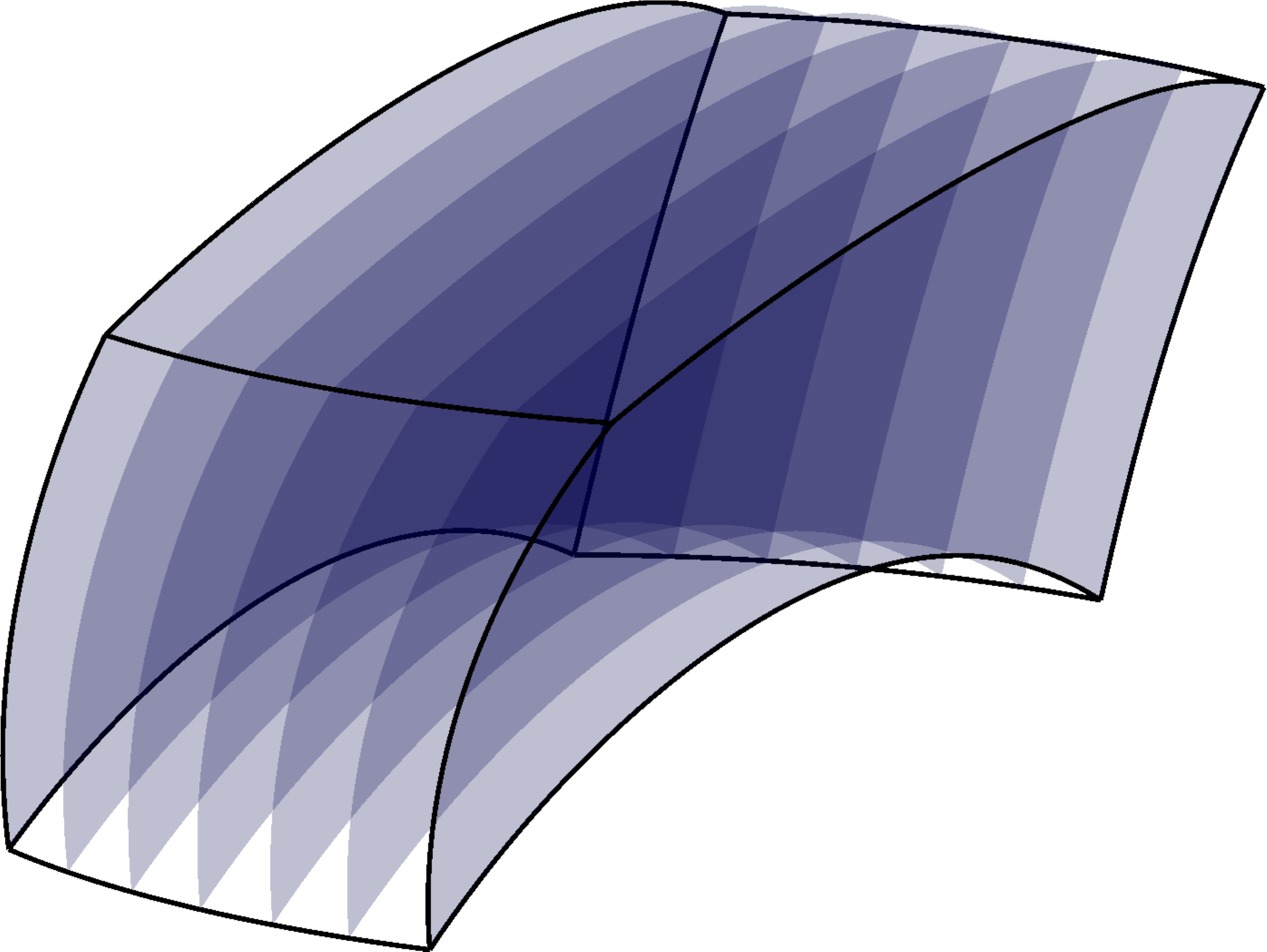}}\hfill\subfigure[level sets of $\phi_2$ in $\Omega$]{\includegraphics[width=0.19\textwidth]{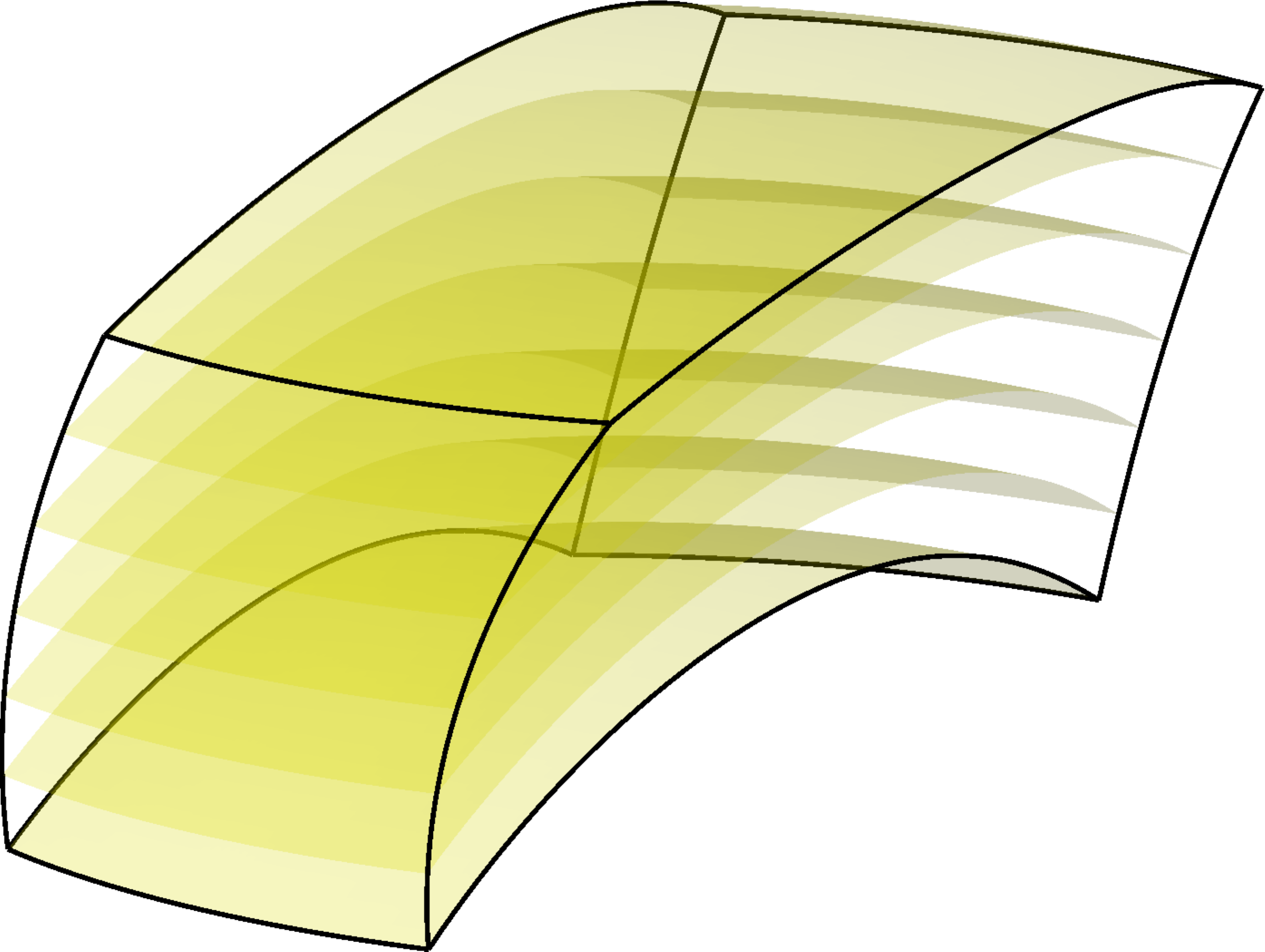}}\hfill\subfigure[level sets of $\phi_1$ and $\phi_2$, $\vek \Gamma_{\!12}$ in $\Omega$]{\includegraphics[width=0.19\textwidth]{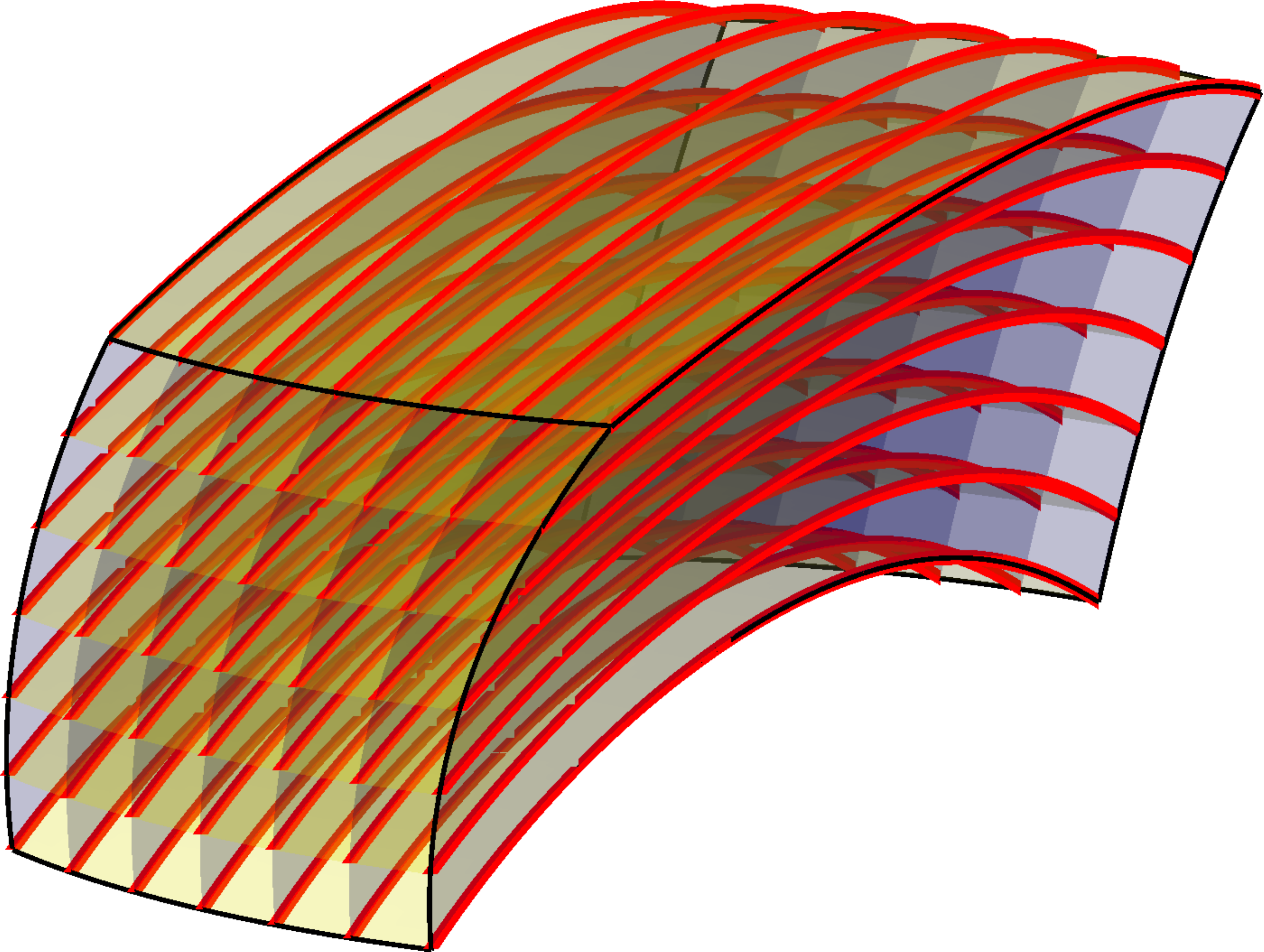}}\hfill\subfigure[$\vek \Gamma_{\!12}$ in $\Omega$]{\includegraphics[width=0.19\textwidth]{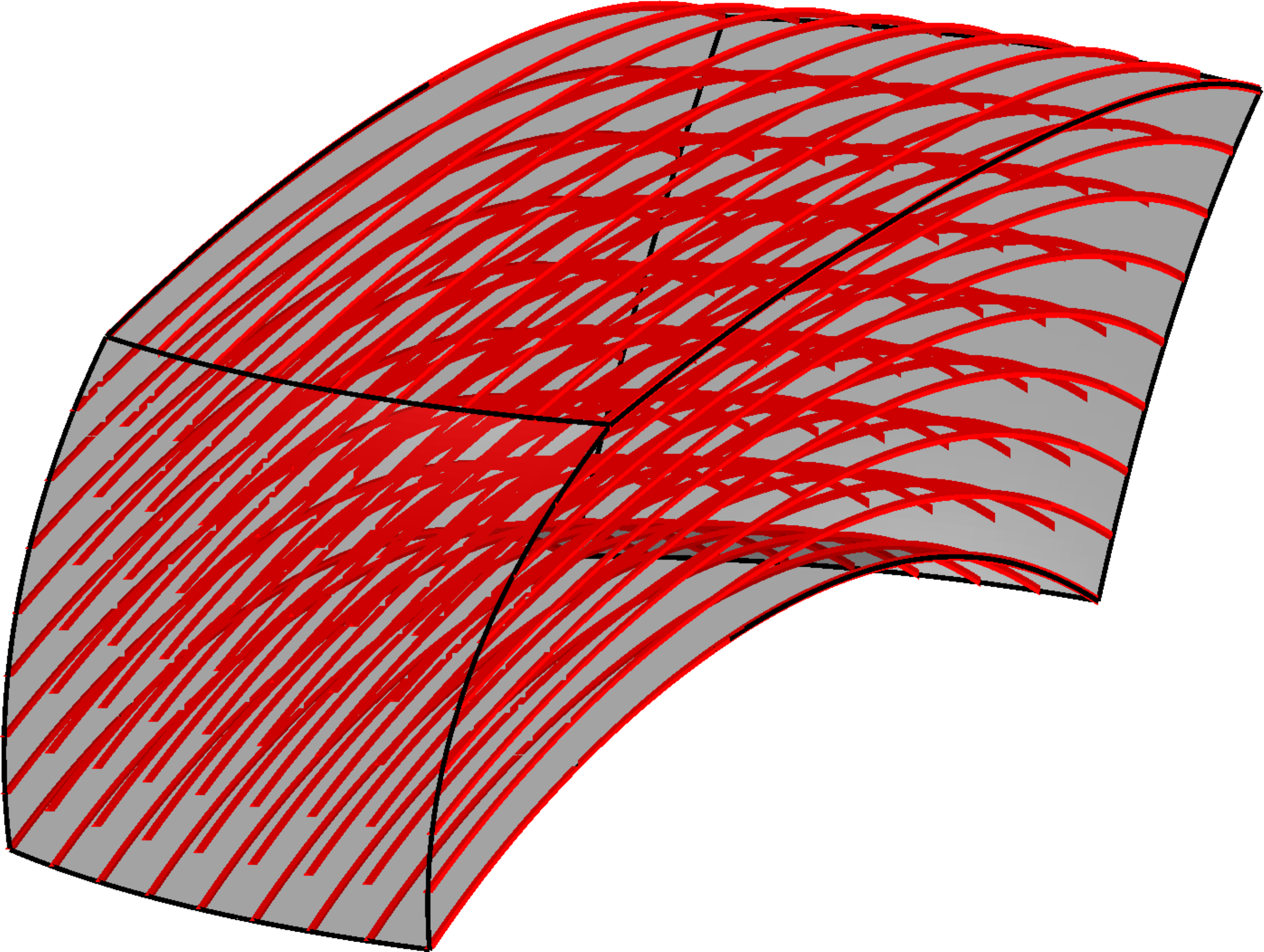}}

\caption{\label{fig:BulkDomainWithFibersVarA}(a) The bulk domain $\bar{\Omega}$
(gray sphere) and isosurfaces of $\phi_{1}$ for constant values $a=\left\{ \phi_{1}^{\min},\phi_{1}^{\max}\right\} $
in blue and of $\phi_{2}$ for constant values $b=\left\{ \phi_{2}^{\min},\phi_{2}^{\max}\right\} $
in yellow: The resulting bulk domain $\Omega$ is the gray solid block.
(b) and (c) show selected level sets of $\phi_{1}$ and $\phi_{2}$
in $\Omega$. (d) and (e) show the implied fiber family $\vek\Gamma_{\!12}$
as red lines, being the intersections of the isosurfaces.}
\end{figure}

\begin{figure}
\centering

\subfigure[$\bar{\Omega}$, $\Omega$, and level set of $\phi_2$ (yellow)]{\includegraphics[width=0.2\textwidth]{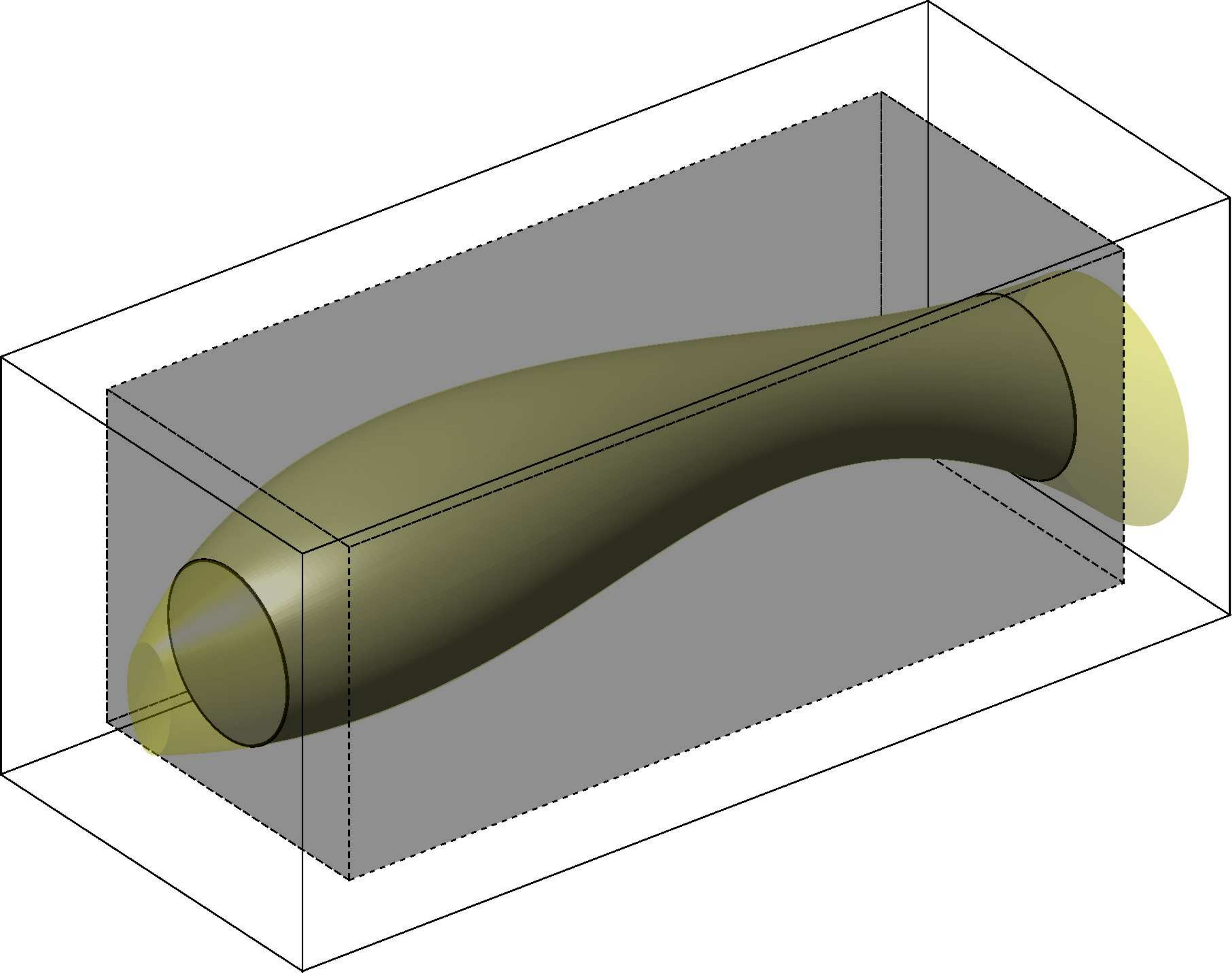}}\hfill\subfigure[level sets of $\phi_1$ in $\Omega$]{\includegraphics[width=0.19\textwidth]{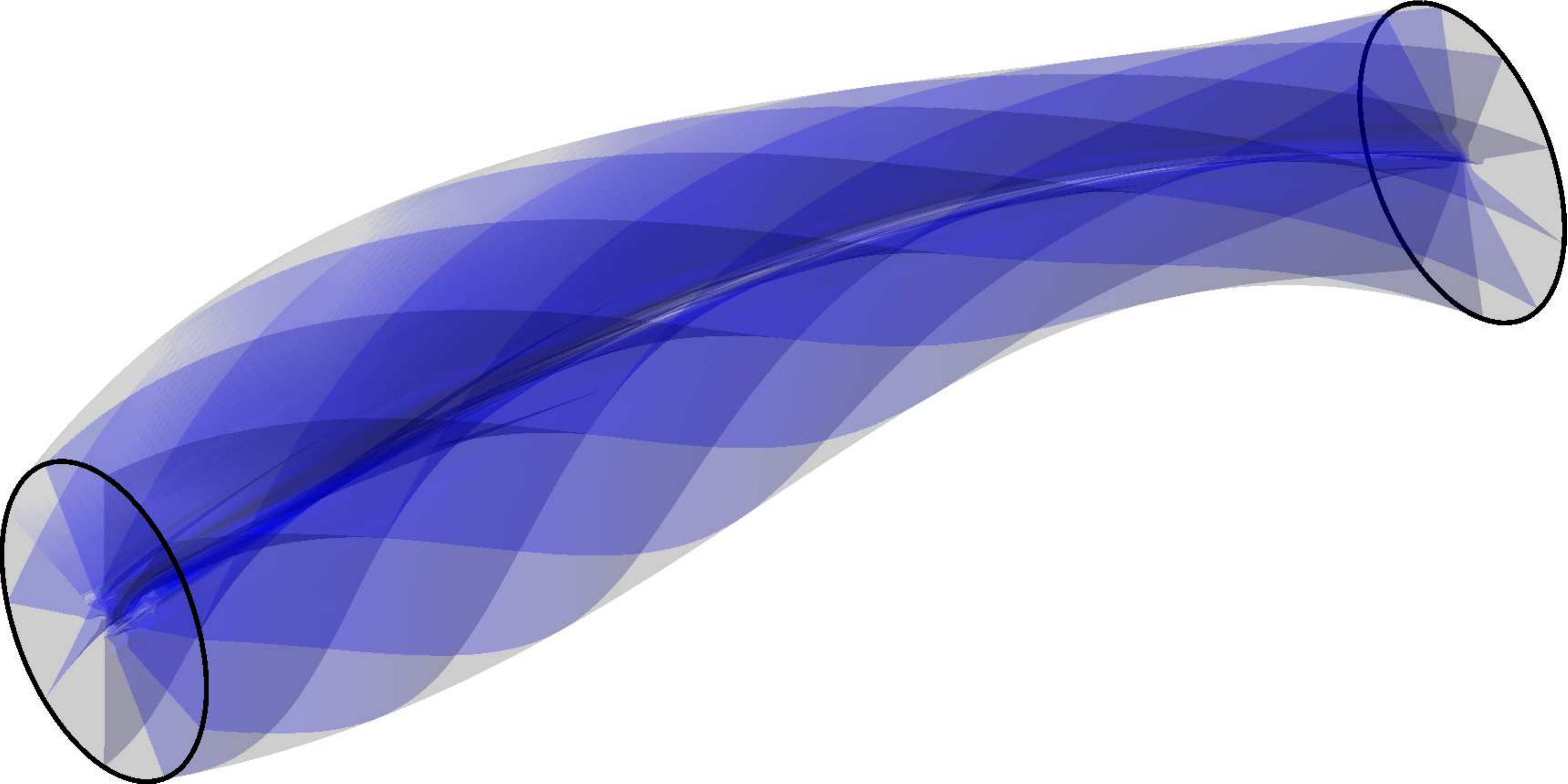}}\hfill\subfigure[level sets of $\phi_2$ in $\Omega$]{\includegraphics[width=0.19\textwidth]{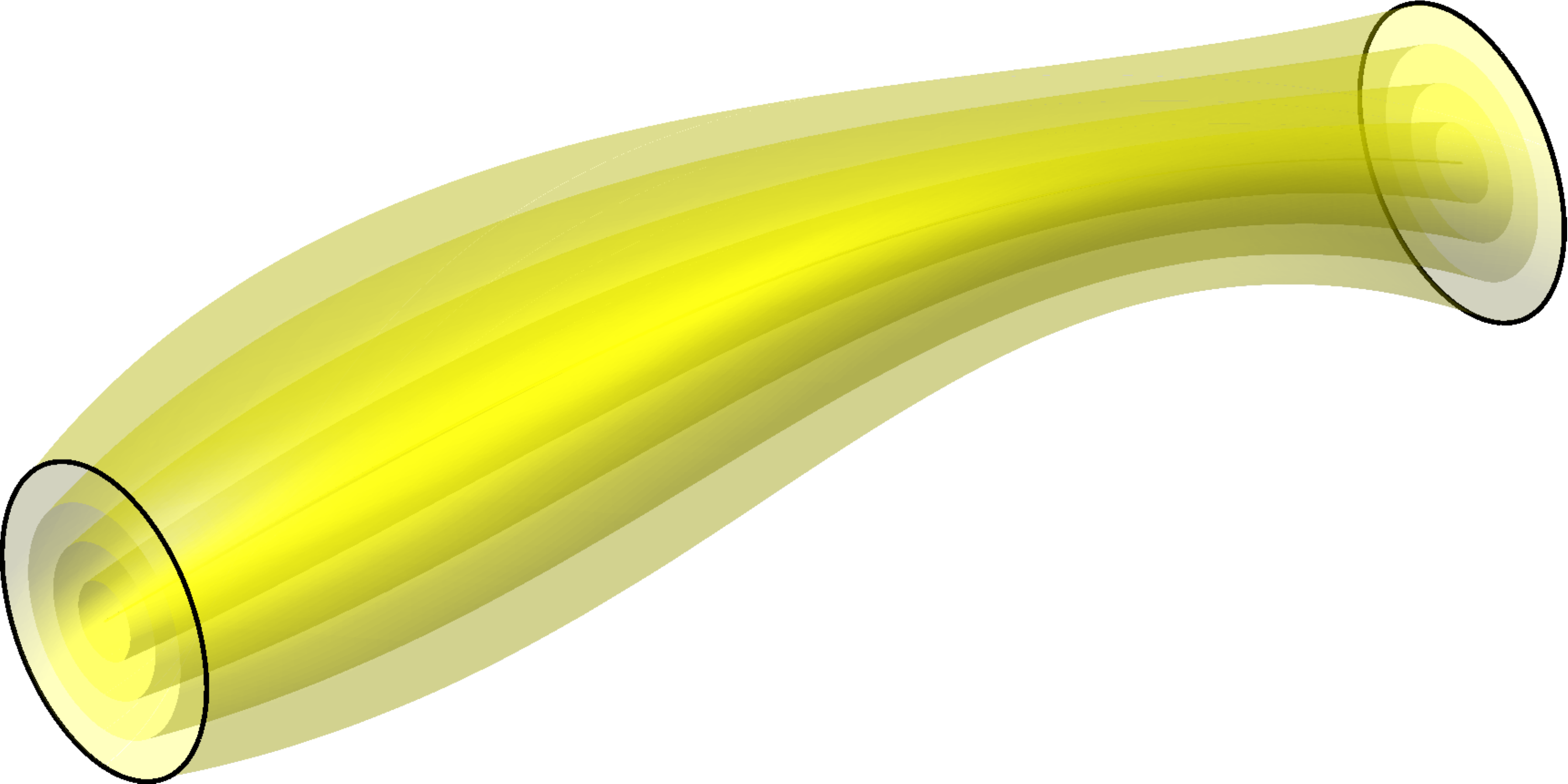}}\hfill\subfigure[level sets of $\phi_1$ and $\phi_2$, $\vek \Gamma_{\!12}$ in $\Omega$]{\includegraphics[width=0.19\textwidth]{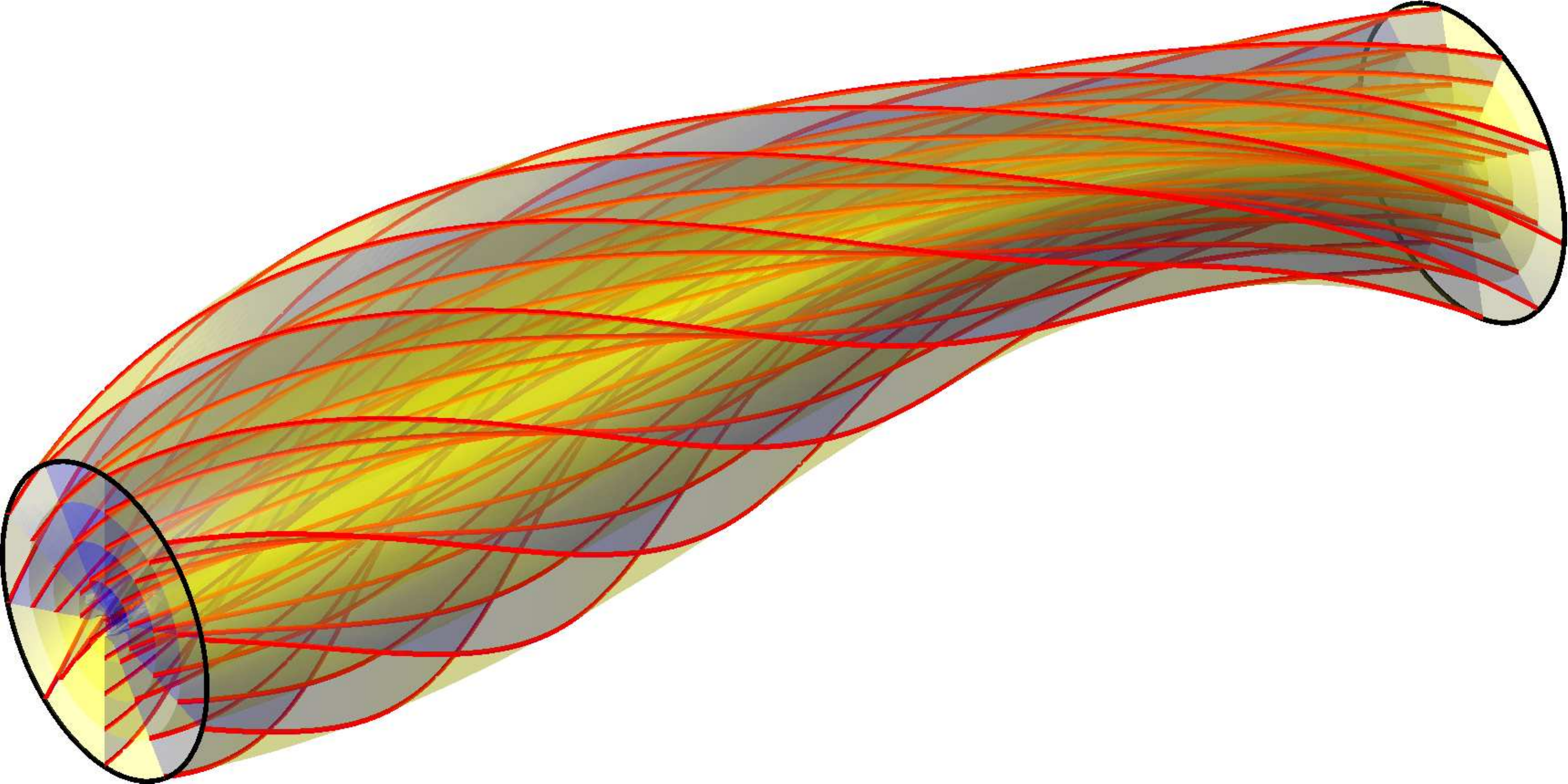}}\hfill\subfigure[$\vek \Gamma_{\!12}$ in $\Omega$]{\includegraphics[width=0.19\textwidth]{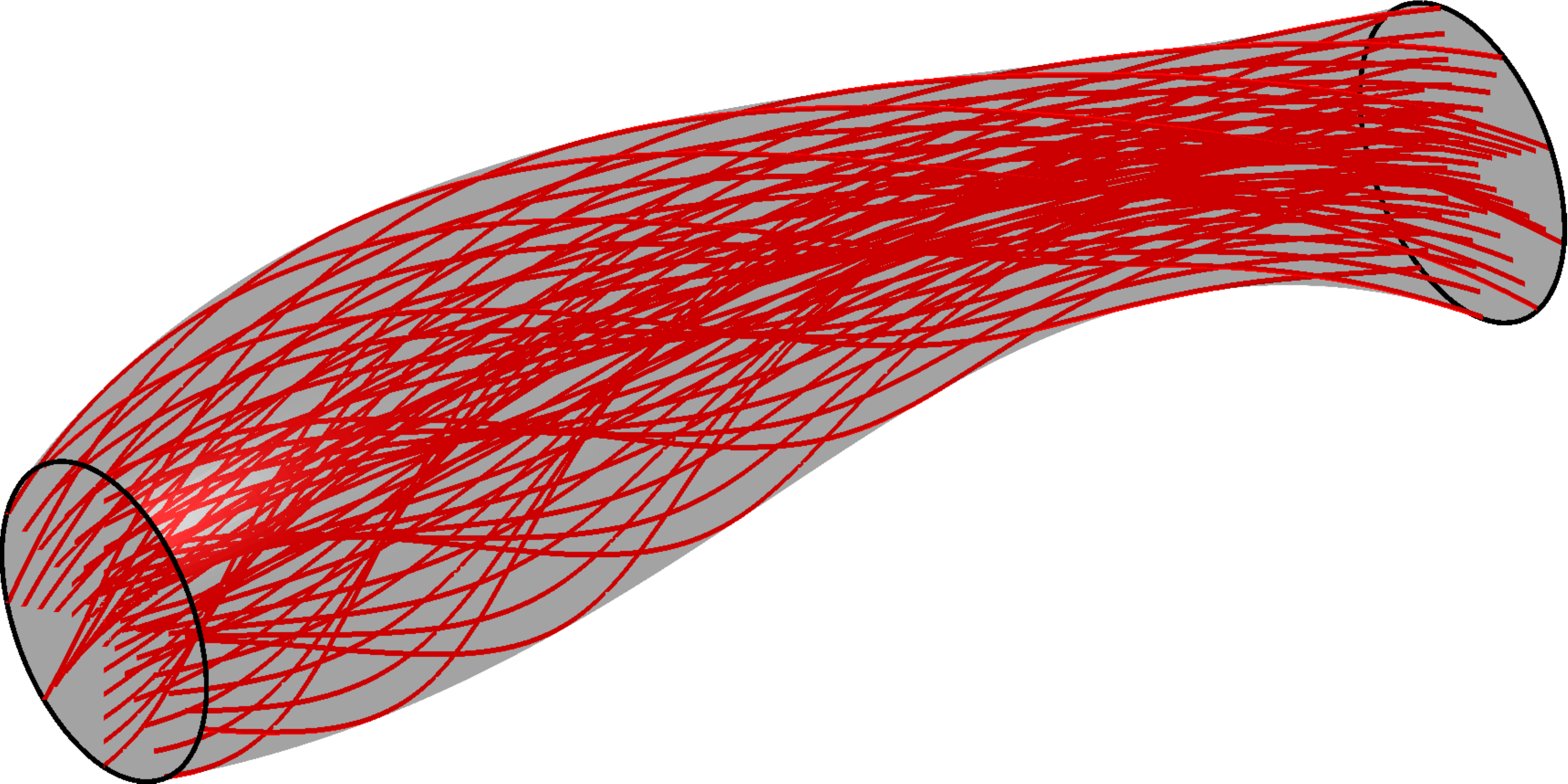}}

\caption{\label{fig:BulkDomainWithFibersVarB}(a) The bulk domain $\bar{\Omega}$
(gray block) and isosurface of $\phi_{2}$ for constant value $b=\phi_{2}^{\max}$
in yellow: The resulting bulk domain $\Omega$ is the gray curved
cylinder-like body. (b) and (c) show selected level sets of $\phi_{1}$
and $\phi_{2}$ in $\Omega$. (d) and (e) show the implied fiber family
$\vek\Gamma_{\!12}$ as red lines, being the intersections of the
isosurfaces.}
\end{figure}

So far, we assumed that level sets of $\phi_{i}$ are independent
of the bulk domain $\Omega$. However, one may also use (some of)
the level-set functions to implicitly define the bulk domain $\Omega$
itself, e.g., by a restriction from some superset $\bar{\Omega}\supset\Omega$.
Examples are seen in Figs.~\ref{fig:BulkDomainWithFibersVarA} and
\ref{fig:BulkDomainWithFibersVarB}. In Fig.~\ref{fig:BulkDomainWithFibersVarA},
the superset $\bar{\Omega}$ is the gray sphere, and by prescribing
$\phi_{i}^{\min}$ and $\phi_{i}^{\max}$, the actual bulk domain
of interest $\Omega$ results as
\[
\Omega=\left\{ \vek x\in\bar{\Omega}:\,\phi_{1}^{\min}\leq\phi_{1}(\vek x)\leq\phi_{1}^{\max}\,\text{ and }\,\phi_{2}^{\min}\leq\phi_{2}(\vek x)\leq\phi_{2}^{\max}\right\} .
\]
In Fig.~\ref{fig:BulkDomainWithFibersVarB}, the superset $\bar{\Omega}$
is the gray block and $\Omega$ results from restricting it based
on an isosurface of $\phi_{2}$, hence,
\[
\Omega=\left\{ \vek x\in\bar{\Omega}:\,\phi_{2}(\vek x)\leq\phi_{2}^{\max}\right\} .
\]
It is seen that in these cases, parts of the boundary $\partial\Omega$
coincide with some of the isosurfaces of the level-set functions.
Then, as shown in Figs.~\ref{fig:BulkDomainWithFibersVarA}(e) and
\ref{fig:BulkDomainWithFibersVarB}(e), some of the implied fibres
run along $\partial\Omega$.

\subsection{Normal and tangential vectors\label{XX_NormalAndConormalVectors}}

\begin{figure}
\centering

\subfigure[vectors $\vek{m}$ on $\partial \Omega$]{\includegraphics[width=0.3\textwidth]{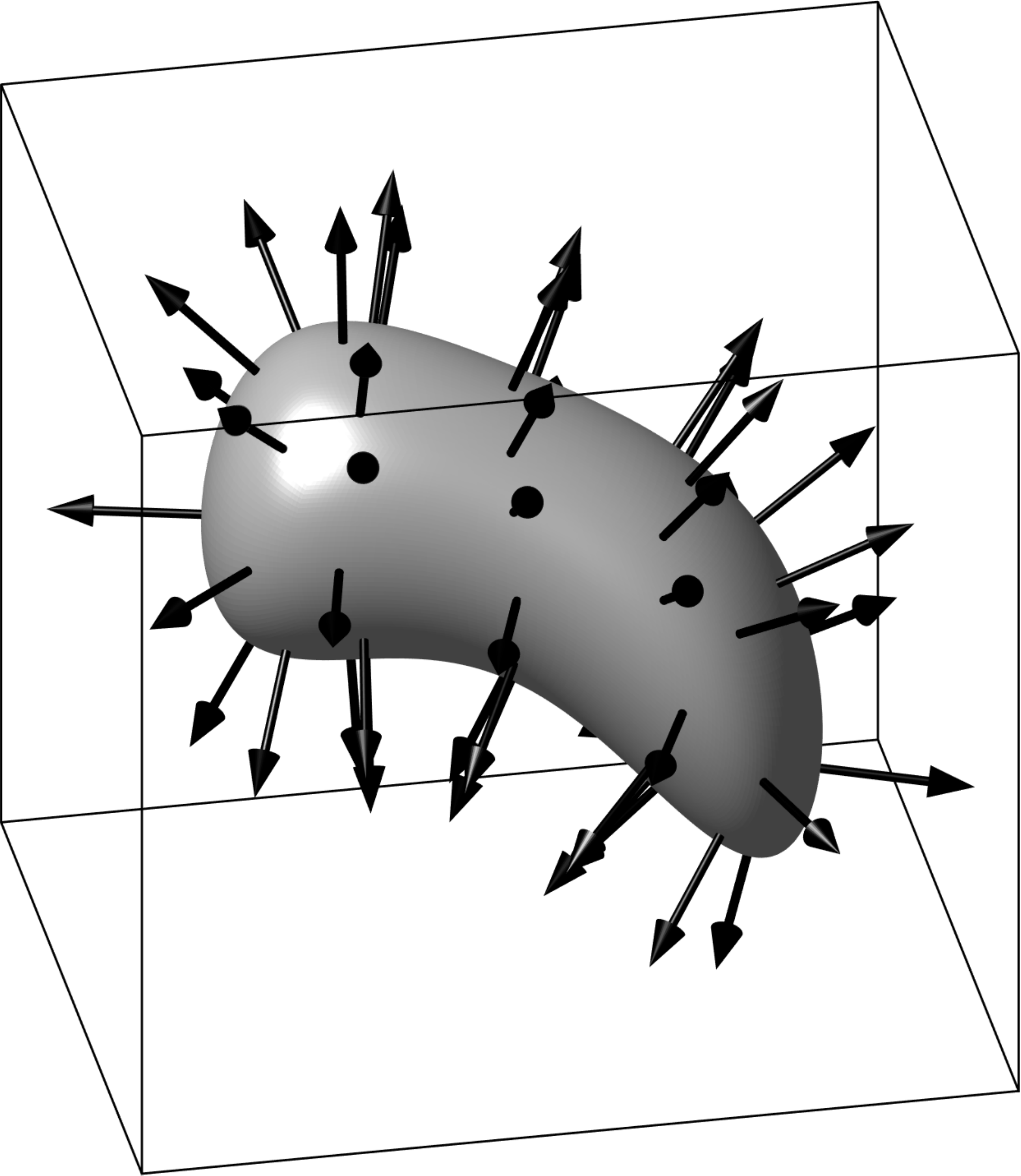}}\hfill\subfigure[vectors $\vek{n_1}$, $\vek{n_2}$, $\vek{t}_{12}$]{\includegraphics[width=0.3\textwidth]{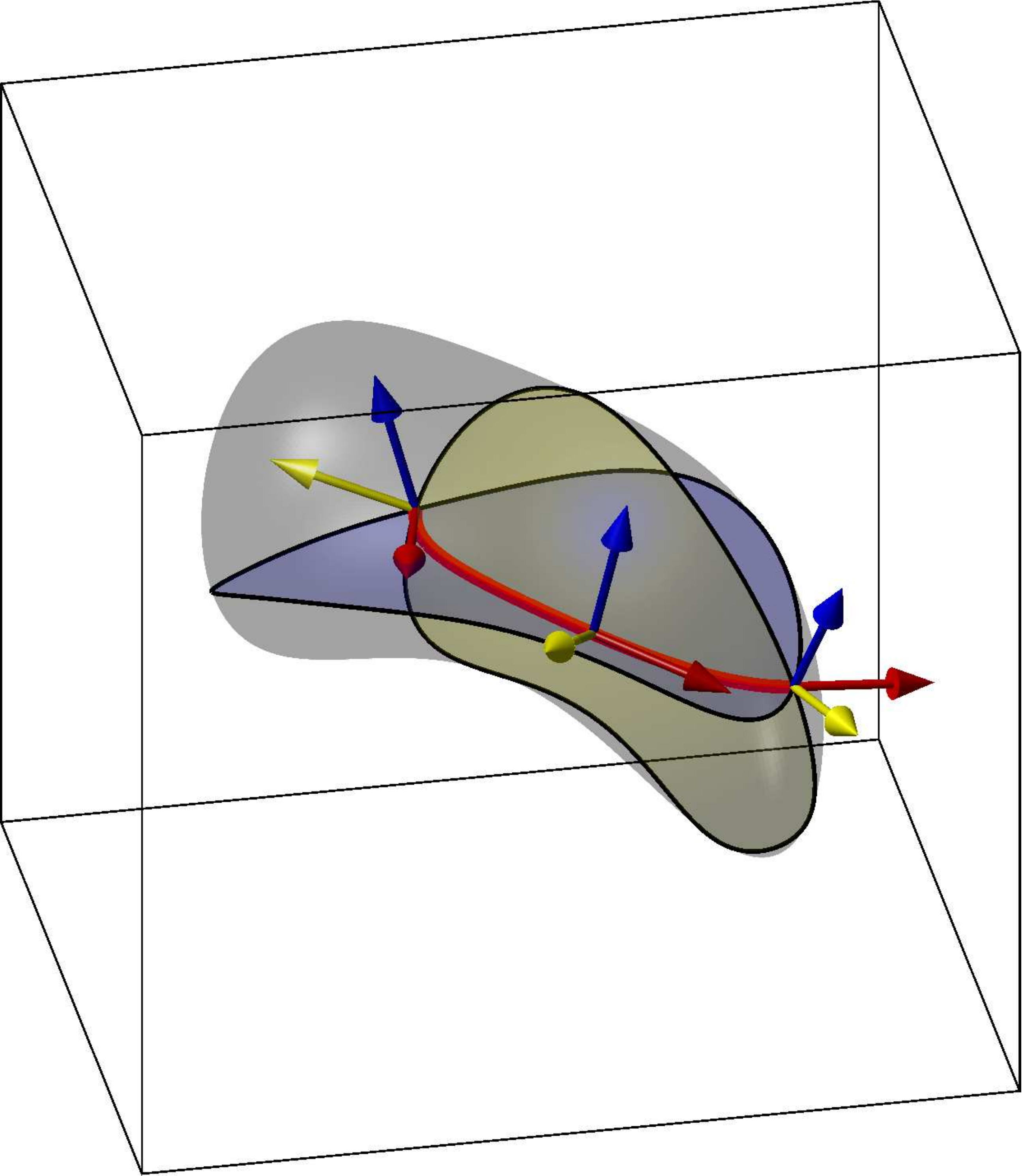}}\hfill\subfigure[vectors $\vek{t}_{12}$ on $\partial \Omega$]{\includegraphics[width=0.3\textwidth]{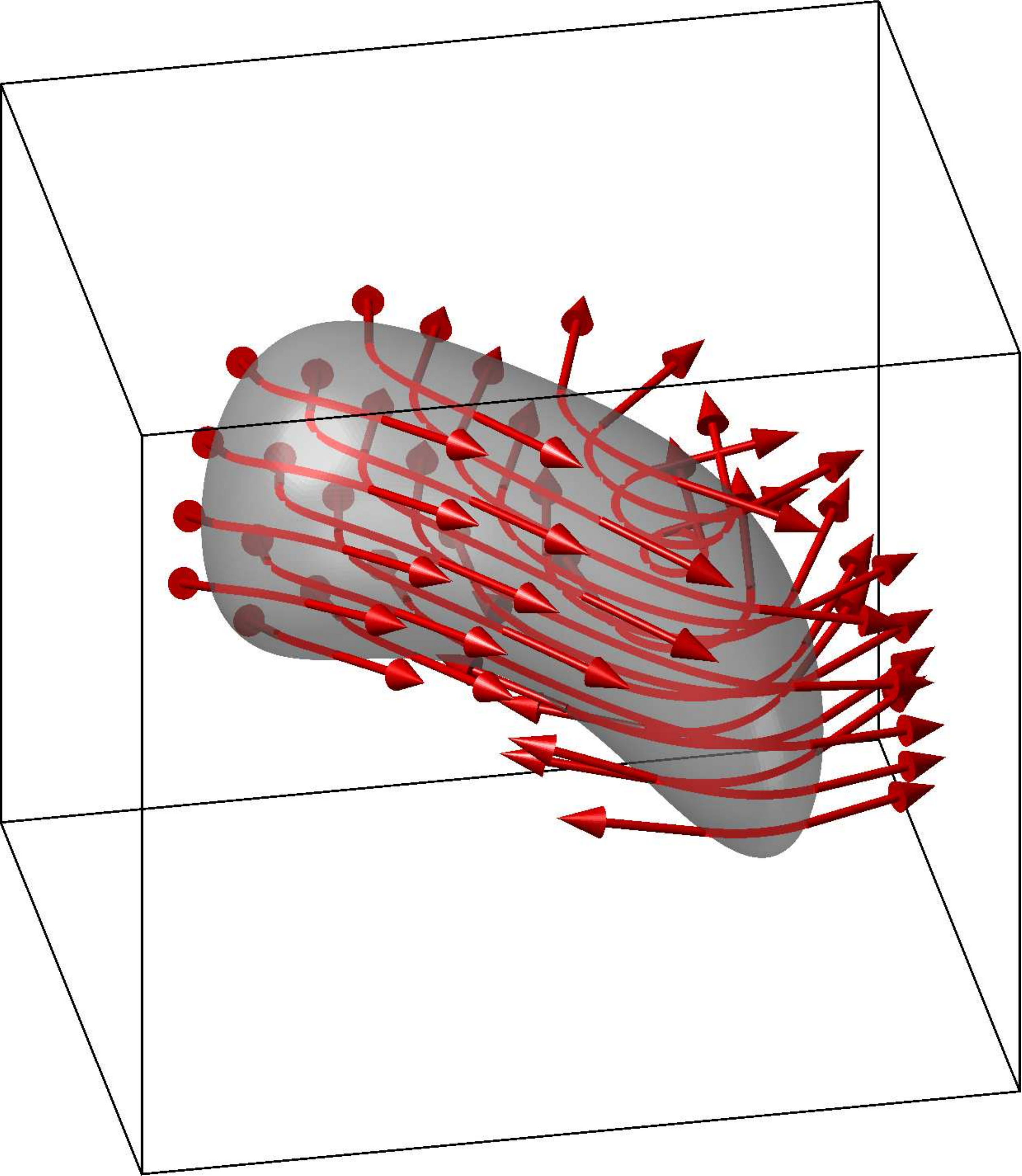}}

\caption{\label{fig:NormalVectors}Vector fields in the bulk domain $\Omega$
and on the boundary $\partial\Omega$: (a) shows normal vectors $\vek m$
on $\partial\Omega$. (b) shows two selected isosurfaces of $\phi_{1}$
(blue) and $\phi_{2}$ (yellow) and the resulting fiber $\Gamma_{\!12}^{ab}$
(red line); furthermore, for three different positions on the fiber,
the two normal vectors $\vek n_{1}$ (blue arrows) and $\vek n_{2}$
(yellow arrows) and the tangent vector $\vek t_{12}$ (red arrows)
are shown, respectively. In (c), some vectors $\vek t_{12}$ on $\partial\Omega$
are plotted alongside selected fibers inside $\Omega$; for clarity,
some vectors $\vek t_{12}$ have been flipped to consistently point
outwards.}
\end{figure}

The boundary of the bulk domain $\partial\Omega$ features a unit
normal vector (field) $\vek m\left(\vek x\right)$, $\vek x\in\partial\Omega$,
see Fig.~\ref{fig:NormalVectors}(a). The definition of $\vek m$
follows immediately from the definition of $\Omega$. For example,
when $\Omega$ is discretized by a finite element mesh, as later done
in Section \ref{X_NumericalResults}, then the generation of outwards
pointing normal vectors on faces of the boundary elements is a standard
task in the FEM and not further outlined here.

For every level-set function $\phi_{i}\left(\vek x\right)$, there
is a unit normal vector field $\vek n_{i}\left(\vek x\right)$ inside
$\Omega$, defined as
\begin{equation}
\vek n_{i}\left(\vek x\right)=\frac{\vek n_{i}^{\star}}{\lVert\vek n_{i}^{\star}\rVert}\quad\textrm{with}\quad\vek n_{i}^{\star}=\gradOmega\phi_{i}\left(\vek x\right),\;\vek x\in\Omega,\label{eq:NormalVector_n}
\end{equation}
being normal to the isosurfaces of $\phi_{i}$. For every fiber family
$\ManIJ$ implied by a level-set pair $\left\{ \phi_{i},\phi_{j}\right\} $,
$i\neq j$, one may then generate the tangent vector field $\vek t_{ij}\left(\vek x\right)$
in $\Omega$ via cross products as
\begin{equation}
\vek t_{ij}\left(\vek x\right)=\frac{\vek t_{ij}^{\star}}{\lVert\vek t_{ij}^{\star}\rVert}\quad\textrm{with}\quad\vek t_{ij}^{\star}=\vek n_{i}^{\star}\times\vek n_{j}^{\star}=\gradOmega\phi_{i}\times\gradOmega\phi_{j},\;\vek x\in\Omega,\label{eq:TangVector_t}
\end{equation}
being tangential to the implied fibers $\ManIJAB$ in $\Omega$, see
Figs.~\ref{fig:NormalVectors}(b) and (c). It is now clear why $\lVert\vek n_{i}\times\vek n_{j}\rVert>0$
is required, otherwise these tangent vectors $\vek t_{ij}$ are not
defined. Hence, the normal vectors $\vek n_{i}$ and $\vek n_{j}$
must not be colinear, i.e., the level sets of $\phi_{i}$ and $\phi_{j}$
must not ``coincide'' in the bulk domain. Based on the tangent vector
field $\vek t_{ij}\left(\vek x\right)$, one may now define the projector
field,
\begin{equation}
\mat p_{ij}\left(\vek x\right)=\vek t_{ij}\varotimes\vek t_{ij},\;\vek x\in\Omega,\label{eq:Projector}
\end{equation}
which is needed for defining differential operators with respect to
the fibers next.

\subsection{Differential operators with respect to the fibers\label{XX_DifferentialOperators}}

For the mechanical modeling of the fibers below, it is important to
distinguish (classical) differential operators acting in the bulk
space (such as the gradient $\gradOmega$ in Eq.~(\ref{eq:NormalVector_n}))
from differential operators acting on the implied fibers $\ManIJAB$
which may be called \emph{tangential} or \emph{fiber} operators herein.
All definitions of differential operators below closely follow \cite{Fries_2020a,Fries_2023a}.

The \emph{tangential} \emph{gradient} of a \emph{scalar} function
$f\!\left(\vek x\right):\Omega\to\mathbb{R}$ results as \cite{Delfour_2011a,Dziuk_2010a,Jankuhn_2017a,Fries_2019b}
\begin{equation}
\gradGammaIJ f=\mat p_{ij}\cdot\gradOmega f,\label{eq:FiberGradientScalar}
\end{equation}
where $\mat p_{ij}$ is the projector and $\gradOmega f$ is the classical
gradient in the three-dimensional space. It is noted that $\gradGammaIJ\phi_{1}=\gradGammaIJ\phi_{2}=\vek0$.
Again, for several fiber families $\ManIJ$ implied by pairs of level-set
functions $\left\{ \phi_{i},\phi_{j}\right\} $, one has to use the
respective projector $\mat p_{ij}$ in Eq.~(\ref{eq:FiberGradientScalar})
to compute $\gradGammaIJ f$. 

The situation is similar for each component of a \emph{vector} function
$\vek u\!\left(\vek x\right):\Omega\to\mathbb{R}^{3}$, so that one
obtains for the \emph{directional} tangential gradient
\begin{eqnarray}
\gradGammaDirIJ\vek u & = & \gradOmega\vek u\cdot\mat p_{ij}.\label{eq:FiberGradientVectorDir}
\end{eqnarray}
The \emph{covariant }tangential gradient of a vector function $\vek u\!\left(\vek x\right)$
is based on the projection of the directional one onto the tangent
space,
\begin{equation}
\gradGammaCovIJ\vek u\;=\;\mat p_{ij}\cdot\gradGammaDirIJ\vek u\;=\;\mat p_{ij}\cdot\gradOmega\vek u\cdot\mat p_{ij}.\label{eq:FiberGradientVectorCov}
\end{equation}
Concerning the \emph{tangential divergence }of vector functions $\vek u\!\left(\vek x\right)$
and tensor functions $\mat A\negmedspace\left(\vek x\right):\Omega\to\mathbb{R}^{3\times3}$,
there holds
\begin{eqnarray}
\divGammaIJ\vek u\!\left(\vek x\right) & = & \mathrm{tr}\left(\gradGammaDirIJ\vek u\right)=\mathrm{tr}\left(\gradGammaCovIJ\vek u\right),\label{eq:FiberDivergenceVector}\\
\divGammaIJ\mat A\negmedspace\left(\vek x\right) & = & \left[\begin{array}{c}
\divGammaIJ\left(A_{11},A_{12},A_{13}\right)\\
\divGammaIJ\left(A_{21},A_{22},A_{23}\right)\\
\divGammaIJ\left(A_{31},A_{32},A_{33}\right)
\end{array}\right].\label{eq:FiberDivergenceTensor}
\end{eqnarray}
Recall that all tangential differential operators introduced here
refer to one respective fiber family $\ManIJ$ implied by the pair
of level-set functions $\left\{ \phi_{i},\phi_{j}\right\} $, $i\neq j$.

\subsection{Integral theorems\label{XX_IntegralTheorems}}

The first important integral theorem is given by an adaption of the
\emph{co-area formula }\cite{Dziuk_2008a,Federer_1969a,Morgan_1988a}
to the present fiber context,
\begin{equation}
\int_{\phi_{i}^{\min}}^{\phi_{i}^{\max}}\int_{\phi_{j}^{\min}}^{\phi_{j}^{\max}}\int_{\ManIJAB}f\left(\vek x\right)\;\ensuremath{\mathrm{d\ensuremath{\Gamma}}}\;\ensuremath{\mathrm{d}b}\,\ensuremath{\mathrm{d}a}=\int_{\Omega}f\left(\vek x\right)\cdot\lVert\vek t_{ij}^{\star}\rVert\;\ensuremath{\mathrm{d\ensuremath{\Omega}}},\label{eq:CoareaFormulaDomain}
\end{equation}
with $\vek t_{ij}^{\star}=\gradOmega\phi_{i}\times\gradOmega\phi_{j}$
as per Eq.~(\ref{eq:TangVector_t}). When integrating over the boundaries
of the fibers $\partial\ManIJAB$, we find
\begin{equation}
\int_{\phi_{i}^{\min}}^{\phi_{i}^{\max}}\int_{\phi_{j}^{\min}}^{\phi_{j}^{\max}}\big[f\left(\vek x\right)\cdot\vek t_{ij}\big]_{\partial\ManIJAB}\;\ensuremath{\mathrm{d}b}\,\ensuremath{\mathrm{d}a}=\int_{\partial\Omega}f\left(\vek x\right)\cdot\vek t_{ij}\cdot\left(\vek t_{ij}\ScalProd\vek m\right)\cdot\lVert\vek t_{ij}^{\star}\rVert\;\ensuremath{\mathrm{d\ensuremath{\partial\Omega}}},\label{eq:CorareaFormulaBoundary}
\end{equation}
which is extended from \cite{Dziuk_2013a,Dziuk_2008a}. Note that
on the right hand side, the tangent vectors $\vek t_{ij}$ with respect
to the fibers as well as the normal vectors $\vek m$ on $\partial\Omega$
are involved, furthermore, $\vek t_{ij}\cdot\left(\vek t_{ij}\ScalProd\vek m\right)=\mat p_{ij}\cdot\vek m$.

For \emph{one} selected fiber $\ManIJAB$ related to the constant
values $a$ and $b$, the \emph{divergence theorem on manifolds} relating
a vector function $\vek u\!\left(\vek x\right)$ and a tensor function
$\mat A\!\left(\vek x\right)$ is \cite{Delfour_1996a,Delfour_2011a}
\begin{equation}
\int_{\ManIJAB}\!\vek u\ScalProd\divGammaIJ\mat A\,\mathrm{d}\Gamma=-\int_{\ManIJAB}\!\gradGammaDirIJ u\ScalProdMat\mat A\,\mathrm{d}\Gamma-\int_{\ManIJAB}\!\vek u\ScalProd(\mat A\cdot\divGammaIJ\mat p_{ij})\,\mathrm{d}\Gamma+\big[\vek u\ScalProd(\mat A\cdot\vek t_{ij})\big]_{\partial\ManIJAB}.\label{eq:DivTheoremTensorOneFiber}
\end{equation}
The third term may be called curvature term because $\varkappa\cdot\vek c_{ij}=\divGammaIJ\mat p_{ij}$
with $\varkappa$ being the curvature of the fiber and $\vek c_{ij}$
the unit normal vector pointing towards the center of the circle of
curvature with radius $\nicefrac{1}{\varkappa}$. Note that for \emph{in-plane}
tensor functions $\mat A_{\ManIJ}=\mat p_{ij}\cdot\mat A\cdot\mat p_{ij}$,
the curvature term vanishes due to $\mat A_{\ManIJ}\cdot\divGammaIJ\mat p_{ij}=\vek0$.

When integrating over all fibers $\ManIJ$ in $\Omega$, using the
co-area formulas from above and restricting to in-plane tensors $A_{\ManIJ}$,
we obtain
\begin{equation}
\int_{\Omega}\!\vek u\ScalProd\divGammaIJ\mat A_{\ManIJ}\!\cdot\!\Vert\vek t_{ij}^{\star}\Vert\,\mathrm{d}\Omega=-\int_{\Omega}\!\gradGammaDirIJ\vek u\ScalProdMat\mat A_{\ManIJ}\!\cdot\!\Vert\vek t_{ij}^{\star}\Vert\,\mathrm{d}\Omega+\int_{\partial\Omega}\!\vek u\ScalProd(\mat A_{\ManIJ}\!\cdot\!\vek m)\!\cdot\!\Vert\vek t_{ij}^{\star}\Vert\,\mathrm{d}\partial\Omega,\label{eq:DivTheoremTensorBTFFiber}
\end{equation}
which is later needed for the weak formulation of the mechanical equilibrium
in finite strain theory. There, we also need the standard divergence
theorem for the isotropic bulk material which is recalled as
\begin{equation}
\int_{\Omega}\!\vek u\ScalProd\divOmega\mat A\,\mathrm{d}\Omega=-\int_{\Omega}\!\gradOmega\vek u\ScalProdMat\mat A\,\mathrm{d}\Omega+\int_{\partial\Omega}\!\vek u\ScalProd(\mat A\cdot\vek m)\,\mathrm{d}\partial\Omega,\label{eq:DivTheoremTensorBulk}
\end{equation}
where only bulk differential operators are involved.

\section{Mechanical setup in finite strain theory\label{X_MechanicalModel}}

\subsection{Undeformed and deformed configurations\label{XX_Configurations}}

In finite strain or large displacement theory, we distinguish an undeformed
material configuration and a deformed spatial configuration. With
\emph{configuration} we refer to some three-dimensional bulk domain\emph{
}including \emph{all} implicitly defined fiber families via pairs
of level-set functions as outlined in the previous section. As usual
in finite strain theory, uppercase letters are used for quantities
in the undeformed configuration and lowercase letters for the deformed
configuration.

\begin{figure}
\centering

\subfigure[selected fiber $\Gamma_{\vek X,ij}^{ab}$ and $\Gamma_{\vek x,ij}^{ab}$]{\includegraphics[width=0.49\textwidth]{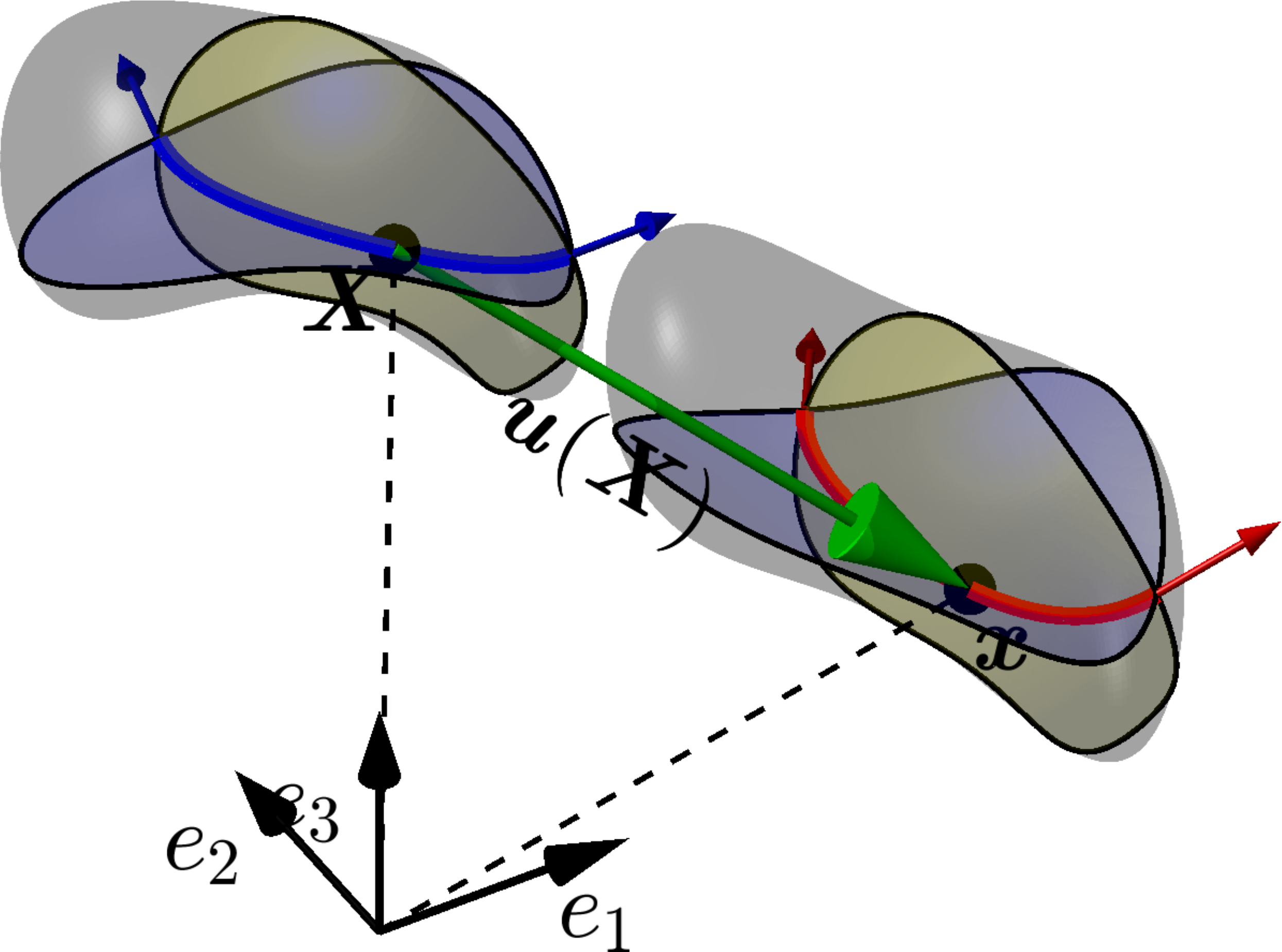}}\hfill\subfigure[fiber family $\ManUndef$ and $\ManDef$]{\includegraphics[width=0.45\textwidth]{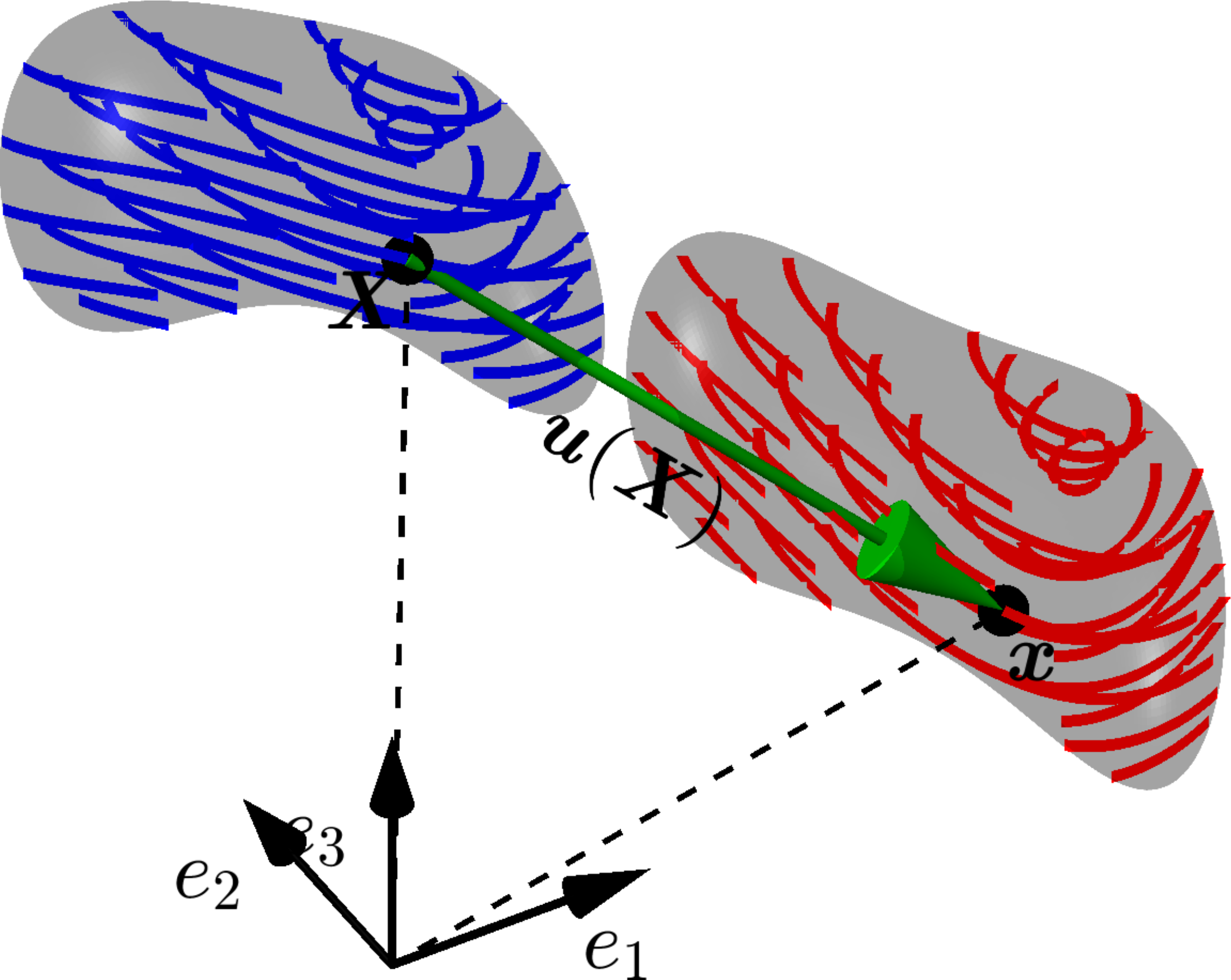}}

\caption{\label{fig:Mechanics}Undeformed \emph{material} configuration and
deformed \emph{spatial} configuration, connected by the displacement
field $\vek u$. The bulk domains $\Omega_{\vek X}$ and $\Omega_{\vek x}$
are shown in gray, the undeformed fibers are blue and the deformed
fibers red: (a) focuses on a selected fiber $\Gamma_{\vek X,ij}^{ab}$
in $\Omega_{\vek X}$ and $\Gamma_{\vek x,ij}^{ab}$ in $\Omega_{\vek x}$,
(b) on the whole fiber family $\ManUndef$ and $\ManDef$.}
\end{figure}

The undeformed and deformed bulk domains are called $\Omega_{\vek X}$
and $\Omega_{\vek x}$, respectively, and related via the displacement
field $\vek u$ as
\[
\Omega_{\vek x}=\left\{ \vek x=\vek X+\vek u\left(\vek X\right),\vek X\in\Omega_{\vek X}\right\} .
\]
We refer to single fibers in the undeformed configuration as $\Gamma_{\vek X,ij}^{ab}$
using Eq.~(\ref{eq:SingleFiber}) with the level-set functions evaluated
in the undeformed bulk domain $\Omega_{\vek X}$. A whole fiber family
in $\Omega_{\vek X}$ implied by some pair $\left\{ \phi_{i}\left(\vek X\right),\phi_{j}\left(\vek X\right)\right\} $
is labeled $\ManUndef$ following Eq.~(\ref{eq:FiberFamily}). Instead,
in the deformed configuration, we write $\Gamma_{\vek x,ij}^{ab}$
for single fibers and $\ManDef$ for fiber families implied by $\left\{ \phi_{i}\left(\vek x\right),\phi_{j}\left(\vek x\right)\right\} $,
respectively. Note that $\ManUndef$ and $\ManDef$ are also related
via the displacement field,
\[
\ManDef=\left\{ \vek x=\vek X+\vek u\left(\vek X\right),\vek X\in\ManUndef\right\} .
\]
Illustratively, plotting selected isolines for constant values $a\in\mathbb{R}$
for $\phi_{i}\left(\vek X\right)$ and $b\in\mathbb{R}$ for $\phi_{j}\left(\vek X\right)$
in $\Omega_{\vek X}$ shows some undeformed fibers whereas plotting
the same isolines with respect to $\phi_{i}\left(\vek x\right)$ and
$\phi_{j}\left(\vek x\right)$ in $\Omega_{\vek x}$ represents the
resulting deformed fibers, see Fig.~\ref{fig:Mechanics}.

The geometric quantities and differential operators formulated in
Section \ref{X_Preliminaries} extend straightforwardly to the mechanical
setup outlined here with only small distinctions in the notation to
specify whether these quantities relate to the undeformed or deformed
situation. They are shortly summarized in Table \ref{tab:ImplicitManifolds}.
The bulk domains $\Omega_{\vek X}$ and $\Omega_{\vek x}$ feature
boundaries $\partial\Omega_{\vek X}$ and $\partial\Omega_{\vek x}$
with unit normal vectors $\vek M$ and $\vek m$, respectively. $\vek N_{i}$
and $\vek n_{i}$ are the respective unit normal vectors on the level
sets of $\phi_{i}$ in the bulk domains $\Omega_{\vek X}$ and $\Omega_{\vek x}$.
$\vek T_{\!ij}$ and $\vek t_{ij}$ are the resulting tangent vectors
of the fibers $\ManUndef$ and $\ManDef$, and $\mat P_{ij}$ and
$\mat p_{ij}$ the corresponding projectors, see Eqs.~(\ref{eq:TangVector_t})
and (\ref{eq:Projector}), respectively.

\begin{table}
\begin{tabular}{|c|c|c|}
\hline 
 & undef. material configuration & def. spatial configuration\tabularnewline
\hline 
\hline 
bulk domain & $\begin{array}{l}
\Omega_{\vek X}\subset\mathbb{R}^{d}\\
\text{with boundary }\partial\Omega_{\vek X}
\end{array}$ & $\begin{array}{l}
\Omega_{\vek x}=\left\{ \vek x\!=\!\vek X\!+\vek u,\vek X\in\Omega_{\vek X}\right\} \\
\text{with boundary }\partial\Omega_{\vek x}
\end{array}$\tabularnewline
\hline 
level-set functions & $\phi_{i}\left(\vek X\right),\;\vek X\in\Omega_{\vek X}$ & $\phi_{i}\left(\vek x\right),\;\vek x\in\Omega_{\vek x}$\tabularnewline
\hline 
$\begin{array}{l}
\text{pair of level-}\\
\text{set functions}
\end{array}$ & $\left\{ \phi_{i}\left(\vek X\right),\phi_{j}\left(\vek X\right)\right\} $
with $i\neq j$ & $\left\{ \phi_{i}\left(\vek x\right),\phi_{j}\left(\vek x\right)\right\} $
with $i\neq j$\tabularnewline
\hline 
selected fiber & $\begin{array}{l}
\Gamma_{\vek X,ij}^{ab}=\left\{ \vek X\in\Omega_{\vek X}:\phi_{i}(\vek X)=a\right.\\
\left.\text{and }\phi_{j}(\vek X)=b,i\neq j\right\} 
\end{array}$ & $\Gamma_{\vek x,ij}^{ab}=\left\{ \vek x\!=\!\vek X\!+\vek u,\vek X\in\Gamma_{\vek X,ij}^{ab}\right\} $\tabularnewline
\hline 
fiber family & $\begin{array}{l}
\ManUndef=\left\{ \Gamma_{\vek X,ij}^{ab}:\phi_{i}^{\min}\leq a\leq\phi_{i}^{\max}\right.\\
\left.\text{and }\phi_{j}^{\min}\leq b\leq\phi_{j}^{\max},i\neq j\right\} 
\end{array}$ & $\begin{array}{l}
\ManDef=\left\{ \Gamma_{\vek x,ij}^{ab}:\phi_{i}^{\min}\leq a\leq\phi_{i}^{\max}\right.\\
\left.\text{and }\phi_{j}^{\min}\leq b\leq\phi_{j}^{\max},i\neq j\right\} 
\end{array}$\tabularnewline
\hline 
$\begin{array}{l}
\text{unit normal vectors}\\
\text{w.r.t. bulk domain}
\end{array}$ & $\vek M\;\text{on}\;\partial\Omega_{\vek X}$ & $\vek m\;\text{on}\;\partial\Omega_{\vek x}$\tabularnewline
\hline 
\textit{bulk} def.~gradient & \multicolumn{2}{c|}{$\mat F_{\Omega}=\GradOmega\vek x\left(\vek X\right)=\mat I+\GradOmega\vek u\!\left(\vek X\right)$}\tabularnewline
\hline 
$\begin{array}{l}
\text{(unit) normal vectors}\\
\text{w.r.t. level sets}
\end{array}$ & $\vek N_{i}=\frac{\vek N_{i}^{\star}}{\lVert\vek N_{i}^{\star}\rVert},\;\vek N_{i}^{\star}=\GradOmega\phi_{i}$ & $\vek n_{i}=\frac{\vek n_{i}^{\star}}{\lVert\vek n_{i}^{\star}\rVert},\;\vek n_{i}^{\star}=\mat F_{\Omega}^{-\mathrm{T}}\cdot\vek N_{i}^{\star}$\tabularnewline
\hline 
(unit) tangent vectors & $\vek T_{ij}=\frac{\vek T_{ij}^{\star}}{\lVert\vek T_{ij}^{\star}\rVert},\;\vek T_{ij}^{\star}=\vek N_{i}^{\star}\times\vek N_{j}^{\star}$ & $\vek t_{ij}=\frac{\vek t_{ij}^{\star}}{\lVert\vek t_{ij}^{\star}\rVert},\;\vek t_{ij}^{\star}=\vek n_{i}^{\star}\times\vek n_{j}^{\star}$\tabularnewline
\hline 
projectors & $\mat P_{ij}=\vek T_{ij}\otimes\vek T_{ij}$ & $\mat p_{ij}=\vek t_{ij}\otimes\vek t_{ij}$\tabularnewline
\hline 
fiber stretch $\lambda_{1}^{\ManIJ}$ & \multicolumn{2}{c|}{$\lambda_{1}^{\ManIJ}=\frac{\lVert\vek t_{ij}^{\star}\rVert}{\lVert\vek T_{ij}^{\star}\rVert}\cdot\det\mat F_{\Omega}=\vek t_{ij}^{\mathrm{T}}\cdot\mat F_{\ManIJ}\cdot\vek T_{ij}$}\tabularnewline
\hline 
$\begin{array}{l}
\text{tangential gradient}\\
\text{of scalar function}
\end{array}$ & $\GradGammaIJ f=\mat P_{ij}\cdot\GradOmega f$ & $\gradGammaIJ f=\mat p_{ij}\cdot\gradOmega f$\tabularnewline
\hline 
$\begin{array}{l}
\text{dir. tang. gradient}\\
\text{of vector function}
\end{array}$ & $\GradGammaDirIJ\vek u=\GradOmega\vek u\cdot\mat P_{ij}$ & $\gradGammaDirIJ\vek u=\gradOmega\vek u\cdot\mat p_{ij}$\tabularnewline
\hline 
$\begin{array}{l}
\text{cov. tang. gradient}\\
\text{of vector function}
\end{array}$ & $\GradGammaCovIJ\vek u=\mat P_{ij}\cdot\GradOmega\vek u\cdot\mat P_{ij}$ & $\gradGammaCovIJ\vek u=\mat p_{ij}\cdot\gradOmega\vek u\cdot\mat p_{ij}$\tabularnewline
\hline 
$\begin{array}{l}
\text{relation between}\\
\text{tangential gradients}
\end{array}$ & $\GradGammaIJ f=\mat P_{ij}\cdot\mat F_{\Omega}^{\mathrm{T}}\cdot\gradGammaIJ f$ & $\gradGammaIJ f=\mat p_{ij}\cdot\mat F_{\Omega}^{-\mathrm{T}}\cdot\GradGammaIJ f$\tabularnewline
\hline 
\textit{fiber} def.~gradient & \multicolumn{2}{c|}{$\begin{aligned}\mat F_{\ManIJ} & =\GradGammaDirIJ\vek x\left(\vek X\right)=\mat P_{ij}+\GradGammaDirIJ\vek u=\mat F_{\Omega}\cdot\mat P_{ij}\end{aligned}
$}\tabularnewline
\hline 
\end{tabular}\caption{\label{tab:ImplicitManifolds}Geometric quantities and differential
operators in finite strain theory for implicitly defined fibers in
undeformed and deformed bulk domains, $\Omega_{\vek X}$ and $\Omega_{\vek x}$.}
\end{table}

\subsection{Deformation gradients\label{XX_DeformationGradients}}

With the displacement field $\vek u\left(\vek X\right):\mathbb{R}^{3}\rightarrow\mathbb{R}^{3}$
, and $\vek x=\vek X+\vek u\left(\vek X\right)$, the resulting \emph{bulk
deformation gradient} is
\begin{equation}
\mat F_{\Omega}=\GradOmega\vek x\left(\vek X\right)=\mat I+\GradOmega\vek u\left(\vek X\right),\label{eq:ClassicalDeformationGradient}
\end{equation}
where $\mat I$ is a $(3\times3)$ identity matrix. Note that $\GradOmega$
(with uppercase letter ``G'') is the classical gradient with respect
to the undeformed bulk domain $\Omega_{\vek X}$, and $\gradOmega$
(with lowercase letter ``g'') with respect to $\Omega_{\vek x}$.
As such, we have for a scalar function $f\!\left(\vek X\right)$,
the classical bulk gradients $\GradOmega f$ and $\gradOmega f=\mat F_{\Omega}^{-\mathrm{T}}\cdot\GradOmega f$.
Analogously, the bulk gradients with respect to a vector function
$\vek u\!\left(\vek X\right)$ are $\GradOmega\vek u$ and $\gradOmega\vek u=\GradOmega\vek u\cdot\mat F_{\Omega}^{-1}$.

Similarly, also the tangential differential operators relate either
to the fibers in $\ManUndef$ or $\ManDef$. For scalar functions,
there holds
\begin{align*}
\GradGammaIJ f & =\mat P_{ij}\cdot\GradOmega f,\\
\gradGammaIJ f & =\mat p_{ij}\cdot\gradOmega f=\mat p_{ij}\cdot\mat F_{\Omega}^{-\mathrm{T}}\cdot\GradOmega f.
\end{align*}
For directional and covariant tangential gradients of \emph{vector
}functions $\vek u$, we find
\[
\begin{array}{ccc}
\begin{array}{rcl}
\GradGammaDirIJ\vek u & \!\!=\!\! & \GradOmega\vek u\cdot\mat P_{ij},\\
\gradGammaDirIJ\vek u & \!\!=\!\! & \gradOmega\vek u\cdot\mat p_{ij},
\end{array} & \qquad & \begin{array}{rcl}
\GradGammaCovIJ\vek u & \!\!=\!\! & \mat P_{ij}\cdot\GradOmega\vek u\cdot\mat P_{ij},\\
\gradGammaCovIJ\vek u & \!\!=\!\! & \mat p_{ij}\cdot\gradOmega\vek u\cdot\mat p_{ij}.
\end{array}\end{array}
\]
Based on these definitions, the \emph{fiber deformation gradient }$\mat F_{\ManIJ}$
and its ``inverse'' $\mat F_{\ManIJ}^{-1}$, may now be defined
as
\begin{align}
\mat F_{\ManIJ} & =\GradGammaDirIJ\vek x\left(\vek X\right)=\mat P_{ij}+\GradGammaDirIJ\vek u=\mat F_{\Omega}\cdot\mat P_{ij},\label{eq:FiberDeformationGradient}\\
\mat F_{\ManIJ}^{-1} & :=\gradGammaDirIJ\vek X\!\left(\vek x\right)=\mat p_{ij}-\gradGammaDirIJ\vek u=\mat F_{\Omega}^{-1}\cdot\mat p_{ij}\label{eq:FiberDeformationGradientInverse}
\end{align}
Note that $\mat F_{\ManIJ}$ has rank one, so that $\mat F_{\ManIJ}^{-1}$
is not the usual inverse but follows from Eq.~(\ref{eq:FiberDeformationGradientInverse}).
There holds $\mat F_{\ManIJ}^{-1}\cdot\mat F_{\ManIJ}=\mat P_{ij}$
and $\mat F_{\ManIJ}\cdot\mat F_{\ManIJ}^{-1}=\mat p_{ij}$, furthermore,
$\mat F_{\ManIJ}=\mat p_{ij}\cdot\mat F_{\ManIJ}\cdot\mat P_{ij}$
and $\mat F_{\ManIJ}^{-1}=\mat P_{ij}\cdot\mat F_{\ManIJ}^{-1}\cdot\mat p_{ij}$.
The \emph{fiber} and \emph{bulk} deformation gradients, $\mat F_{\ManIJ}$
and $\mat F_{\Omega}$, must not be mixed; for the latter, there holds
$\mat F_{\Omega}^{-1}\cdot\mat F_{\Omega}=\mat I$ as usual.

\subsection{Cauchy-Green tensors and fiber stretch}

The (tangential) right and left Cauchy-Green tensors, $\mat C_{\ManIJ}$
and $\mat b_{\ManIJ}$, with respect to the fiber family $\ManIJ$,
and their inverses are defined as:
\[
\begin{array}{ccc}
\begin{array}{rcl}
\mat C_{\ManIJ} & \!\!=\!\! & \mat F_{\ManIJ}^{\mathrm{T}}\cdot\mat F_{\ManIJ},\\
\mat b_{\ManIJ} & \!\!=\!\! & \mat F_{\ManIJ}\cdot\mat F_{\ManIJ}^{\mathrm{T}},
\end{array} & \qquad & \begin{array}{rcl}
\mat C_{\ManIJ}^{-1} & \!\!=\!\! & \mat F_{\ManIJ}^{\mathrm{-1}}\cdot\mat F_{\ManIJ}^{-\mathrm{T}}=\mat F_{\Omega}^{-1}\cdot\mat p_{ij}\cdot\mat F_{\Omega}^{-\mathrm{T}},\\
\mat b_{\ManIJ}^{-1} & \!\!=\!\! & \mat F_{\ManIJ}^{\mathrm{-\mathrm{T}}}\cdot\mat F_{\ManIJ}^{-1}=\mat p_{ij}\cdot\mat F_{\Omega}^{-\mathrm{T}}\cdot\mat F_{\Omega}^{-1}\cdot\mat p_{ij},
\end{array}\end{array}
\]
with $\mat F_{\ManIJ}^{\mathrm{-1}}$ from Eq.~(\ref{eq:FiberDeformationGradientInverse}).
We find the properties (i) $\mat C_{\ManIJ}=\mat P_{ij}\cdot\mat C_{\ManIJ}\cdot\mat P_{ij}$,
(ii) $\mat b_{\ManIJ}=\mat p_{ij}\cdot\mat b_{\ManIJ}\cdot\mat p_{ij}$,
(iii) $\mat C_{\ManIJ}^{-1}\cdot\mat C_{\ManIJ}=\mat C_{\ManIJ}\cdot\mat C_{\ManIJ}^{-1}=\mat P_{ij}$,
and (iv) $\mat b_{\ManIJ}^{-1}\cdot\mat b_{\ManIJ}=\mat b_{\ManIJ}\cdot\mat b_{\ManIJ}^{-1}=\mat p_{ij}$.

The fiber stretch $\lambda_{1}^{\ManIJ}$ follows as
\begin{align}
\lambda_{1}^{\ManIJ} & =\frac{\lVert\vek t_{ij}^{\star}\rVert}{\lVert\vek T_{ij}^{\star}\rVert}\cdot\det\mat F_{\Omega}=\frac{\lVert\gradOmega\phi_{i}\times\gradOmega\phi_{j}\rVert}{\lVert\GradOmega\phi_{i}\times\GradOmega\phi_{j}\rVert}\cdot\det\mat F_{\Omega},\label{eq:FiberStretch}\\
 & =\vek t_{ij}^{\mathrm{T}}\cdot\mat F_{\ManIJ}\cdot\vek T_{ij}=\sqrt{\mathrm{tr}(\mat C_{\ManIJ})}=\sqrt{\mathrm{tr}(\mat b_{\ManIJ})},\nonumber 
\end{align}
and is also the positive square root of the one non-zero eigenvalue
of $\mat C_{\Gamma}$ (and $\mat b_{\Gamma}$). Some relations between
the above mentioned tensors and the fiber stretch are summarized as:
\[
\begin{array}{ccc}
\begin{array}{rcl}
\mat F_{\ManIJ} & \!\!=\!\! & \lambda_{1}^{\ManIJ}\cdot\vek t_{ij}\varotimes\vek T_{ij},\\
\mat C_{\ManIJ} & \!\!=\!\! & (\lambda_{1}^{\ManIJ})^{2}\cdot\vek T_{ij}\varotimes\vek T_{ij},\\
\mat b_{\ManIJ} & \!\!=\!\! & (\lambda_{1}^{\ManIJ})^{2}\cdot\vek t_{ij}\varotimes\vek t_{ij},
\end{array} & \qquad & \begin{array}{rcl}
\mat F_{\ManIJ}^{-1} & \!\!=\!\! & (\lambda_{1}^{\ManIJ})^{-1}\cdot\vek T_{ij}\varotimes\vek t_{ij},\\
\mat C_{\ManIJ}^{-1} & \!\!=\!\! & (\lambda_{1}^{\ManIJ})^{-2}\cdot\vek T_{ij}\varotimes\vek T_{ij},\\
\mat b_{\ManIJ}^{-1} & \!\!=\!\! & (\lambda_{1}^{\ManIJ})^{-2}\cdot\vek t_{ij}\varotimes\vek t_{ij}.
\end{array}\end{array}
\]

Following \cite{Fries_2020a,Fries_2023a}, we are now ready to adapt
the definition of well-known stress and strain tensors in finite strain
theory with respect to the fibers in the bulk domains.

\subsection{Strain tensors\label{XX_StrainTensors}}

Based on the fiber deformation gradients, the Green--Lagrange and
Euler--Almansi strain tensors with respect to some fiber family implied
by the pair of level-set functions $\left\{ \phi_{i},\phi_{j}\right\} $,
$\mat E_{\ManIJ}$ and $\mat e_{\ManIJ}$, are defined as 
\begin{eqnarray}
\mat E_{\ManIJ} & = & \nicefrac{1}{2}\cdot\left(\mat C_{\ManIJ}-\mat P_{ij}\right),\label{eq:GreenLagrangeCov}\\
\mat e_{\ManIJ} & = & \nicefrac{1}{2}\cdot\left(\mat p_{ij}-\mat b_{\ManIJ}^{-1}\right).\label{eq:EulerAlmansiCov}
\end{eqnarray}
There holds (i) $\mat E_{\ManIJ}=\mat P_{ij}\cdot\mat E_{\ManIJ}\cdot\mat P_{ij}$,
(ii) $\mat e_{\ManIJ}=\mat p_{ij}\cdot\mat e_{\ManIJ}\cdot\mat p_{ij}$
, (iii) $\mat e_{\ManIJ}=\mat F_{\ManIJ}^{-\mathrm{T}}\cdot\mat E_{\ManIJ}\cdot\mat F_{\ManIJ}^{-1}$,
and (iv) $\mat E_{\ManIJ}=\mat F_{\ManIJ}^{\mathrm{T}}\cdot\mat e_{\ManIJ}\cdot\mat F_{\ManIJ}$.
One may also define these strain tensors based on (tangential) gradients
of the displacement field
\begin{align}
\mat E_{\ManIJ} & =\nicefrac{1}{2}\cdot\mat P_{ij}\cdot\left(\GradOmega\vek u+(\GradOmega\vek u)^{\mathrm{T}}+(\GradOmega\vek u)^{\mathrm{T}}\cdot\GradOmega\vek u\right)\cdot\mat P_{ij},\label{eq:GreenLagrangeStrainFibers}\\
 & =\nicefrac{1}{2}\cdot\left(\GradGammaCovIJ\vek u+(\GradGammaCovIJ\vek u)^{\mathrm{T}}+(\GradGammaDirIJ\vek u)^{\mathrm{T}}\cdot\GradGammaDirIJ\vek u\right),\nonumber \\
\mat e_{\ManIJ} & =\nicefrac{1}{2}\cdot\mat p_{ij}\cdot\left(\mat F_{\Omega}^{-\mathrm{T}}\cdot\gradOmega\vek u+(\gradOmega\vek u)^{\mathrm{T}}\cdot\mat F_{\Omega}^{-1}+(\gradOmega\vek u)^{\mathrm{T}}\cdot\gradOmega\vek u\right)\cdot\mat p_{ij},\label{eq:EulerAlmansiStrainFibers}\\
 & =\nicefrac{1}{2}\cdot\left(\mat F_{\ManIJ}^{-\mathrm{T}}\cdot\GradGammaDirIJ\vek u+(\GradGammaDirIJ\vek u)^{\mathrm{T}}\cdot\mat F_{\ManIJ}^{-1}+(\GradGammaDirIJ\vek u)^{\mathrm{T}}\cdot\GradGammaDirIJ\vek u\right).\nonumber 
\end{align}

\subsection{Strain energy functions and stress tensors\label{XX_StressTensors}}

Herein, we assume the fibers (i.e., the fiber families) to be composed
of isotropic and hyperelastic materials and obtain the constitutive
equations based on the existence of elastic energy functions. This
follows the classical approach in (hyperelastic) finite strain or
large displacement theory as, e.g., outlined in \cite{Holzapfel_2000a,Wriggers_2008a,Bertram_2021a,Ogden_1997a}
with focus on mechanical aspects and \cite{Ciarlet_2021a,Marsden_1994a}
with focus on mathematical aspects.

\subsubsection{Incompressible, hyper-elastic fibers\label{XXX_IncomprHyperelastFibers}}

Starting point is the general strain energy function for incompressible
Ogden materials, given as \cite{Ogden_1972a,Ogden_1982a,Ogden_1997a},
\begin{equation}
W_{\Omega}\left(\lambda_{1}^{\Omega},\lambda_{2}^{\Omega},\lambda_{3}^{\Omega}\right)=\sum_{p=1}^{N}\frac{\mu_{p}}{\alpha_{p}}\cdot\left((\lambda_{1}^{\Omega})^{\alpha_{p}}+(\lambda_{2}^{\Omega})^{\alpha_{p}}+(\lambda_{3}^{\Omega})^{\alpha_{p}}-3\right),\label{eq:OgdenBulk3d}
\end{equation}
with $\lambda_{i}^{\Omega}$, $i=1,2,3$, being the principal stretches
of some three-dimensional body. Note that the classical shear modulus
from linear elasticity is related to the material coefficients as
$\mu=\nicefrac{1}{2}\cdot\sum_{p}\mu_{p}\alpha_{p}$. For \emph{incompressible}
fibers, we have $J_{\ManIJ}=\lambda_{1}^{\ManIJ}\cdot\lambda_{2}^{\ManIJ}\cdot\lambda_{3}^{\ManIJ}=1$,
and due to the uniaxial stress state, there holds $\lambda_{2}^{\ManIJ}=\lambda_{3}^{\ManIJ}=(\lambda_{1}^{\ManIJ})^{-\nicefrac{1}{2}}$,
hence,
\begin{equation}
W_{\ManIJ}\left(\lambda_{1}^{\ManIJ}\right)=\sum_{p=1}^{N}\frac{\mu_{p}}{\alpha_{p}}\cdot\left((\lambda_{1}^{\ManIJ})^{\alpha_{p}}+2\cdot(\lambda_{1}^{\ManIJ})^{-\nicefrac{\alpha_{p}}{2}}-3\right).\label{eq:OgdenFiber1d}
\end{equation}
For the definition of the stress tensors, we later need
\[
\frac{\partial W_{\ManIJ}}{\partial\lambda_{1}^{\ManIJ}}=\sum_{p=1}^{N}\mu_{p}\cdot\left((\lambda_{1}^{\ManIJ})^{\alpha_{p}-1}-(\lambda_{1}^{\ManIJ})^{-\nicefrac{\alpha_{p}}{2}-1}\right).
\]
From this general definition, two important classes of materials are
derived. For $N=2$, $\alpha_{1}=2$, $\alpha_{2}=-2$, the model
for (incompressible) Mooney--Rivlin materials is obtained \cite{Mooney_1940a,Rivlin_1948a},
\begin{align}
W_{\ManIJ}\left(\lambda_{1}^{\ManIJ}\right) & =\frac{\mu_{1}}{2}\cdot\left((\lambda_{1}^{\ManIJ})^{2}+2\cdot(\lambda_{1}^{\ManIJ})^{-1}-3\right)-\frac{\mu_{2}}{2}\cdot\left((\lambda_{1}^{\ManIJ})^{-2}+2\cdot\lambda_{1}^{\ManIJ}-3\right),\label{eq:MooneyRivlinFiber1d}\\
\Rightarrow\,\frac{\partial W_{\ManIJ}}{\partial\lambda_{1}^{\ManIJ}} & =\mu_{1}\cdot\left(\lambda_{1}^{\ManIJ}-(\lambda_{1}^{\ManIJ})^{-2}\right)+\mu_{2}\cdot\left((\lambda_{1}^{\ManIJ})^{-3}-1\right).\nonumber 
\end{align}
For $N=1$, $\alpha_{1}=2$, $\mu_{1}=\mu$, the model for (incompressible)
Neo-Hooke materials \cite{Holzapfel_2000a,Wriggers_2008a} follows
as
\begin{equation}
W_{\ManIJ}\left(\lambda_{1}^{\ManIJ}\right)=\frac{\mu}{2}\cdot\left((\lambda_{1}^{\ManIJ})^{2}+2\cdot(\lambda_{1}^{\ManIJ})^{-1}-3\right),\;\Rightarrow\frac{\partial W_{\ManIJ}}{\partial\lambda_{1}^{\ManIJ}}=\mu\cdot\left(\lambda_{1}^{\ManIJ}-(\lambda_{1}^{\ManIJ})^{-2}\right).\label{eq:NeoHookeFiber1d}
\end{equation}

\subsubsection{Compressible fibers as St.\,Venant--Kirchhoff solids\label{XXX_ComprStVenantFibers}}

For an isotropic St.\,Venant--Kirchhoff material model \cite{Holzapfel_2000a,Wriggers_2008a},
the strain energy function of a three-dimensional body is defined
as
\begin{equation}
W_{\Omega}\left(\mat E_{\Omega}\right)=\nicefrac{\Lambda}{2}\cdot\mathrm{tr}\left(\mat E_{\Omega}\right)^{2}+\mu\cdot\mathrm{tr}\left(\mat E_{\Omega}^{2}\right),\label{eq:StVenantBulk3d}
\end{equation}
with $\mat E_{\Omega}=\nicefrac{1}{2}\cdot\left(\mat F_{\Omega}^{\mathrm{T}}\cdot\mat F_{\Omega}-\mat I\right)$,
Lam\'e's first parameter $\Lambda=\frac{2\nu}{1-2\nu}\mu$ and Poisson's
ratio $\nu$; Young's modulus is $E=2\mu\left(1+\nu\right)$. For
\emph{fibers}, it can be shown that
\[
\lambda_{2}^{\ManIJ}=\lambda_{3}^{\ManIJ}=\sqrt{1+\nu\cdot(1-(\lambda_{1}^{\ManIJ})^{2})},
\]
resulting in
\begin{align}
W_{\ManIJ}\left(\lambda_{1}^{\ManIJ}\right) & =\frac{E}{8}\cdot\left((\lambda_{1}^{\ManIJ})^{2}-1\right)^{2},\quad\frac{\partial W_{\Gamma}}{\partial\lambda_{\Gamma}}=\frac{E}{2}\cdot\lambda_{1}^{\ManIJ}\left((\lambda_{1}^{\ManIJ})^{2}-1\right).\label{eq:StVenantFiber1d}
\end{align}

\subsubsection{Stress tensors}

The stress tensors with respect to the fiber family implied by the
level-set pair $\left\{ \phi_{i},\phi_{j}\right\} $ are now defined
as
\begin{align}
\text{2nd Piola-Kirchhoff stress: }\mat S_{\ManIJ} & =\frac{1}{\lambda_{1}^{\ManIJ}}\cdot\frac{\partial W_{\ManIJ}}{\partial\lambda_{1}^{\ManIJ}}\cdot\vek T_{ij}\varotimes\vek T_{ij},\label{eq:StressTensorFiberFamS}\\
\text{1st Piola-Kirchhoff stress: }\mat K_{\ManIJ} & =\mat F_{\ManIJ}\cdot\mat S_{\ManIJ}=\frac{\partial W_{\ManIJ}}{\partial\lambda_{1}^{\ManIJ}}\cdot\vek t_{ij}\varotimes\vek T_{ij},\label{eq:StressTensorFiberFamK}\\
\text{Cauchy stress: }\vek\sigma_{\ManIJ} & =\frac{1}{J_{\ManIJ}}\cdot\mat F_{\ManIJ}\cdot\mat S_{\ManIJ}\cdot\mat F_{\ManIJ}^{\mathrm{T}}=\frac{\lambda_{1}^{\ManIJ}}{J_{\ManIJ}}\cdot\frac{\partial W_{\ManIJ}}{\partial\lambda_{1}^{\ManIJ}}\cdot\vek t_{ij}\varotimes\vek t_{ij},\label{eq:StressTensorFiberFamSig}
\end{align}
with $J_{\ManIJ}=\lambda_{1}^{\ManIJ}\cdot\lambda_{2}^{\ManIJ}\cdot\lambda_{3}^{\ManIJ}$;
there is $J_{\ManIJ}=1$ for the incompressible fibers of Section
\ref{XXX_IncomprHyperelastFibers}, however, $J_{\ManIJ}\neq1$ for
the compressible St.\,Venant--Kirchhoff fibers of Section \ref{XXX_ComprStVenantFibers}.
For the stress tensors, it is easily confirmed that $\mat S_{\ManIJ}=\mat P_{ij}\cdot\mat S_{\ManIJ}\cdot\mat P_{ij}$,
$\vek\sigma_{\ManIJ}=\mat p_{ij}\cdot\vek\sigma_{\ManIJ}\cdot\mat p_{ij}$,
and $\mat K_{\ManIJ}=\mat K_{\ManIJ}\cdot\mat P_{ij}=\mat p_{ij}\cdot\mat K_{\ManIJ}$.

\subsection{Mechanical quantities in the hyperelastic, isotropic bulk material\label{XX_BulkModel}}

The behaviour of the bulk material---into which the potential fiber
families are embedded---is modeled in the usual way in hyperelasticity
\cite{Holzapfel_2000a,Wriggers_2008a,Bertram_2021a,Ogden_1997a}.
Starting point is the bulk deformation gradient $\mat F_{\Omega}$
from Eq.~(\ref{eq:ClassicalDeformationGradient}). The right and
left Cauchy-Green tensors with respect to the isotropic, homogeneous
\emph{bulk} material follow as
\begin{equation}
\mat C_{\Omega}=\mat F_{\Omega}^{\mathrm{T}}\cdot\mat F_{\Omega},\qquad\mat b_{\Omega}=\mat F_{\Omega}\cdot\mat F_{\Omega}^{\mathrm{T}}.\label{eq:CauchyGreenTensorsDomainCb}
\end{equation}
The principal stretches $\lambda_{i}^{\Omega}$, $i=1,2,3$, are the
positive square roots of the eigenvalues of $\mat C_{\Omega}$ (and
$\mat b_{\Omega}$); they are not to be mixed with the $\lambda_{i}^{\ManIJ}$-values
of the fibers as given above. $\vek V_{i}$ are the corresponding
eigenvectors of $\mat C_{\Omega}$ and $\vek v_{i}$ of $\mat b_{\Omega}$.
The Green--Lagrange and Euler--Almansi strain tensors, $\mat E_{\Omega}$
and $\mat e_{\Omega}$, are defined as
\begin{equation}
\mat E_{\Omega}=\nicefrac{1}{2}\cdot\left(\mat C_{\Omega}-\mat I\right),\qquad\mat e_{\Omega}=\nicefrac{1}{2}\cdot\left(\mat I-\mat b_{\Omega}^{-1}\right),\label{eq:StrainTensorsDomainEe}
\end{equation}
with $\mat e_{\Omega}=\mat F_{\Omega}^{-\mathrm{T}}\cdot\mat E_{\Omega}\cdot\mat F_{\Omega}^{-1}$
and $\mat E_{\Omega}=\mat F_{\Omega}^{\mathrm{T}}\cdot\mat e_{\Omega}\cdot\mat F_{\Omega}$,
cf.~Eqs.~(\ref{eq:GreenLagrangeStrainFibers}) and (\ref{eq:EulerAlmansiStrainFibers}).

There are various definitions for strain energy functions $W_{\Omega}\!\left(\lambda_{1}^{\Omega},\lambda_{2}^{\Omega},\lambda_{3}^{\Omega}\right)$
of hyperelastic materials given in the literature, one may, e.g.,
use Eq.~(\ref{eq:OgdenBulk3d}) for the very general class of (incompressible)
Ogden materials, with the usual relations to Mooney--Rivlin and Neo-Hooke
materials as outlined in Section \ref{XXX_IncomprHyperelastFibers}.
For compressible St.\,Venant--Kirchhoff materials, the strain energy
function in Eq.~(\ref{eq:StVenantBulk3d}) is used. Note that the
material parameters (e.g., $\mu_{i}$, $\alpha_{i}$, $\nu$, etc.)
of the bulk material are independent from those chosen for the fiber
families. The following stress tensors are obtained as
\begin{align}
\text{2nd Piola-Kirchhoff stress: }\mat S_{\Omega} & =\sum_{k=1}^{3}\frac{1}{\lambda_{k}^{\Omega}}\cdot\frac{\partial W_{\Omega}}{\partial\lambda_{k}^{\Omega}}\cdot\vek V_{k}\varotimes\vek V_{k},\label{eq:StressTensorDomainS}\\
\text{1st Piola-Kirchhoff stress: }\mat K_{\Omega} & =\mat F_{\Omega}\cdot\mat S_{\Omega}=\sum_{k=1}^{3}\frac{\partial W_{\Omega}}{\partial\lambda_{k}^{\Omega}}\cdot\vek v_{k}\varotimes\vek V_{k},\label{eq:StressTensorDomainK}\\
\text{Cauchy stress: }\vek\sigma_{\Omega} & =\frac{1}{J_{\Omega}}\cdot\mat F_{\Omega}\cdot\mat S_{\Omega}\cdot\mat F_{\Omega}^{\mathrm{T}}=\frac{1}{J_{\Omega}}\cdot\sum_{k=1}^{3}\lambda_{i}\cdot\frac{\partial W_{\Omega}}{\partial\lambda_{k}^{\Omega}}\cdot\vek v_{k}\varotimes\vek v_{k},\label{eq:StressTensorDomainSig}
\end{align}
with $J_{\Omega}=\lambda_{1}^{\Omega}\cdot\lambda_{2}^{\Omega}\cdot\lambda_{3}^{\Omega}$.

\section{Coupled mechanical model and weak form\label{X_CoupledModelAndWeakForm}}

\subsection{Governing equations in strong form and boundary conditions\label{XX_GoverningEquations}}

For some isotropic, homogeneous bulk material with several embedded
fiber families, each implicitly defined by some pair of level-set
functions $\left\{ \phi_{i},\phi_{j}\right\} $, equilibrium in the
\emph{deformed} configuration is expressed in strong form as
\begin{equation}
\divOmega\vek\sigma_{\Omega}\!\left(\vek x\right)+\sum_{(i,j)}\divGammaIJ\vek\sigma_{\ManIJ}^{\star}\!\left(\vek x\right)\cdot\Vert\vek t_{ij}^{\star}\!\left(\vek x\right)\Vert=-\vek f\!\left(\vek x\right)\quad\forall\vek x\in\Omega_{\vek x},\label{eq:EquilibriumDefConfig}
\end{equation}
with $\vek\sigma_{\ManIJ}^{\star}=\lambda_{2}^{\ManIJ}\cdot\lambda_{3}^{\ManIJ}\cdot\vek\sigma_{\ManIJ}$
and $\lambda_{i}^{\ManIJ}$ given in Section \ref{XX_StressTensors},
considering for the area stretch of the fiber cross-sections. It is
important to note that $\divOmega$ involves \emph{classical} derivatives
and $\divGammaIJ$ \emph{tangential} derivatives corresponding to
a fiber family, both with respect to the deformed configuration $\Omega_{\vek x}$.
Furthermore, $\vek t_{ij}^{\star}$ according to Eq.~(\ref{eq:TangVector_t})
is some tangent vector field associated to a deformed fiber family
$\ManDef$. The body forces $\vek f$ in the deformed configuration
may actually be split into two parts, one related to the bulk material
and the other to each fiber family, then, $\vek f=\vek f_{\Omega}+\sum_{(i,j)}\vek f_{\ManIJ}\cdot\Vert\vek t_{ij}^{\star}\Vert$.

Following classical finite strain theory, the equilibrium for any
point in the deformed configuration, $\vek x\in\Omega_{\vek x}$,
as in Eq.~(\ref{eq:EquilibriumDefConfig}) may equivalently be stated
for the respective points in the undeformed configuration, $\vek X\in\Omega_{\vek X}$,
as
\begin{equation}
\DivOmega\mat K_{\Omega}\!\left(\vek X\right)+\sum_{(i,j)}\DivGammaIJ\mat K_{\ManIJ}\!\left(\vek X\right)\cdot\Vert\vek T_{ij}^{\star}\!\left(\vek X\right)\Vert=-\vek F\!\left(\vek X\right)\quad\forall\vek X\in\Omega_{\vek X}.\label{eq:EquilibriumUndefConfig}
\end{equation}
Note that $\DivOmega$ and $\DivGammaIJ$ use derivatives with respect
to $\Omega_{\vek X}$ and $\vek T_{ij}^{\star}$ is a tangent vector
field with respect to some undeformed fiber family $\ManUndef$. There
holds $\DivOmega\mat K_{\Omega}=J_{\Omega}\cdot\divOmega\vek\sigma_{\Omega}$
for the bulk material and $\DivGammaIJ\mat K_{\ManIJ}=\lambda_{1}^{\ManIJ}\cdot\divGammaIJ\vek\sigma_{\ManIJ}^{\star}$
for each fiber family with $\lambda_{1}^{\ManIJ}$ from Eq.~(\ref{eq:FiberStretch}).

The definition of the field equations of the BVP modeling the mechanics
of fiber-embedded continua to be fulfilled $\forall\vek X\in\Omega_{\vek X}$
is now given by (i) the \emph{kinematics} via the strain tensors $\mat E_{\Omega}$
and $\mat E_{\ManIJ}$ from Eqs.~(\ref{eq:StrainTensorsDomainEe})
and (\ref{eq:GreenLagrangeCov}), (ii) the \emph{constitutive equations}
via the stress tensors $\mat K_{\Omega}(\lambda_{i}^{\Omega})$ and
$\mat K_{\ManIJ}(\lambda_{1}^{\ManIJ})$ from Eqs.~(\ref{eq:StressTensorDomainK})
and (\ref{eq:StressTensorFiberFamK}) and (iii) the \emph{equilibrium}
as in Eq.~(\ref{eq:EquilibriumUndefConfig}). One may reformulate
these field equations in the usual way to obtain only one (vector)
field equation for the sought displacements $\vek u$. All other mechanical
quantities may then be obtained as a post-processing step.

For the boundary conditions, we split the boundary of the (un)deformed
bulk domains, $\partial\Omega_{\vek X}$ and $\partial\Omega_{\vek x}$,
into non-overlapping Dirichlet and Neumann parts, respectively. Recall
that $\vek M$ and $\vek m$ are the outwards-pointing unit normal
vectors on $\partial\Omega_{\vek X}$ and $\partial\Omega_{\vek x}$,
respectively. In the deformed configuration, we then have
\begin{align}
\vek u(\vek x) & =\hat{\vek g}(\vek x)\ \text{on}\ \partial\Omega_{\vek x,\mathrm{D}},\label{eq:DirichletBCsDef}\\
\big(\vek\sigma_{\Omega}+\sum_{(i,j)}\vek\sigma_{\ManIJ}^{\star}\cdot\Vert\vek t_{ij}^{\star}\Vert\big)\cdot\vek m & =\hat{\vek h}(\vek x)\ \text{on}\ \partial\Omega_{\vek x,\mathrm{N}},\label{eq:NeumannBCsDef}
\end{align}
where $\hat{\vek g}$ are prescribed displacements and $\hat{\vek h}$
are tractions. The equivalent boundary conditions formulated in the
\emph{un}deformed configuration are
\begin{align}
\vek u(\vek X) & =\hat{\vek G}(\vek X)\ \text{on}\ \partial\Omega_{\vek X,\mathrm{D}},\label{eq:DirichletBCsUndef}\\
\big(\mat K_{\Omega}+\sum_{(i,j)}\mat K_{\ManIJ}\cdot\Vert\vek T_{ij}^{\star}\Vert\big)\cdot\vek M & =\hat{\vek H}(\vek X)\ \text{on}\ \partial\Omega_{\vek X,\mathrm{N}}.\label{eq:NeumannBCsUndef}
\end{align}
With these boundary conditions, the complete second-order boundary
value problem (BVP) for anisotropic, fiber-reinforced materials is
defined.

\subsection{Governing equations in weak form\label{XX_WeakForm}}

It is necessary to state the governing equations in weak form to define
the resulting FEM later. Therefore, the following test and trial function
spaces are introduced, 
\begin{align}
\mathcal{S}_{\vek u} & =\left\lbrace \vek v\in\left[\mathcal{H}^{1}(\Omega_{\vek X})\right]^{d}:\ \vek v=\hat{\vek G}\ \text{on}\ \partial\Omega_{\vek X,\mathrm{D}}\right\rbrace ,\label{eq:TrialFctSpaceCont}\\
\mathcal{V}_{\vek u} & =\left\lbrace \vek v\in\left[\mathcal{H}^{1}(\Omega_{\vek X})\right]^{d}:\ \vek v=\vek0\ \text{on}\ \partial\Omega_{\vek X,\mathrm{D}}\right\rbrace ,\label{eq:TestFctSpaceCont}
\end{align}
where $\mathcal{H}^{1}$ is the Sobolev space of functions with square-integrable
first derivatives. Given pairs of level-set functions $\left\{ \phi_{i},\phi_{j}\right\} $
for the implicit definition of fiber families, the task is to find
$\vek u\in\mathcal{S}_{\vek u}$ such that for all $\vek w\in\mathcal{V}_{\vek u}$,
there holds in the \emph{deformed} configuration,
\begin{equation}
\int_{\Omega_{\vek x}}\!\gradOmega\vek w\ScalProdMat\vek\sigma_{\Omega}+\sum_{(i,j)}(\gradGammaDirIJ\vek w\ScalProdMat\vek\sigma_{\ManIJ}^{\star})\cdot\Vert\vek t_{ij}^{\star}\Vert\,\mathrm{d}\Omega=\int_{\Omega_{\vek x}}\!\vek w\ScalProd\vek f\,\mathrm{d}\Omega+\int_{\partial\Omega_{\vek x,\mathrm{N}}}\!\!\!\!\!\vek w\ScalProd\hat{\vek h}\,\mathrm{d}\partial\Omega,\label{eq:ContWeakFormDef}
\end{equation}
with $\vek\sigma_{\ManIJ}^{\star}=\lambda_{2}^{\ManIJ}\cdot\lambda_{3}^{\ManIJ}\cdot\sigma_{\ManIJ}$.
In the \emph{undeformed} configuration, this is formulated equivalently
as
\begin{equation}
\int_{\Omega_{\vek X}}\!\GradOmega\vek w\ScalProdMat\mat K_{\Omega}+\sum_{(i,j)}(\GradGammaDirIJ\vek w\ScalProdMat\mat K_{\ManIJ})\cdot\Vert\vek T_{ij}^{\star}\Vert\,\mathrm{d}\Omega=\int_{\Omega_{\vek X}}\!\vek w\ScalProd\vek F\,\mathrm{d}\Omega+\int_{\partial\Omega_{\vek X,\mathrm{N}}}\!\!\!\!\!\!\vek w\ScalProd\hat{\vek H}\,\mathrm{d}\partial\Omega.\label{eq:ContWeakFormUndef}
\end{equation}
These weak forms are obtained after the following sequence of steps:
Multiply Eqs.~(\ref{eq:EquilibriumDefConfig}) and (\ref{eq:EquilibriumUndefConfig})
with test functions $\vek w$ and integrate over the deformed or undeformed
bulk domains, $\Omega_{\vek x}$ or $\Omega_{\vek X}$, respectively.
Then, second-order derivatives are avoided after applying the divergence
theorem for the fiber contributions (\ref{eq:DivTheoremTensorBTFFiber})
and the classical divergence theorem for the bulk contribution (\ref{eq:DivTheoremTensorBulk}).
In the resulting boundary terms, the tractions on the Neumann boundary,
$\hat{\vek h}$ and $\hat{\vek H}$, see Eqs.~(\ref{eq:NeumannBCsDef})
and (\ref{eq:NeumannBCsUndef}), are readily identified.

\subsection{Discretized weak form\label{XX_DiscreteWeakForm}}

Let there be a conforming, three-dimensional mesh composed by higher-order
elements of the Lagrange type, discretizing the (undeformed) bulk
domain, $\Omega_{\vek X}^{h}$. Herein, either tetrahedral or hexahedral
elements with equally spaced nodes in the reference element are employed.
The directions of the embedded fiber families are completely independent
of the elements. The nodal coordinates in the undeformed configuration
are labeled $\vek X_{i}$ with $i=1,\dots,n_{q}$ and $n_{q}$ being
the number of nodes in the mesh. The resulting nodal basis functions
$\ShapeFcts\!\left(\vek X\right)$, used as test and trial functions,
span a $C^{0}$-continuous finite element space as
\begin{align}
\mathcal{Q}_{\Omega_{\vek X}}^{h}:=\Big\{ v^{h}\in C^{0}(\Omega_{\vek X}^{h}):\ v^{h}=\sum_{i=1}^{n_{q}}\ShapeFcts(\vek X)\cdot\hat{v}_{i}\text{ with }\hat{v}_{i}\in\mathbb{R}\Big\}\subset\mathcal{H}^{1}(\Omega_{\vek X}^{h})\ .\label{eq:FctSpaceFEM}
\end{align}
$\ShapeFcts(\vek X)$ are obtained from isoparametric mappings from
the three-dimensional reference element to the physical elements.
Furthermore, all level-set functions $\phi_{i}$ are replaced by their
interpolations $\phi_{i}^{h}\left(\vek X\right)\in\mathcal{Q}_{\Omega_{\vek X}}^{h}$
with prescribed nodal values. Based on Eq.~(\ref{eq:FctSpaceFEM}),
the following discrete test and trial function spaces are introduced
\begin{align}
\mathcal{S}_{\Omega_{\vek X}}^{h} & =\left\lbrace \vek v^{h}\in\left[\mathcal{Q}_{\Omega_{\vek X}}^{h}\right]^{d}:\ \vek v^{h}=\hat{\vek G}\ \text{on}\ \partial\Omega_{\vek X,\mathrm{D}}^{h}\right\rbrace ,\label{eq:TrialFctSpaceDiscr}\\
\mathcal{V}_{\Omega_{\vek X}}^{h} & =\left\lbrace \vek v^{h}\in\left[\mathcal{Q}_{\Omega_{\vek X}}^{h}\right]^{d}:\ \vek v^{h}=\vek0\ \text{on}\ \partial\Omega_{\vek X,\mathrm{D}}^{h}\right\rbrace .\label{eq:TestFctSpaceDiscr}
\end{align}
The discrete weak form of Eq.~(\ref{eq:ContWeakFormUndef}) reads
as follows: Given pairs of level-set functions $\left\{ \phi_{i}^{h},\phi_{j}^{h}\right\} $,
body forces $\vek F\in\mathbb{R}^{3}$ in $\Omega_{\vek X}^{h}$,
tractions $\hat{\vek H}\in\mathbb{R}^{3}$ on $\partial\Omega_{\vek X,\text{N}}^{h}$,
find the displacement field $\vek u^{h}\in\mathcal{S}_{\Omega_{\vek X}}^{h}$
such that for all test functions $\vek w^{h}\in\mathcal{V}_{\Omega_{\vek X}}^{h}$,
there holds in $\Omega_{\vek X}^{h}$:
\begin{align}
\int_{\Omega_{\vek X}^{h}}\!\GradOmega\vek w^{h}\ScalProdMat\mat K_{\Omega}(\vek u^{h})+\sum_{(i,j)}(\GradGammaDirIJ\vek w^{h}\ScalProdMat\mat K_{\ManIJ}(\vek u^{h}))\cdot\Vert\vek T_{ij}^{\star}\Vert\,\mathrm{d}\Omega\label{eq:DiscrWeakFormUndef}\\
=\int_{\Omega_{\vek X}^{h}}\!\vek w^{h}\ScalProd\vek F\,\mathrm{d}\Omega+\int_{\partial\Omega_{\vek X,\mathrm{N}}^{h}}\!\!\!\!\!\!\vek w^{h}\ScalProd\hat{\vek H}\,\mathrm{d}\partial\Omega\nonumber 
\end{align}
For brevity, we avoid adding an $h$ also to the discretized geometric
quantities or differential operators, e.g., we do not write $\vek T_{ij}^{\star,h}$
or $\GradOmega^{h}$, although they clearly depend on the mesh in
$\Omega_{\vek X}^{h}$ and level-set functions $\phi_{i}^{h}$. The
sought discrete displacement field $\vek u^{h}(\vek X)$ is obtained
solving a non-linear system of equations for the $n_{\text{DOF}}=3\cdot n_{q}$
nodal values (degrees of freedom) as usual in the context of finite
strain theory.

\section{Numerical results\label{X_NumericalResults}}

Numerical results for continuously embedded fibers in hyperelastic
bulk domains are shown next. We consider three test cases serving
different purposes: Test case 1 highlights the link between continuously
and discretely embedded fibers, test case 2 presents a convergence
study confirming optimal convergence rates, and test case 3 demonstrates
that when the bulk material is neglected, all fibers are completely
decoupled and feature an independent mechanical behaviour. First,
error measures and material parameters are defined.

\subsection{Error measures\label{XX_ErrorMeasures}}

Following e.g.~\cite{Fries_2023a,Kaiser_2024a,Neumeyer_2026b,Zienkiewicz_2013a},
different error measures are investigated, namely measuring (i) the
integrated length of the deformed fiber families, (ii) the error in
the stored elastic energy, and (iii) the residual error.

For the ``integrated length error'' $\varepsilon_{\vek\Gamma_{\!\vek x}}$,
one integrates the (weighted) lengths of the deformed fiber families,
and compares it with analytical results:
\begin{equation}
\epsLength=\left|\mathfrak{D}_{\mathrm{tot}}\left(\vek u\right)-\mathfrak{D}_{\mathrm{tot}}\!\left(\vek u^{h}\right)\right|,\;\text{with }\;\mathfrak{D}_{\mathrm{tot}}=\sum_{(i,j)}\mathfrak{D}_{ij}\left(\vek u\right)=\sum_{(i,j)}\int_{\Omega_{\vek x}}\Vert\vek t_{ij}^{\star}\Vert\,\mathrm{d}\Omega,\label{eq:LevelSetError}
\end{equation}
with $\vek t_{ij}^{\star}$ from Eq.~(\ref{eq:TangVector_t}). How
this is associated to integrating actual lengths of fibers is demonstrated
in the frame of test case 1.

The ``stored energy error'' $\varepsilon_{\Pi}$, see, e.g., \cite[p.~229]{Zienkiewicz_2013a},
compares the total approximated stored elastic energy (of the bulk
domain \emph{and} the embedded fiber families) with the analytical
one,
\begin{align}
\epsEnergy & =\left|\Pi_{\mathrm{tot}}\left(\vek u\right)-\Pi_{\mathrm{tot}}\left(\vek u^{h}\right)\right|,\label{eq:EnergyError}\\
\text{with }\;\Pi_{\mathrm{tot}}\left(\vek u\right) & =\underbrace{\int_{\Omega_{\vek X}}\!\!W_{\Omega}\left(\vek u\right)\,\mathrm{d}\Omega}_{\Pi_{\Omega}\left(\vek u\right)}+\sum_{\left(i,j\right)}\underbrace{\int_{\Omega_{\vek X}}\!\!W_{\ManIJ}\left(\vek u\right)\Vert\vek T_{ij}^{\star}\Vert\,\mathrm{d}\Omega}_{\Pi_{\ManIJ}\left(\vek u\right)},\label{eq:EnergyErrorPiDef}
\end{align}
with $W_{\Omega}$, $W_{\ManIJ}$ from Section \ref{XX_StressTensors}.
The error measures in Eqs.~(\ref{eq:LevelSetError}) and (\ref{eq:EnergyError})
require the knowledge of the analytical displacement field $\vek u\left(\vek X\right)$.
However, herein $\mathfrak{D}_{\mathrm{tot}}\left(\vek u\right)$
and $\Pi_{\mathrm{tot}}\left(\vek u\right)$ are obtained from overkill
approximations based on extremely fine meshes with elements of very
high order. For sufficiently smooth solutions, the expected convergence
rates in these two error measures are $p+1$ with $p$ being the order
of the elements, see also \cite{Fries_2023a,Kaiser_2024a,Neumeyer_2026b,Zienkiewicz_2013a}.

The ``residual error'' $\epsRes$ integrates the error in the equilibrium
as stated in Eq.~(\ref{eq:EquilibriumDefConfig}), that is,
\begin{align}
\epsRes=\; & \sum_{k=1}^{3}\sqrt{\int_{\Omega_{\vek x}}[\;\mathfrak{r}_{k}(\vek u^{h})\;]^{2}\,\mathrm{d}\Omega},\label{eq:ResidualError-1}\\
\text{with }\;\mathfrak{r}(\vek u^{h})=[\mathfrak{r}_{1},\mathfrak{r}_{2},\mathfrak{r}_{3}]^{\mathrm{T}}=\; & \divOmega\vek\sigma_{\Omega}\!\left(\vek x\right)+\sum_{(i,j)}\divGammaIJ\vek\sigma_{\ManIJ}^{\star}\!\left(\vek x\right)\cdot\Vert\vek t_{ij}^{\star}\Vert+\vek f\!\left(\vek x\right).
\end{align}
The residual $\mathfrak{r}(\vek u^{h})$ is obtained from $L_{2}$-projected
stresses $\vek\sigma_{\Omega}$ and $\vek\sigma_{\ManIJ}^{\star}$
at the nodes of the deformed mesh. Then, the divergence terms of the
stress tensors are evaluated based on the gradients of the involved
finite element shape functions. The advantage is that no second-order
derivatives need to be evaluated in this two-step procedure and the
integral in Eq.~(\ref{eq:ResidualError-1}) may be evaluated in the
usual manner. That is, the integration does not need to be restricted
to element interiors as, e.g., in \cite{Fries_2023a,Kaiser_2024a,Neumeyer_2026b}.
As a consequence, also convergence in $\epsRes$ for \emph{linear}
elements can be confirmed which is not the case when second-order
derivatives are explicitly involved. Obviously, this comes at the
price of an additional $L_{2}$-projection. No matter whether second-order
derivatives are directly employed or rather avoided by applying first-order
derivatives to already projected quantities as proposed here, the
expected rate of convergence in $\epsRes$ is $p-1$.

\subsection{Hyperelastic material parameters\label{XX_MaterialParameters}}

Different material models for the bulk material and the fibers are
investigated. Herein, we consider \emph{compressible} bulk materials
based on the general definition of Ogden solids,
\begin{align*}
W_{\Omega,\mathrm{Og}} & =\sum_{p=1}^{N}\frac{\mu_{p}}{\alpha_{p}}\cdot\left(\bar{\lambda}_{1}^{\alpha_{p}}+\bar{\lambda}_{2}^{\alpha_{p}}+\bar{\lambda}_{3}^{\alpha_{p}}-3\right)+W_{\mathrm{vol}}\left(J\right),
\end{align*}
with the deviatoric principal stretches $\bar{\lambda}_{i}=J^{-\nicefrac{1}{3}}\lambda_{i}$
and $W_{\mathrm{vol}}\left(J\right)=\frac{\kappa}{2}\left(J-1\right)^{2}$
with $\kappa$ being the bulk modulus. Concrete specifications of
parameters are based on \cite{Holzapfel_2000a,Wriggers_2008a}: either
a 3-parameter Ogden model, a Mooney--Rivlin model, or a Neo-Hooke
model with the following parameters are employed in the bulk:
\begin{align}
\text{3-param.\,Ogden: } & N=3,\,\left(\mu_{1},\mu_{2},\mu_{3}\right)=\left(0.63,0.0012,-0.01\right)\,\mathrm{\MPa,\,}\label{eq:3-parameter-Ogden parameters}\\
 & \qquad\quad\left(\alpha_{1},\alpha_{2},\alpha_{3}\right)=\left(1.3,5,-2\right),\\
\text{Mooney-Rivlin: } & N=2,\,\left(\mu_{1},\mu_{2}\right)=\left(0.24,-0.1825\right)\,\MPa,\,\left(\alpha_{1},\alpha_{2}\right)=\left(2,-2\right),\label{eq:Mooney-Rivlin parameters}\\
\text{Neo-Hooke: } & N=1,\,\mu_{1}=0.4225\,\MPa,\,\alpha_{1}=2.\label{eq:Neo-Hooke parameters}
\end{align}
It is easily confirmed that the same shear modulus $\mu=\frac{1}{2}\cdot\sum_{p=1}^{N}\mu_{p}\cdot\alpha_{p}=0.4225\,\MPa$
is obtained for the different material models. Assuming a Poisson
number of $\nu=0.3$, there follows for the bulk modulus $\kappa=\frac{2\left(1+\nu\right)}{3\left(1-2\nu\right)}\mu=0.91541\bar{6}\,\MPa$.
It is more common to write the same Mooney--Rivlin and Neo-Hooke
models based on invariants \cite{Holzapfel_2000a,Wriggers_2008a},
i.e., $W_{\Omega,\mathrm{MR}}=\frac{\mu_{1}}{2}\left(\bar{I}_{1}-3\right)-\frac{\mu_{2}}{2}\left(\bar{I}_{2}-3\right)+W_{\mathrm{vol}}\left(J\right)$
and $W_{\Omega,\mathrm{NH}}=\frac{\mu}{2}\left(\bar{I}_{1}-3\right)+W_{\mathrm{vol}}\left(J\right)$,
respectively. In some test cases, the bulk domain is composed by a
St.\,Venant--Kirchhoff solid with $W_{\Omega,\mathrm{SVK}}$ given
in Eq.~(\ref{eq:StVenantBulk3d}) and $\Lambda=\frac{2\nu}{\left(1-2\nu\right)}\mu$.

For the \emph{incompressible} fibers, we assume the strain energy
functions $W_{\ManIJ}$ as in Eq.~(\ref{eq:OgdenFiber1d}) for Ogden
materials, Eq.~(\ref{eq:MooneyRivlinFiber1d}) for Mooney--Rivlin
materials, and Eq.~(\ref{eq:NeoHookeFiber1d}) for Neo-Hooke materials,
again with material parameters given in Eqs.~(\ref{eq:3-parameter-Ogden parameters})
to (\ref{eq:Neo-Hooke parameters}) for simplicity. For \emph{compressible}
fibers composed of a St.\,Venant--Kirchhoff material, $W_{\ManIJ}$
is given in Eq.~(\ref{eq:StVenantFiber1d}). In practical applications,
individual values for the bulk and every fiber family may be specified.

\subsection{Test case 1: Discrete versus continuously embedded fibers\label{XX_Testcase1}}

\begin{figure}
\centering

\subfigure[$\Omega_{\vek X}$ and $\phi_{i}^{\mathrm{min}}$, $\phi_{i}^{\mathrm{max}}$]{\includegraphics[width=0.31\textwidth]{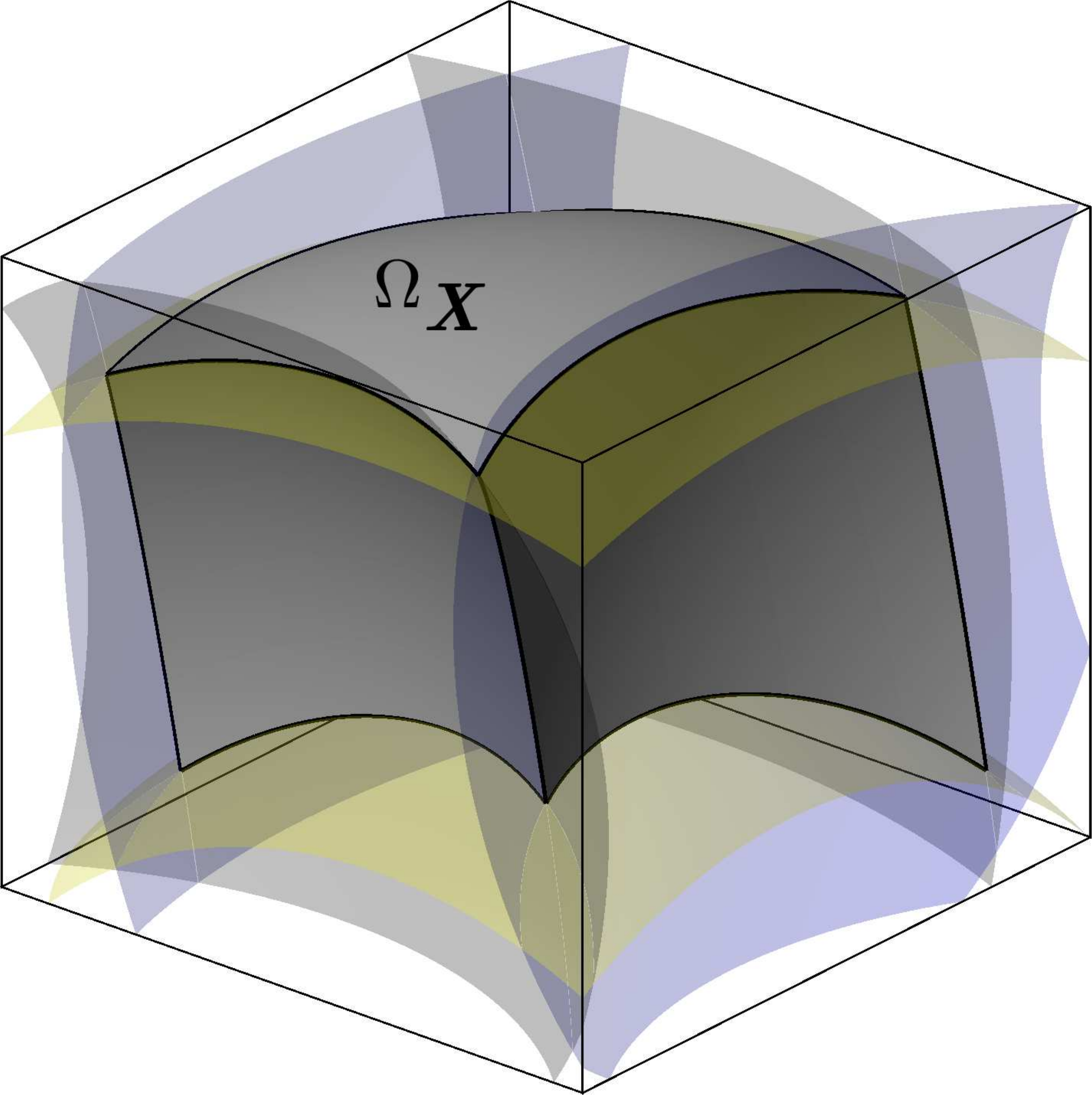}}\qquad\qquad\subfigure[$\Omega_{\vek X}$ and $\Omega_{\vek x}$]{\includegraphics[width=0.35\textwidth]{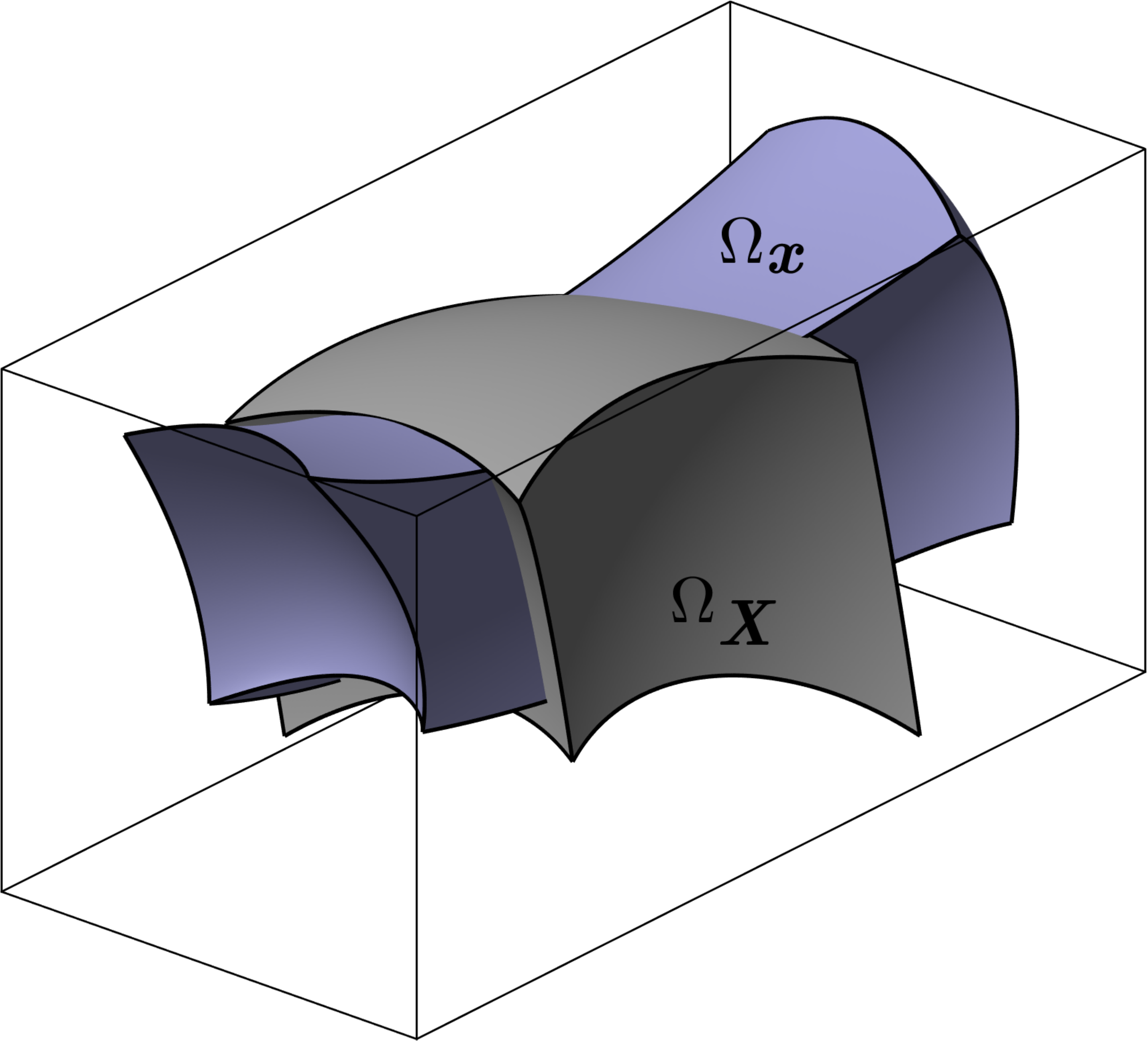}}

\subfigure[$\phi_{1}$]{\includegraphics[width=0.23\textwidth]{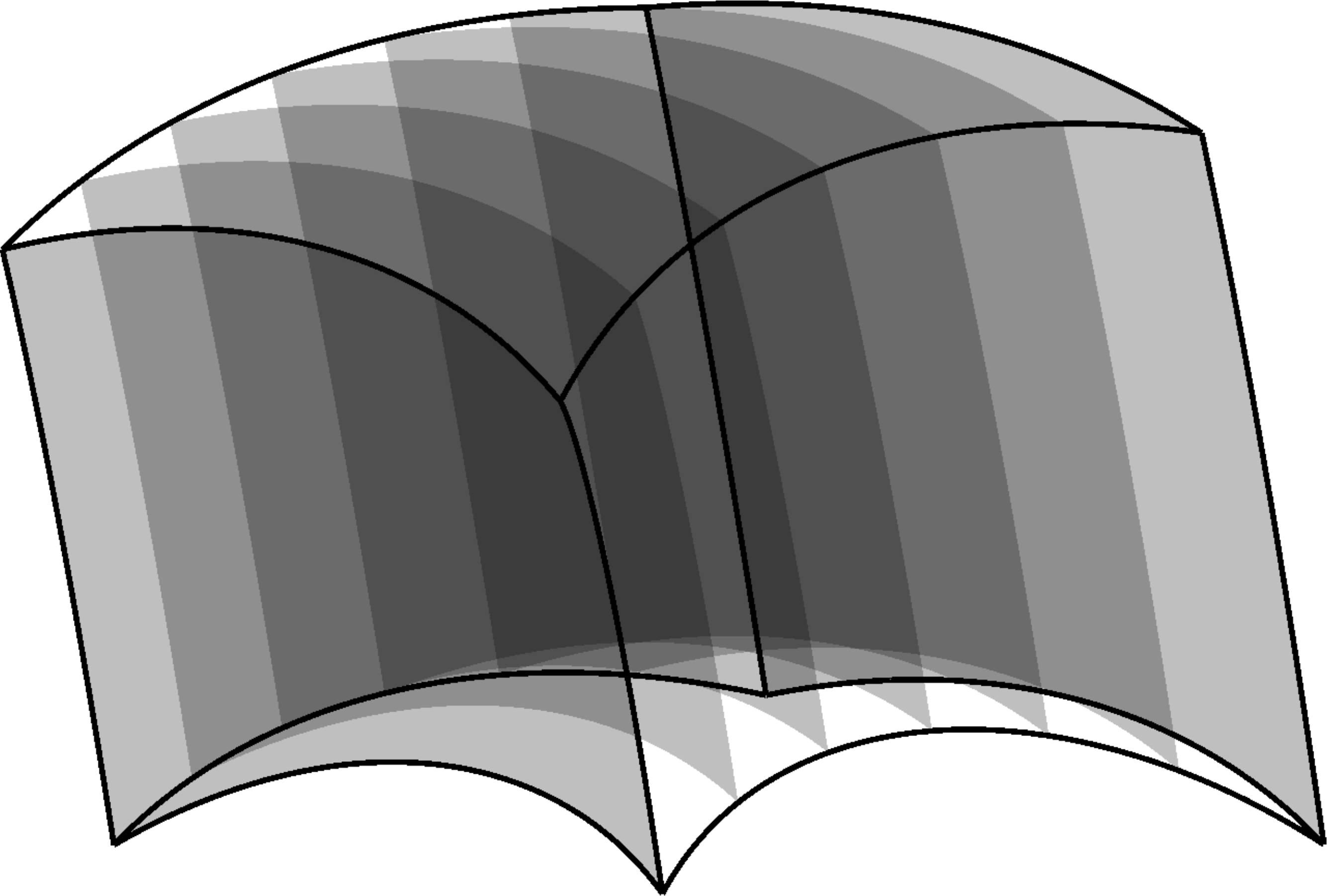}}\hfill\subfigure[$\phi_{2}$]{\includegraphics[width=0.23\textwidth]{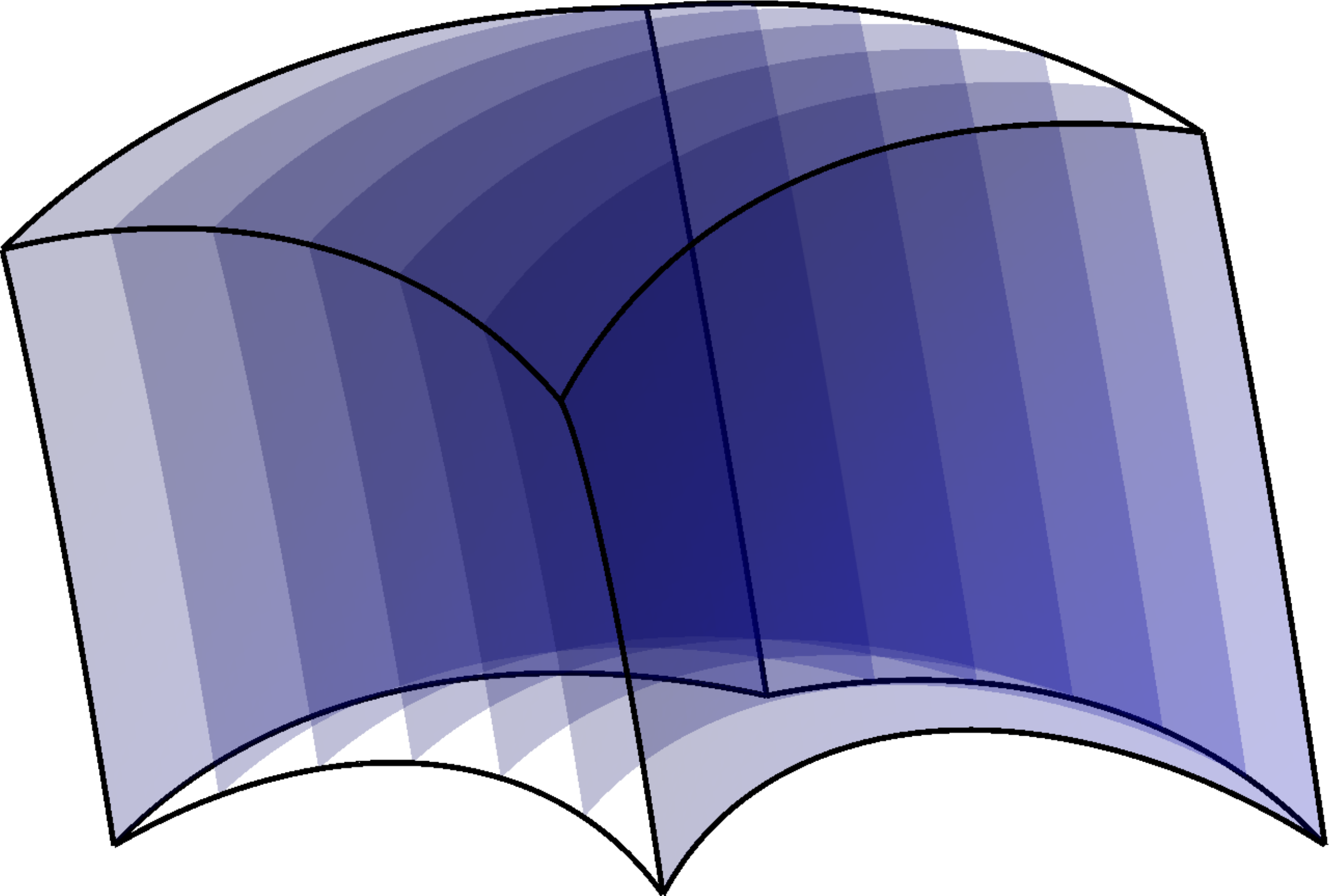}}\hfill\subfigure[$\phi_{3}$]{\includegraphics[width=0.23\textwidth]{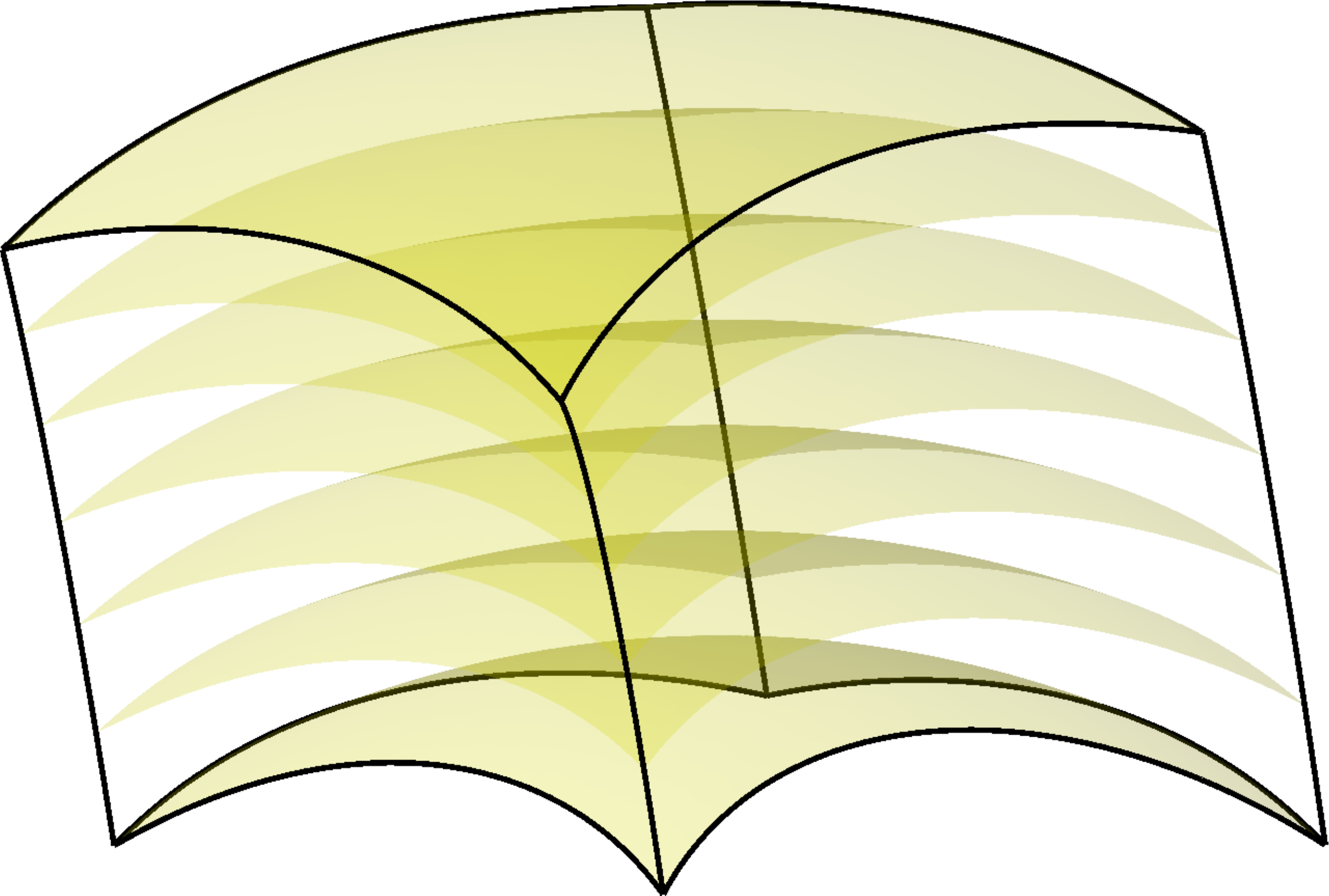}}\hfill\subfigure[$\vek\Gamma_{\!\!\vek X}^{12}$, $\vek\Gamma_{\!\!\vek X}^{13}$, and $\vek\Gamma_{\!\!\vek X}^{23}$]{\includegraphics[width=0.23\textwidth]{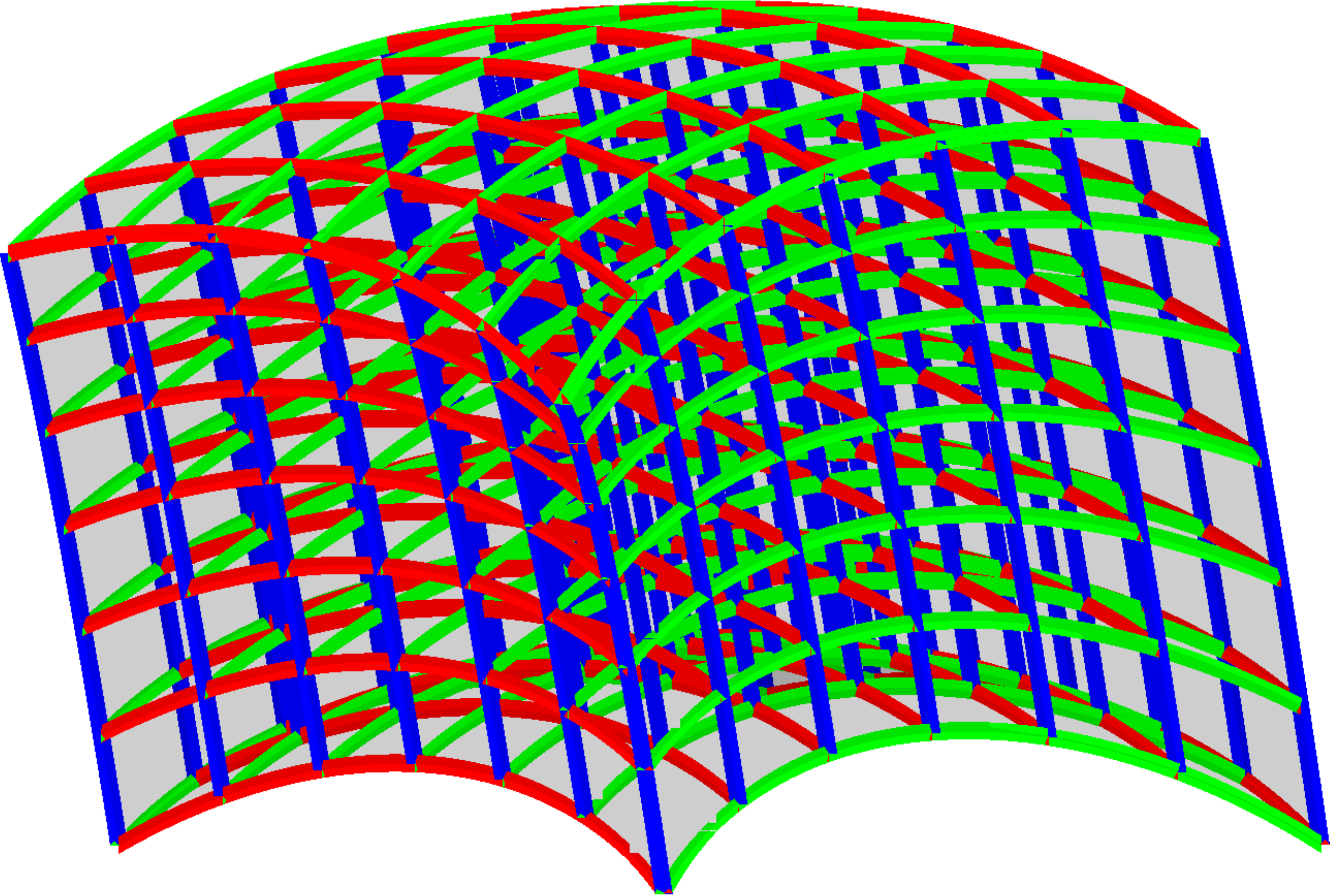}}

\caption{\label{fig:TC2_Setup}Setup of test case 1: (a) The undeformed bulk
domain $\Omega_{\vek X}$ implied by three level-set intervals, (b)
the undeformed and deformed bulk domains $\Omega_{\vek X}$ (gray)
and $\Omega_{\vek x}$ (blue). Selected isosurfaces of $\phi_{i}$
are seen in (c), (d), (e), respectively. Finally, (f) shows the implied
fiber families $\vek\Gamma_{\!\!\vek X}^{12}$ (blue), $\vek\Gamma_{\!\!\vek X}^{13}$
(red), and $\vek\Gamma_{\!\!\vek X}^{23}$ (green).}
\end{figure}

For the first test case, the aim is to demonstrate the link between
discrete fibers and continuously embedded fibers, each coupled to
the same bulk solid. When the number of discrete fibers goes to infinity
(while proportionally shrinking their cross-sections), the homogenized
fiber setting is recovered. The bulk domain and the embedded fibers
are based on the following three level-set functions:
\begin{align}
\phi_{i}\left(\vek X\right) & =\left\Vert \vek X-\vek X_{i}^{\star}\right\Vert -R^{\star},\quad i=1,2,3,\label{eq:LevelSetSphere}
\end{align}
with
\[
\vek X_{1}^{\star}=\left[\begin{array}{c}
-R^{\star}\\
\frac{7}{10}\\
-\frac{7}{9}
\end{array}\right],\quad\vek X_{2}^{\star}=\left[\begin{array}{c}
-\frac{7}{11}\\
-R^{\star}\\
\frac{7}{8}
\end{array}\right],\quad\vek X_{3}^{\star}=\left[\begin{array}{c}
-\frac{7}{12}\\
-\frac{7}{9}\\
-R^{\star}
\end{array}\right],\quad R^{\star}=7.
\]
The undeformed bulk domain $\Omega_{\vek X}$ results as
\begin{equation}
\Omega_{\vek X}=\left\{ \vek X:\,\phi_{i}^{\mathrm{min}}\leq\phi_{i}(\vek X)\leq\phi_{i}^{\mathrm{max}},\;i=1,2,3\right\} \label{eq:TC1_BulkDomain}
\end{equation}
with
\begin{equation}
\left\{ \phi_{1}^{\mathrm{min}},\phi_{1}^{\mathrm{max}}\right\} =\left\{ -\nicefrac{3}{2},3\right\} ,\quad\left\{ \phi_{2}^{\mathrm{min}},\phi_{2}^{\mathrm{max}}\right\} =\left\{ -1,3\right\} ,\quad\left\{ \phi_{3}^{\mathrm{min}},\phi_{3}^{\mathrm{max}}\right\} =\left\{ -1,\nicefrac{5}{2}\right\} ,\label{eq:TC1_MinMaxValues}
\end{equation}
and is shown in Fig.~\ref{fig:TC2_Setup}(a). Some selected isosurfaces
of the level-set functions $\phi_{i}$ in $\Omega_{\vek X}$ are seen
in Figs.~\ref{fig:TC2_Setup}(c) to (e). These level-set functions
imply the three fiber families $\vek\Gamma_{\!\!\vek X}^{12}$, $\vek\Gamma_{\!\!\vek X}^{13}$,
and $\vek\Gamma_{\!\!\vek X}^{23}$ shown in Fig.~\ref{fig:TC2_Setup}(f).
The deformed configuration $\Omega_{\vek x}$ results from a prescribed
displacement field of
\[
\vek u(\vek X)=\left[\begin{array}{c}
X\\
-\frac{1}{4}Y\\
\frac{1}{5}X^{2}+\frac{1}{10}\sin Y-\frac{1}{5}Z
\end{array}\right],
\]
see Fig.~\ref{fig:TC2_Setup}(b) for a graphical representation.
Prescribing the displacement field for the first test case also improves
reproducibility of the proposed method as benchmark values may be
recovered more easily. Instead, all remaining test cases later will
obtain the displacement field from solving the respective boundary
value problem based on the weak form introduced in Section \ref{XX_DiscreteWeakForm}.

\paragraph*{The continuous fiber setting.}

First, the situation is assessed for continuously embedded fibers,
as proposed in this work. Reference values are obtained via extremely
fine, very high-order meshes. It is straightforward to compute the
integrated fiber lengths $\mathfrak{D}_{ij}\!\left(\vek u\right)$
of each fiber family $\ManDef$ according to Eq.~(\ref{eq:LevelSetError})
which, for a given displacement field, is independent of the bulk
and fiber materials. There follows
\begin{align*}
\mathfrak{D}_{\mathrm{tot}}\left(\vek u\right) & =\mathfrak{D}_{12}\!\left(\vek u\right)+\mathfrak{D}_{13}\!\left(\vek u\right)+\mathfrak{D}_{23}\!\left(\vek u\right),\\
 & =61.58459376543+53.84346379964+134.39758109824,\\
 & =249.82563866331\;\si{\meter\cubed}.
\end{align*}
Next, we compute the stored elastic energy $\Pi_{\mathrm{tot}}\left(\vek u\right)$
based on Eq.~(\ref{eq:EnergyError}) for the continuously embedded
fibers, which is material dependent. For the case of the bulk domain
\emph{and} the three fiber families being composed of compressible
St.\,Venant--Kirchhoff solids, there follows
\begin{align*}
\Pi_{\mathrm{tot}}\left(\vek u\right) & =\int_{\Omega_{\vek X}}W_{\Omega}\,\mathrm{d}\Omega+\int_{\Omega_{\vek X}}W_{\vek\Gamma_{\!12}}\,\mathrm{d}\Omega+\int_{\Omega_{\vek X}}W_{\vek\Gamma_{\!13}}\,\mathrm{d}\Omega+\int_{\Omega_{\vek X}}W_{\vek\Gamma_{\!23}}\,\mathrm{d}\Omega,\\
 & =129.6150531119+1.3684398348+1.1814637221+75.3306581795,\\
 & =207.4956148483\;\MNm.
\end{align*}
For other combinations of bulk and fiber materials, the resulting
reference values for $\Pi_{\mathrm{tot}}\left(\vek u\right)$ are
given in Table \ref{tab:TC1_RefValues}.

\begin{table}
\centering%
\begin{tabular}{|l|l|r|}
\hline 
bulk material & fiber material & $\Pi_{\mathrm{tot}}$ in $\MNm$\tabularnewline
\hline 
\hline 
compr.~St.~Venant & compr.~St.~Venant & $207.4956148483$\tabularnewline
\hline 
compr.~St.~Venant & incompr.~Neo-Hooke & $160.0571098830$\tabularnewline
\hline 
compr.~St.~Venant & incompr.~Mooney--Rivlin & $156.0983064820$\tabularnewline
\hline 
compr.~St.~Venant & incompr.~Ogden & $156.9582739260$\tabularnewline
\hline 
compr.~Neo-Hooke & incompr.~Neo-Hooke & $60.8134033893$\tabularnewline
\hline 
compr.~Mooney--Rivlin & incompr.~Mooney--Rivlin & $52.2933077514$\tabularnewline
\hline 
compr.~Ogden & incompr.~Ogden & $54.2043528709$\tabularnewline
\hline 
\end{tabular}\caption{\label{tab:TC1_RefValues}Reference values for the stored elastic
energy $\Pi_{\mathrm{tot}}\left(\vek u\right)$ for test case 1 with
different bulk and fiber materials.}

\end{table}

\begin{figure}
\centering

\subfigure[convergence in $\epsLength$]{\includegraphics[width=0.45\textwidth]{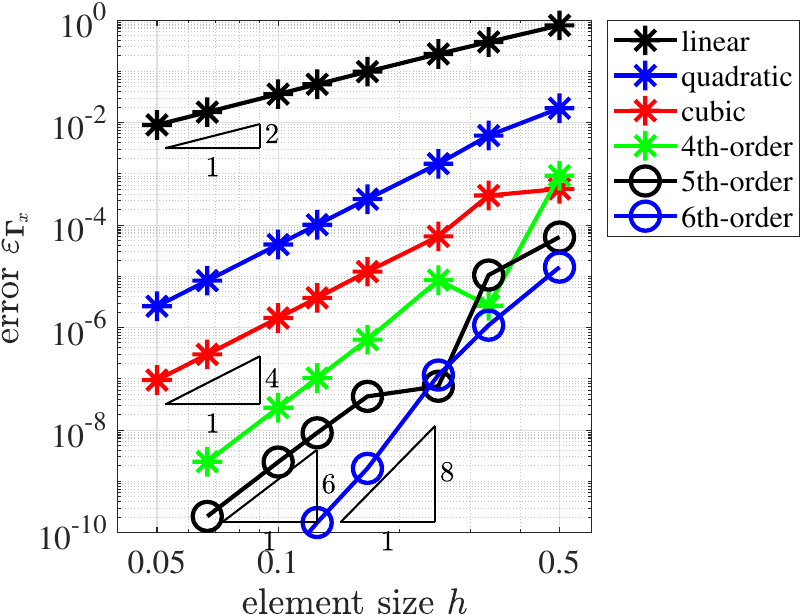}}\hfill\subfigure[convergence in $\epsEnergy$]{\includegraphics[width=0.45\textwidth]{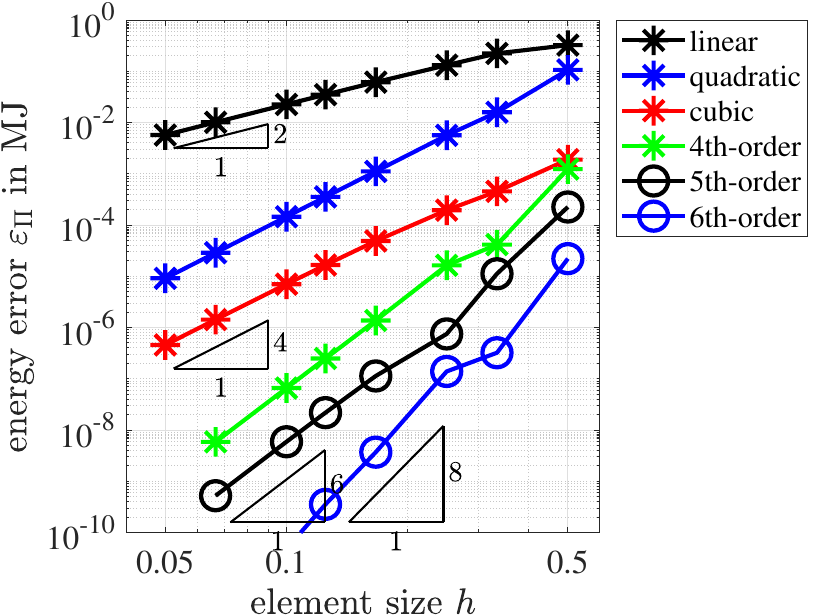}}

\caption{\label{fig:TC2_ResConvBTF}Convergence results for test case 1 with
\emph{continuously} embedded fibers; (a) convergence in $\epsLength$
and (b) in $\epsEnergy$.}
\end{figure}

First, we confirm higher-order convergence rates towards the reference
values when employing sequences of meshes with different resolutions
and orders (from 1 to 6). Convergence results are seen in Fig.~\ref{fig:TC2_ResConvBTF}(a)
for the integrated length error $\epsLength$ from Eq.~(\ref{eq:LevelSetError})
and (b) for the energy error $\epsEnergy$ from Eq.~(\ref{eq:EnergyError}),
respectively. Note that $\epsLength$ is the same for all material
combinations, however, for $\epsEnergy$, only the 3-parameter Ogden
material in the bulk and fibers is considered as all other material
combinations behave in qualitatively the same way as shown in Fig.~\ref{fig:TC2_ResConvBTF}(b).
Optimal convergence rates of at least $p+1$ are confirmed in $\epsLength$
and $\epsEnergy$, with an extra order for even orders. Note that
because the displacements are prescribed on the respective meshes,
this is rather an interpolation than an approximation study, just
confirming expected convergence rates in an ideal-case scenario.

\paragraph*{The discrete fiber setting.}

\begin{figure}
\centering

\subfigure[Cross-sectional areas]{\includegraphics[width=0.25\textwidth]{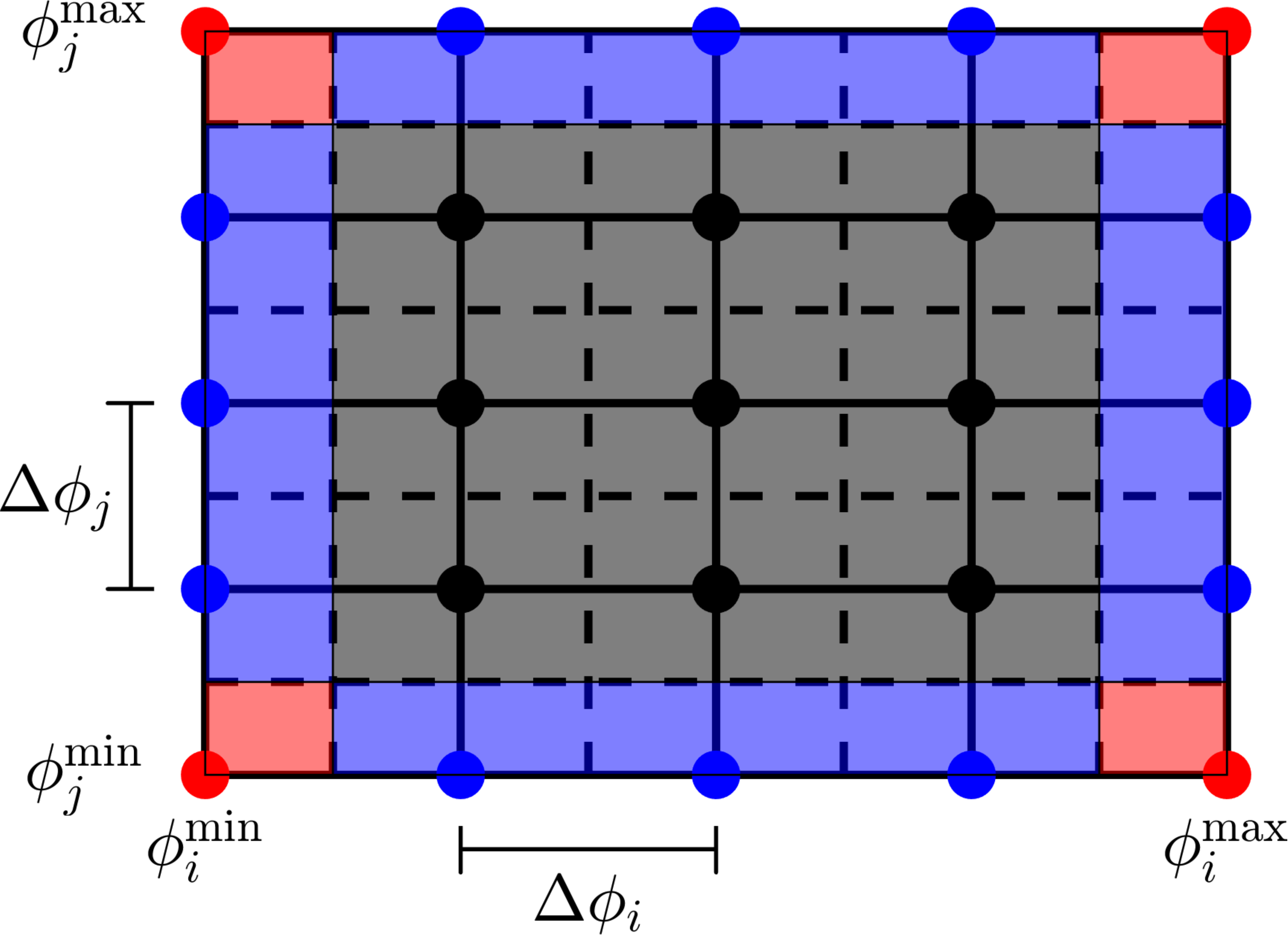}}\hfill\subfigure[$n_{\mathrm{fib}}=3$]{\includegraphics[width=0.23\textwidth]{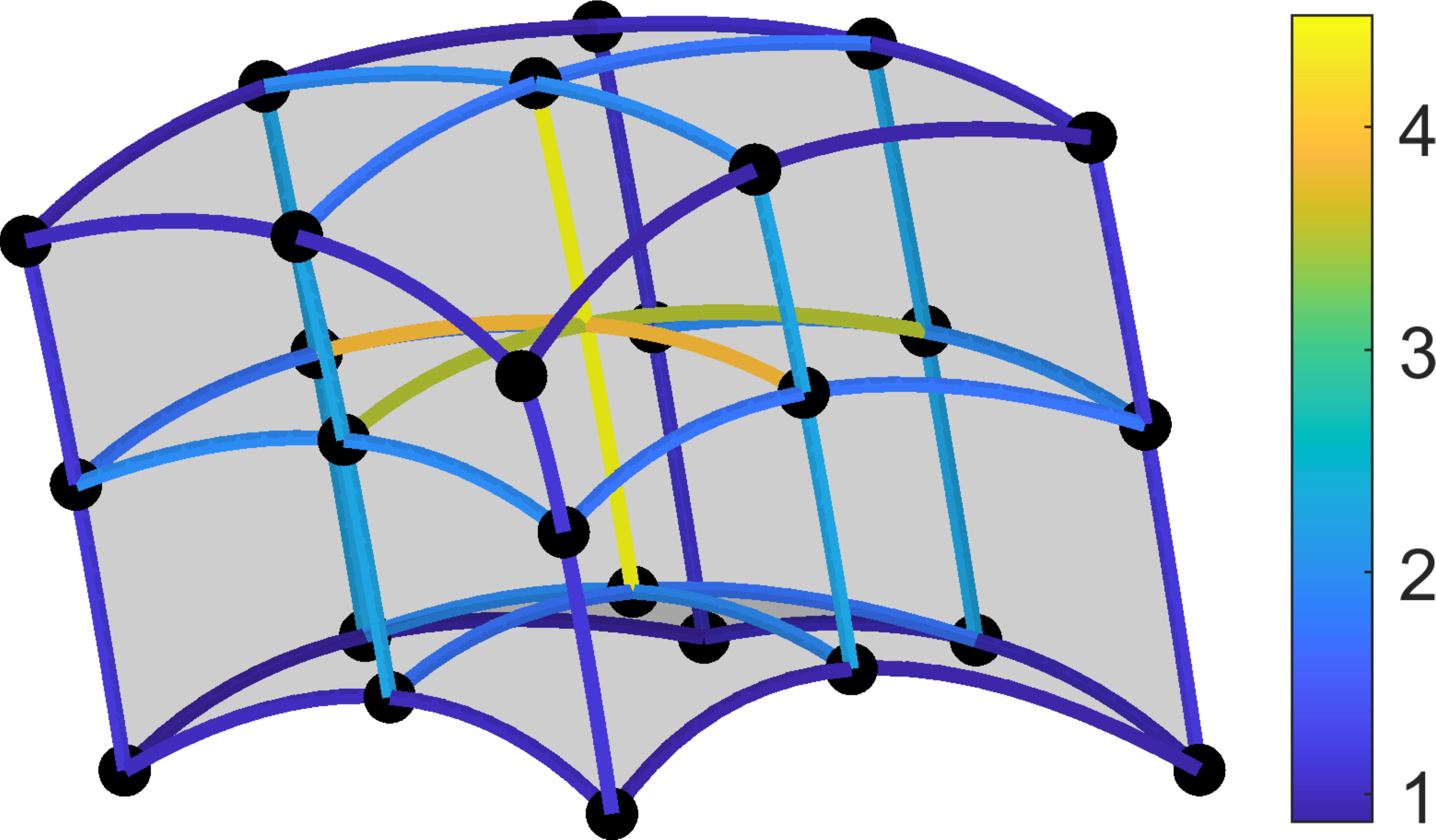}}\hfill\subfigure[$n_{\mathrm{fib}}=5$]{\includegraphics[width=0.23\textwidth]{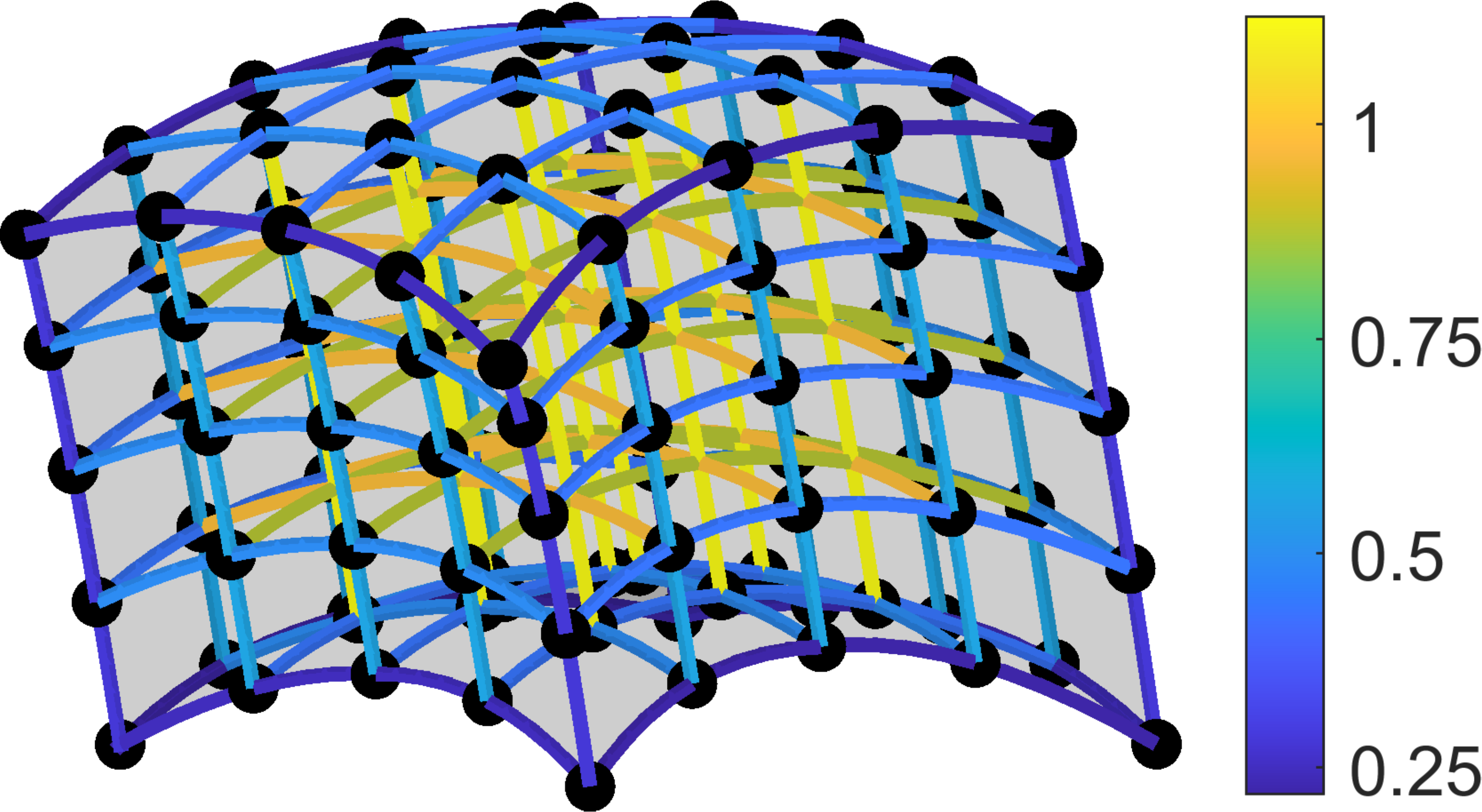}}\hfill\subfigure[$n_{\mathrm{fib}}=7$]{\includegraphics[width=0.23\textwidth]{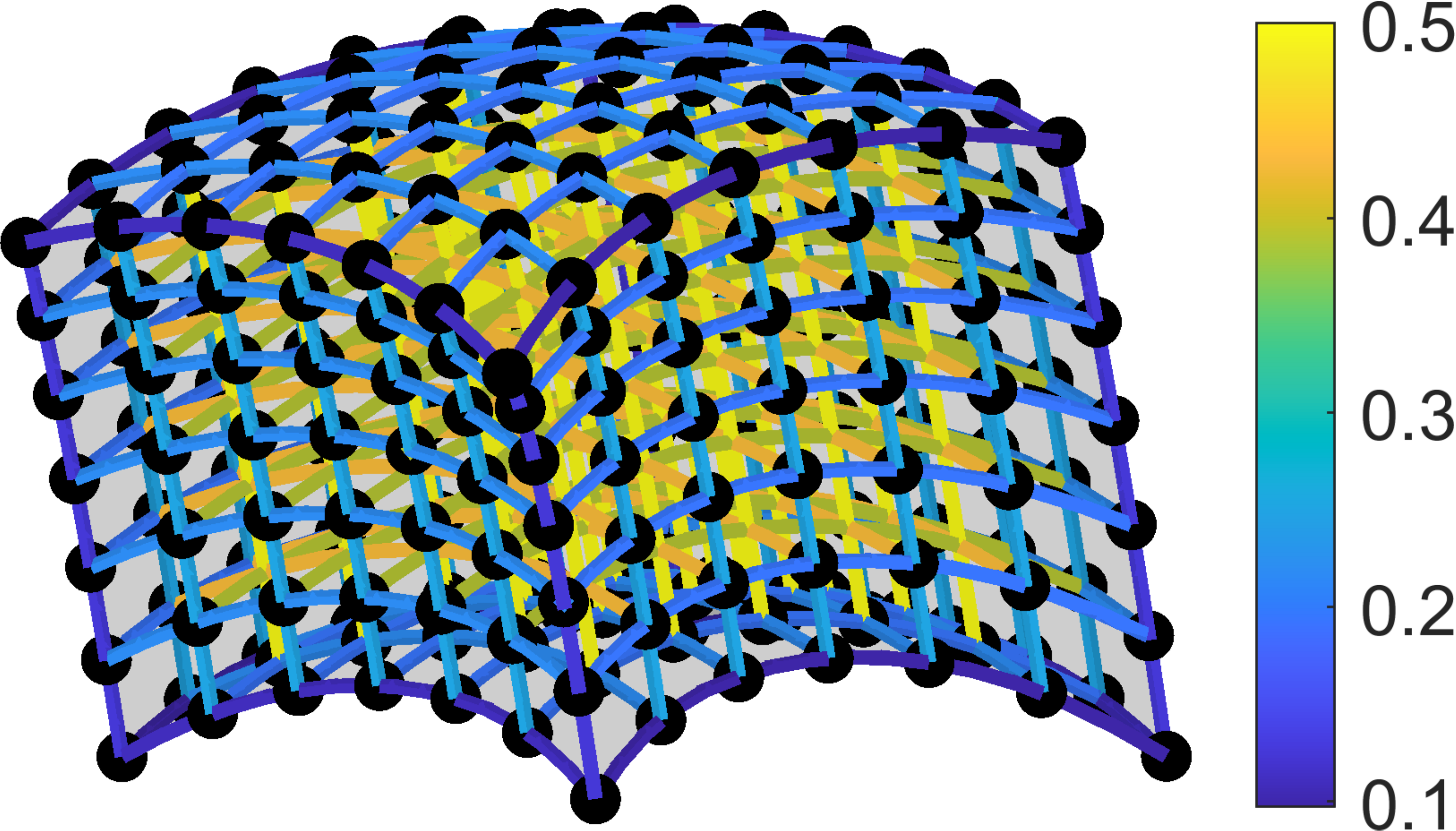}}

\caption{\label{fig:TC2_DiscreteFiberSetup}Discrete fiber setup for test case
1: (a) shows the assignment of cross-sectional areas $A_{ij}^{ab}$
to the discrete fibers (for $n_{\mathrm{fib}}=5$), (b) to (d) show
different meshes with $n_{\mathrm{fib}}\times n_{\mathrm{fib}}$ fibers
per fiber family (the colors referring to the assigned cross-sectional
areas, being constant for each fiber).}
\end{figure}

For the \emph{discrete} fiber setting, meshes are generated featuring
$n_{\mathrm{fib}}^{3}$ nodes with prescribed level-set values. That
is, each level-set interval in the definition of the bulk domain,
see Eqs.~(\ref{eq:TC1_BulkDomain}) and (\ref{eq:TC1_MinMaxValues}),
is split into discrete values $\phi_{i}^{m}$, $m=1,\dots,n_{\mathrm{fib}}$,
such that
\[
\phi_{i}^{m}=\phi_{i}^{\mathrm{min}}+(m-1)\cdot\Delta\phi_{i},\quad\text{with}\;\Delta\phi_{i}=(\phi_{i}^{\mathrm{max}}-\phi_{i}^{\mathrm{min}})/(n_{\mathrm{fib}}-1),\;i=1,2,3.
\]
Hence, every node in the mesh features three distinct, prescribed
level-set values $\left\{ \phi_{1}^{m_{r}},\phi_{2}^{m_{s}},\phi_{3}^{m_{t}}\right\} $,
$m_{r},m_{s},m_{t}=1,\dots,n_{\mathrm{fib}}$. In this sense, one
may argue that for the discrete fiber setting, the mesh ``conforms''
to the level-set functions (which is not required for the continuously
embedded fibers above). Based on these nodes, the bulk domain is discretized
into three-dimensional hexahedral elements. In addition, curved, one-dimensional
elements based on the same nodal positions are associated to the discrete
fibers. Then, $n_{\mathrm{fib}}\times n_{\mathrm{fib}}$ discrete
fibers result for each fiber family, see Fig.~\ref{fig:TC2_DiscreteFiberSetup}.
Every such undeformed fiber $\Gamma_{\!\!\vek X,ij}^{ab}$ and deformed
fiber $\Gamma_{\!\!\vek x,ij}^{ab}$, cf.~Eq.~(\ref{eq:SingleFiber}),
features constant level-set values $a=\phi_{i}^{m_{r}}$ and $b=\phi_{j}^{m_{s}}$
for $\phi_{i}$ and $\phi_{j}$, respectively, and $\phi_{k}$ varies
between $\phi_{k}^{\mathrm{min}}$ and $\phi_{k}^{\mathrm{max}}$.
The resulting \emph{lengths} of the fibers $L_{ij}^{ab}$ and $l_{ij}^{ab}$,
respectively, are easily computed by the individual line elements
for each fiber. Furthermore, let the cross-sectional area $A_{ij}^{ab}$
associated to each discrete fiber be related to the number of discrete
fibers $n_{\mathrm{fib}}$, the level-set interval $[\phi_{i}^{\mathrm{min}},\phi_{i}^{\mathrm{max}}]\times[\phi_{j}^{\mathrm{min}},\phi_{j}^{\mathrm{max}}]$,
and the position of the fiber within this interval, see Fig.~\ref{fig:TC2_DiscreteFiberSetup}(a):
Fibers in the corners have $A_{ij}^{ab}=\nicefrac{1}{4}\Delta\phi_{i}\cdot\Delta\phi_{j}$
(red areas), on the sides $A_{ij}^{ab}=\nicefrac{1}{2}\Delta\phi_{i}\cdot\Delta\phi_{j}$
(blue areas), and for all inner fibers $A_{ij}^{ab}=\Delta\phi_{i}\cdot\Delta\phi_{j}$
(grey areas). That is, the cross-sectional areas are associated to
the trapezoidal rule and there holds for every fiber family defined
by the level-set pair $\{\phi_{i},\phi_{j}\}$,
\[
\sum_{m_{s}=1}^{n_{\mathrm{fib}}}\sum_{m_{r}=1}^{n_{\mathrm{fib}}}A_{ij}^{ab}=(\phi_{i}^{\mathrm{max}}-\phi_{i}^{\mathrm{min}})\cdot(\phi_{j}^{\mathrm{max}}-\phi_{j}^{\mathrm{min}}),\;\text{with}\;a=\phi_{i}^{m_{r}},\;b=\phi_{j}^{m_{s}}.
\]
Then, for every deformed fiber family, there holds
\begin{align*}
\lim_{n_{\mathrm{fib}}\rightarrow\infty}\sum_{m_{s}=1}^{n_{\mathrm{fib}}}\sum_{m_{r}=1}^{n_{\mathrm{fib}}}l_{ij}^{ab}\cdot A_{ij}^{ab} & =\int_{\phi_{i}^{\mathrm{min}}}^{\phi_{i}^{\mathrm{max}}}\int_{\phi_{j}^{\mathrm{min}}}^{\phi_{j}^{\mathrm{max}}}\int_{\Gamma_{\!\!\vek x,ij}^{ab}}\;1\;\mathrm{d}\Gamma\,\mathrm{d}b\,\mathrm{d}a,\\
 & =\int_{\Omega_{\vek x}}\Vert\vek t_{ij}^{\star}\Vert\,\mathrm{d}\Omega=\mathfrak{D}_{ij}\left(\vek u\right),
\end{align*}
so that it is now seen how $\mathfrak{D}_{ij}$ is, in fact, related
to integrating the length of discrete fibers, weighted by their cross-sectional
areas. Furthermore, the stored elastic energy density of every discrete
fiber is $W_{\Gamma_{\!ij}^{ab}}=A_{ij}^{ab}\cdot W_{\vek\Gamma_{\!ij}}$
and is hence related to the energy of the continuous setting $W_{\vek\Gamma_{\!ij}}$
from Section \ref{XX_StressTensors}. There follows
\begin{align*}
\lim_{n_{\mathrm{fib}}\rightarrow\infty}\sum_{m_{s}=1}^{n_{\mathrm{fib}}}\sum_{m_{r}=1}^{n_{\mathrm{fib}}}\int_{\Gamma_{\!\!\vek X,ij}^{ab}}\!\!\!W_{\Gamma_{\!ij}^{ab}}\;\mathrm{d}\Gamma & =\int_{\phi_{i}^{\mathrm{min}}}^{\phi_{i}^{\mathrm{max}}}\int_{\phi_{j}^{\mathrm{min}}}^{\phi_{j}^{\mathrm{max}}}\int_{\Gamma_{\!\!\vek X,ij}^{ab}}\!\!\!W_{\vek\Gamma_{\!ij}}\,\mathrm{d}\Gamma\,\mathrm{d}b\,\mathrm{d}a,\\
 & =\int_{\Omega_{\vek X}}W_{\vek\Gamma_{\!ij}}\Vert\vek T_{ij}^{\star}\Vert\,\mathrm{d}\Omega=\Pi_{\ManIJ},
\end{align*}
cf.~Eq.~(\ref{eq:EnergyErrorPiDef}).

\begin{figure}
\centering

\subfigure[convergence in $\epsLength$]{\includegraphics[width=0.45\textwidth]{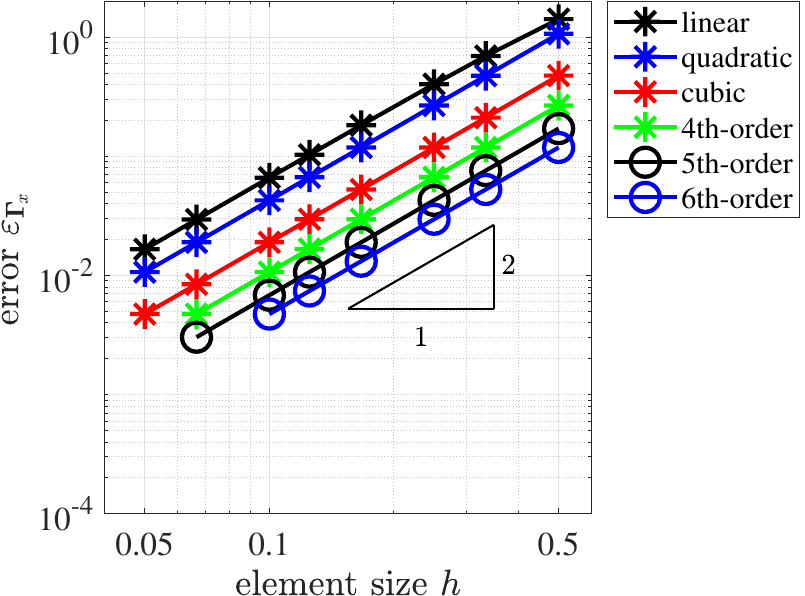}}\hfill\subfigure[convergence in $\epsEnergy$]{\includegraphics[width=0.45\textwidth]{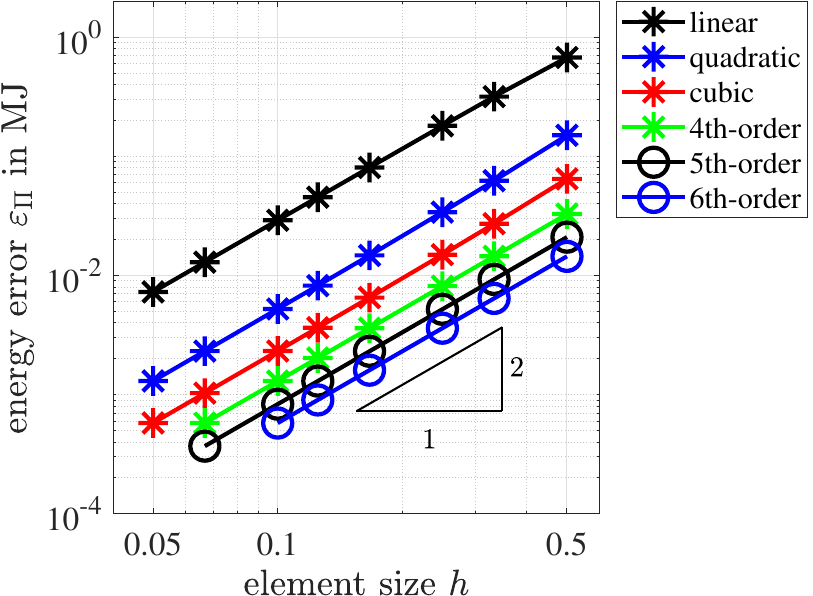}}

\caption{\label{fig:TC2_ResConvSRF}Convergence results for test case 1 with
\emph{discrete} embedded fibers; (a) convergence in $\epsLength$
and (b) in $\epsEnergy$.}
\end{figure}

Figure \ref{fig:TC2_ResConvSRF} shows the convergence rates in the
integrated length error $\epsLength$ and the energy error $\epsEnergy$,
using the reference quantities for $\mathfrak{D}_{\mathrm{tot}}$
and $\Pi_{\mathrm{tot}}$ from the continuous setting. As can be seen,
the discrete settings converge to the continuous settings for increasing
numbers $n_{\mathrm{fib}}$ of the fibers. However, the achieved convergence
rates are only second order due to the assignment of the cross-sectional
areas based on the trapezoidal rule (which is second-order accurate).

\subsection{Test case 2: Higher-order convergence study for smooth domain\label{XX_TestCase2}}

\begin{figure}
\centering

\subfigure[unit sphere $\Omega_{\vek{r}}$]{\includegraphics[width=0.23\textwidth]{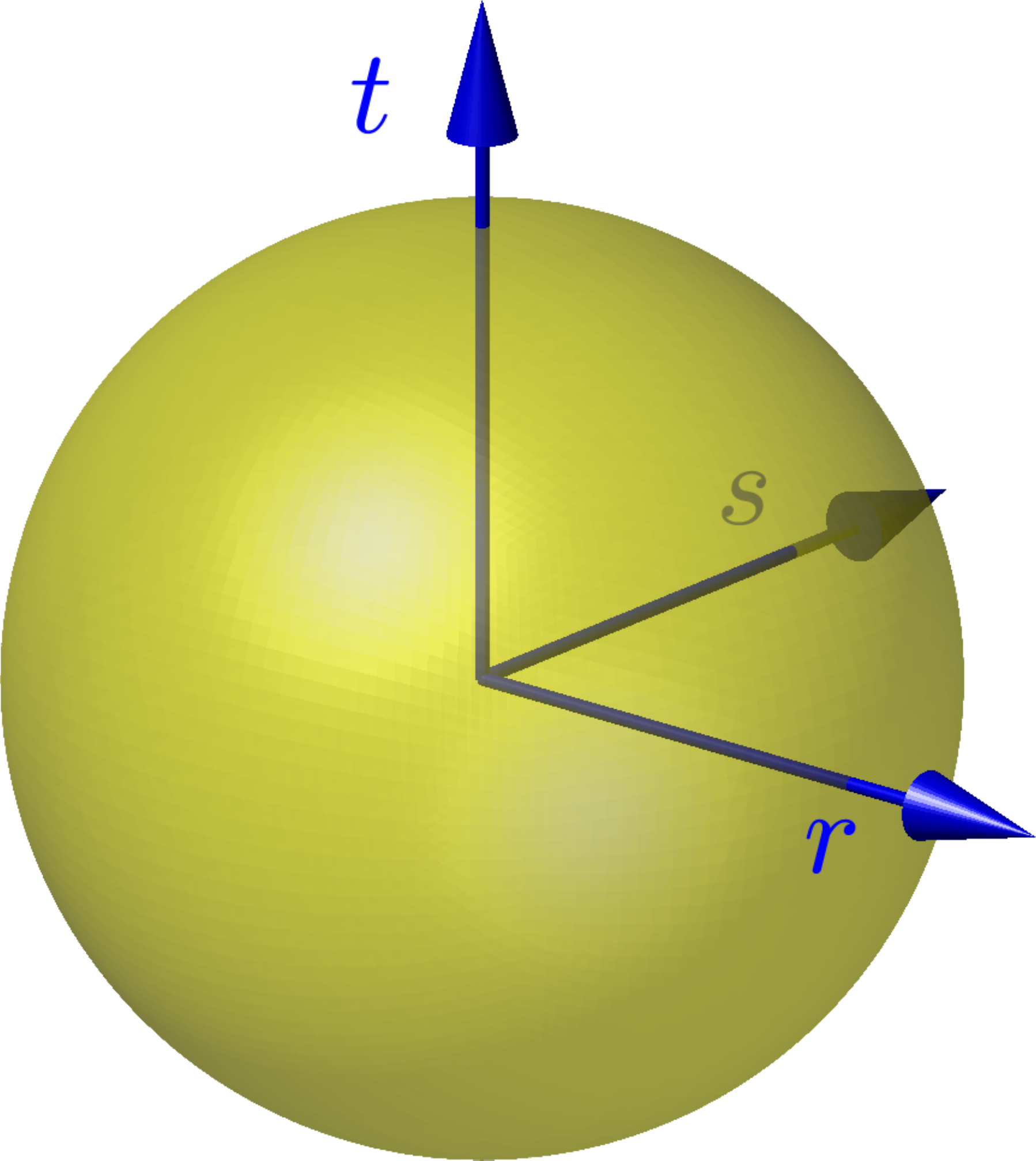}}\hfill\subfigure[bulk domain $\Omega_{\vek{X}}$]{\includegraphics[width=0.2\textwidth]{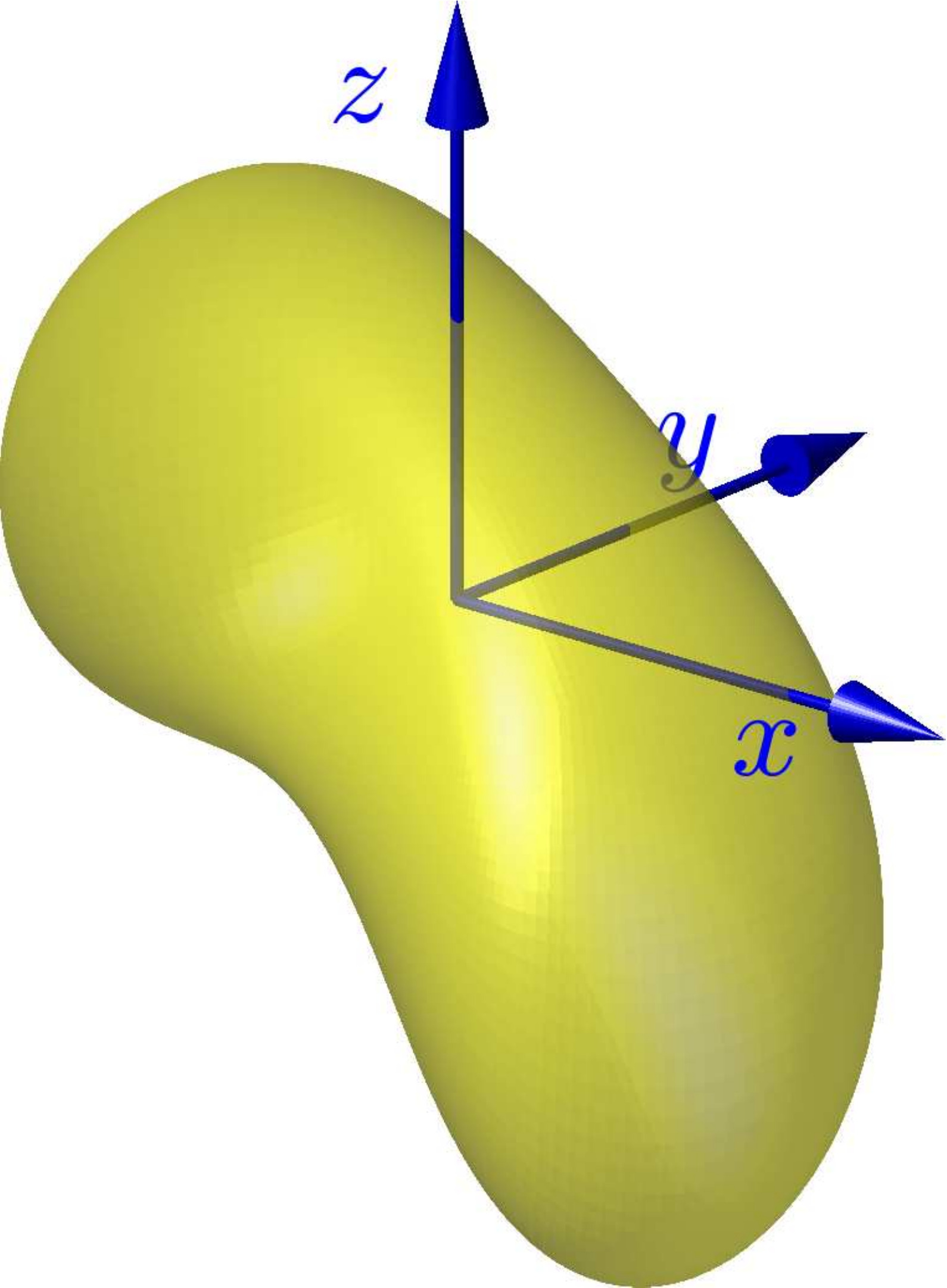}}\hfill\subfigure[mesh in $\Omega_{\vek{r}}$]{\includegraphics[width=0.23\textwidth]{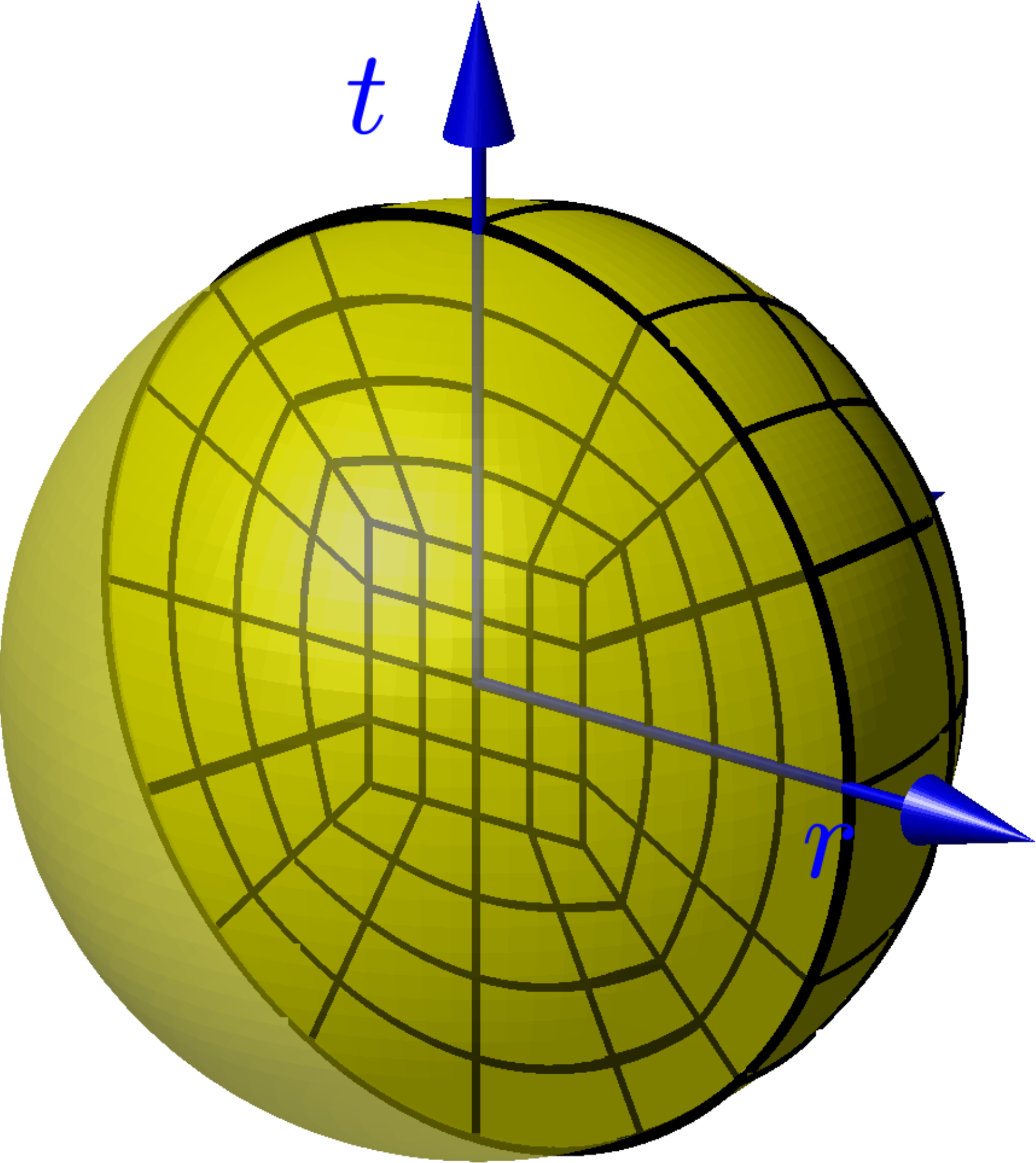}}\hfill\subfigure[mesh in $\Omega_{\vek{X}}$]{\includegraphics[width=0.2\textwidth]{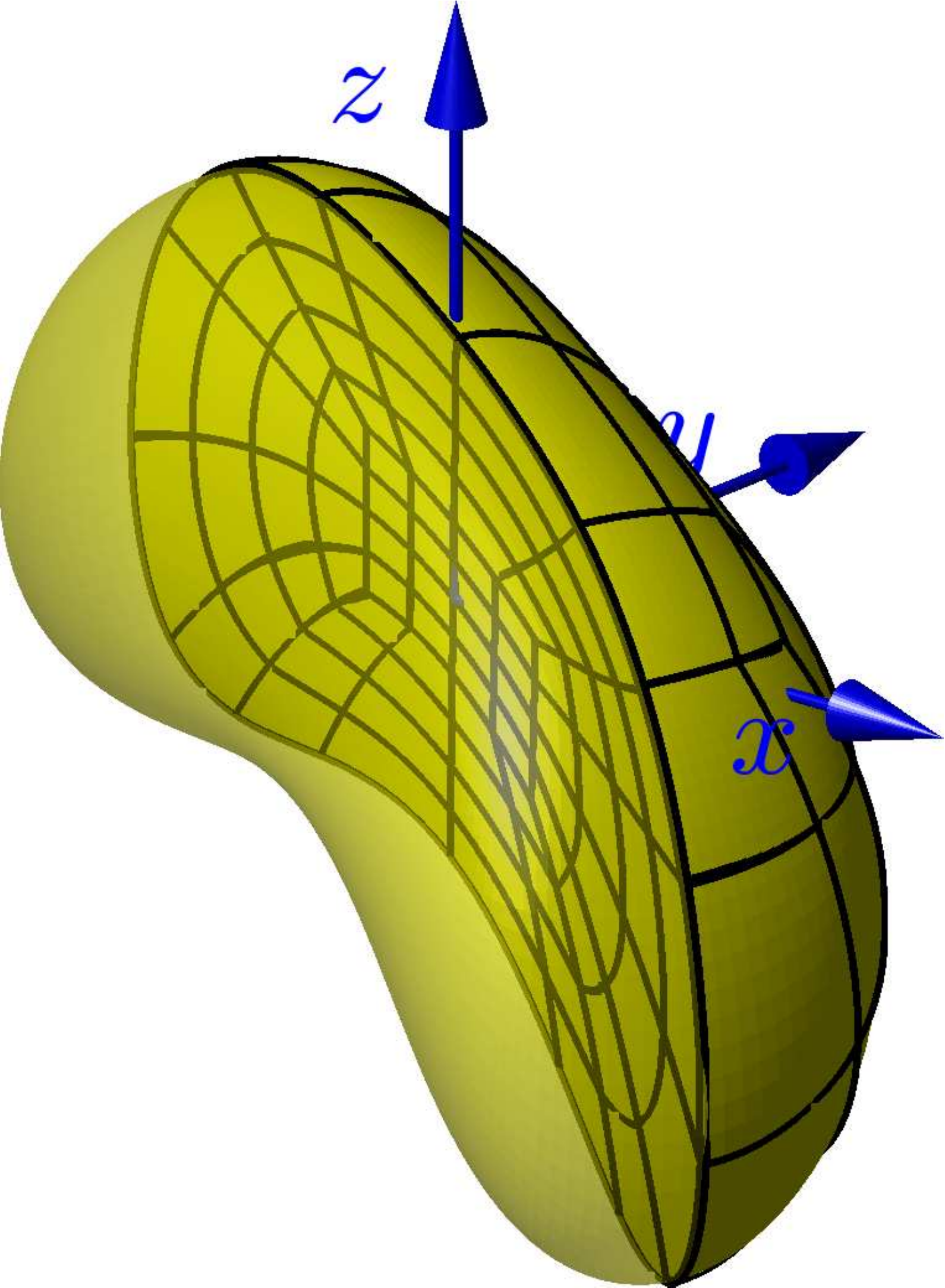}}

\caption{\label{fig:TC_PAMM_Domain}(a) and (b) show the bulk domains $\Omega_{\vek r}$
and $\Omega_{\vek X}$ before and after the map (\ref{eq:MapOfBulkDomain}),
respectively, (c) and (d) show an example mesh in parts of the bulk
domains.}
\end{figure}

\begin{figure}
\centering

\subfigure[$\phi_{1}$]{\includegraphics[width=0.23\textwidth]{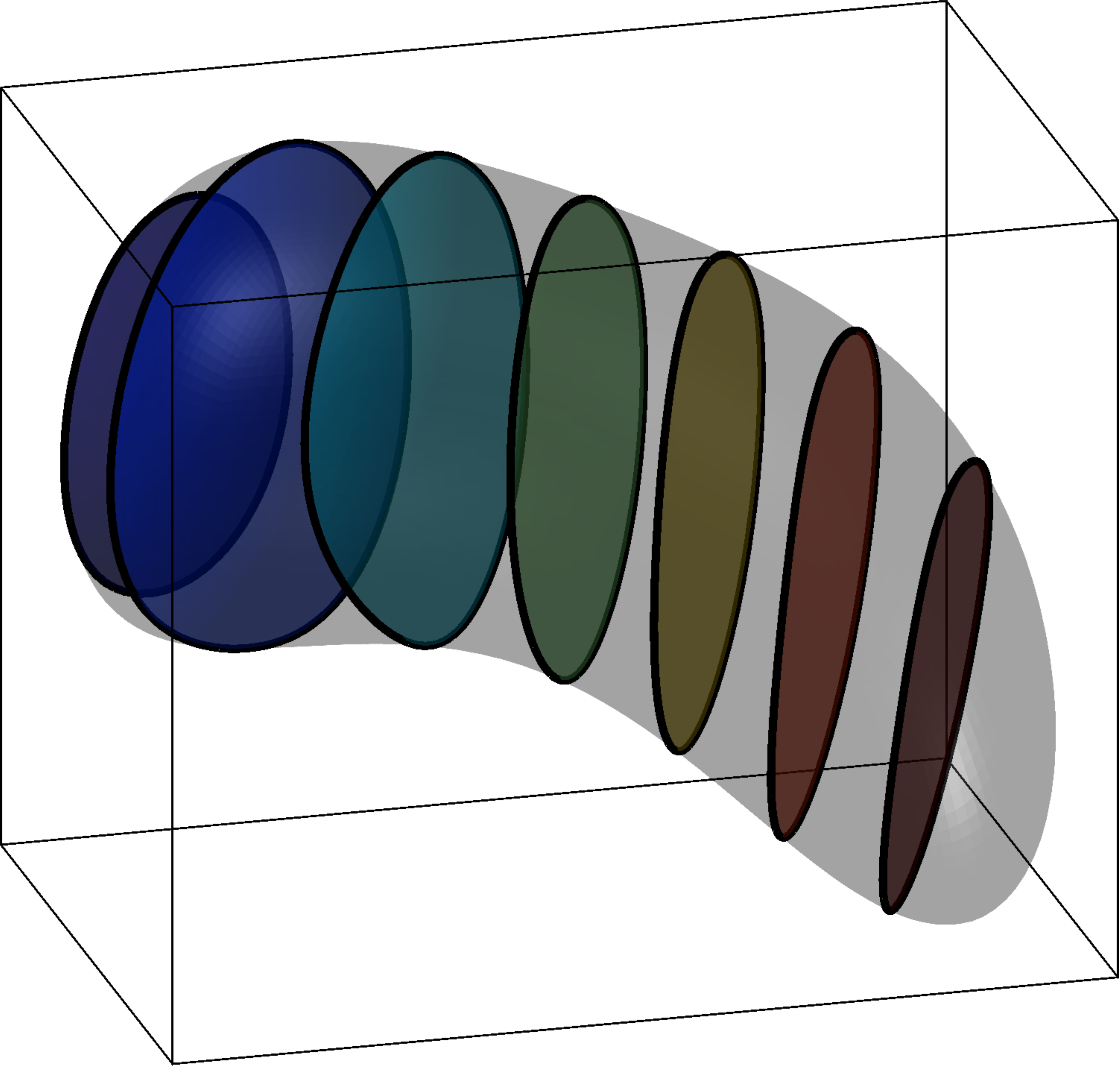}}\qquad\subfigure[$\phi_{2}$]{\includegraphics[width=0.23\textwidth]{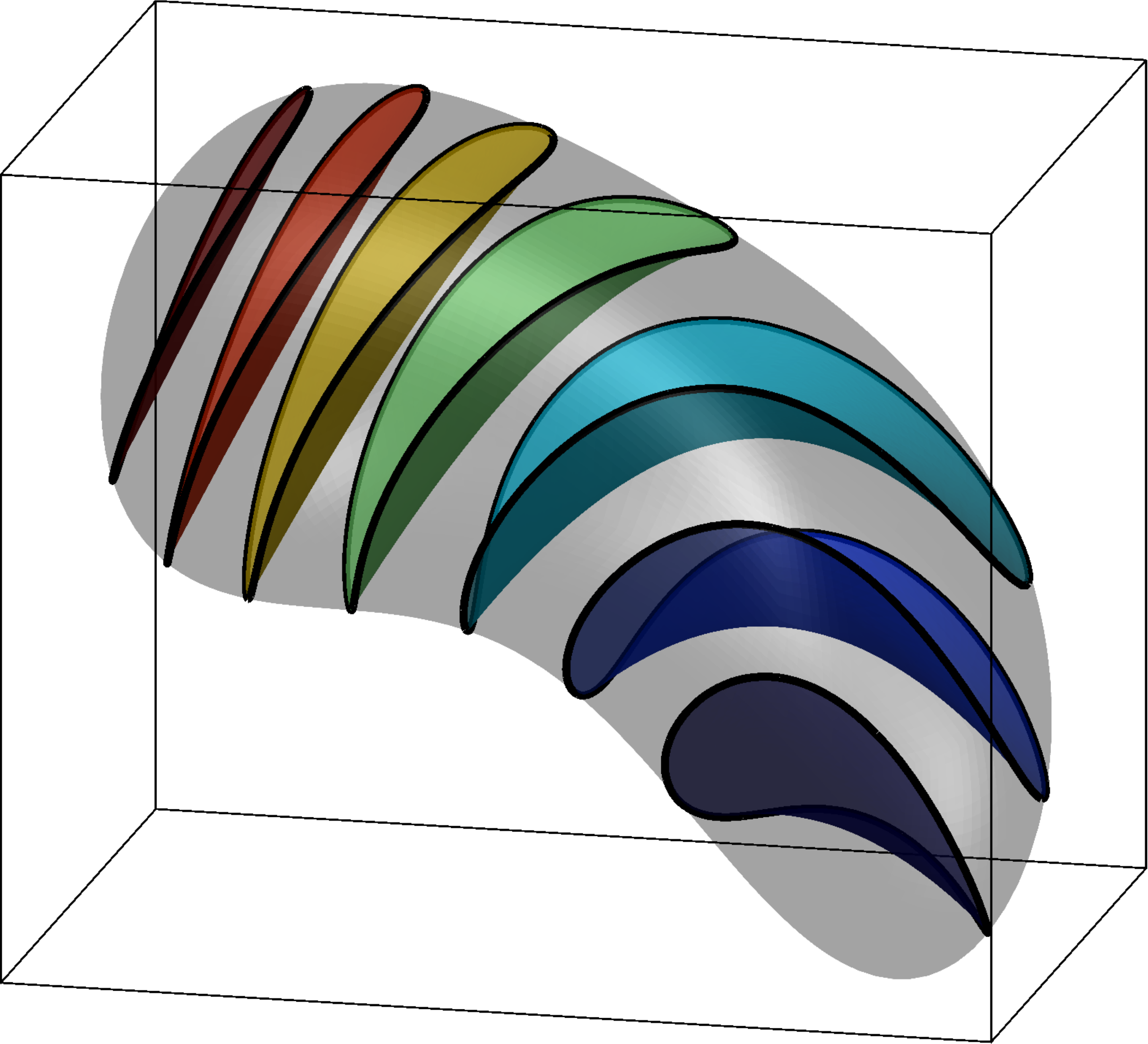}}\qquad\subfigure[$\phi_{3}$]{\includegraphics[width=0.23\textwidth]{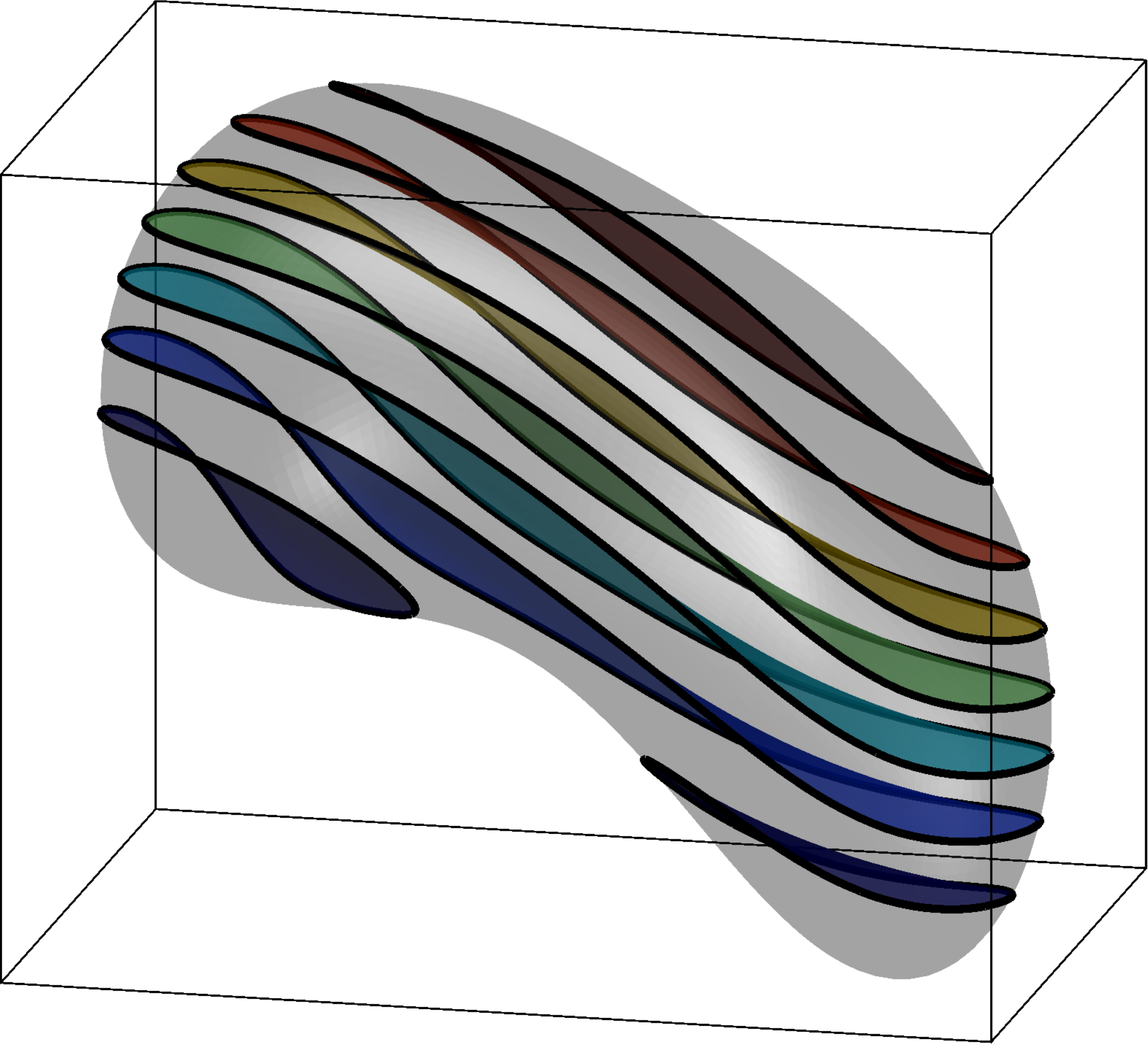}}

\subfigure[fiber family $\Gamma_{\!\!\vek X}^{12}$]{\includegraphics[width=0.23\textwidth]{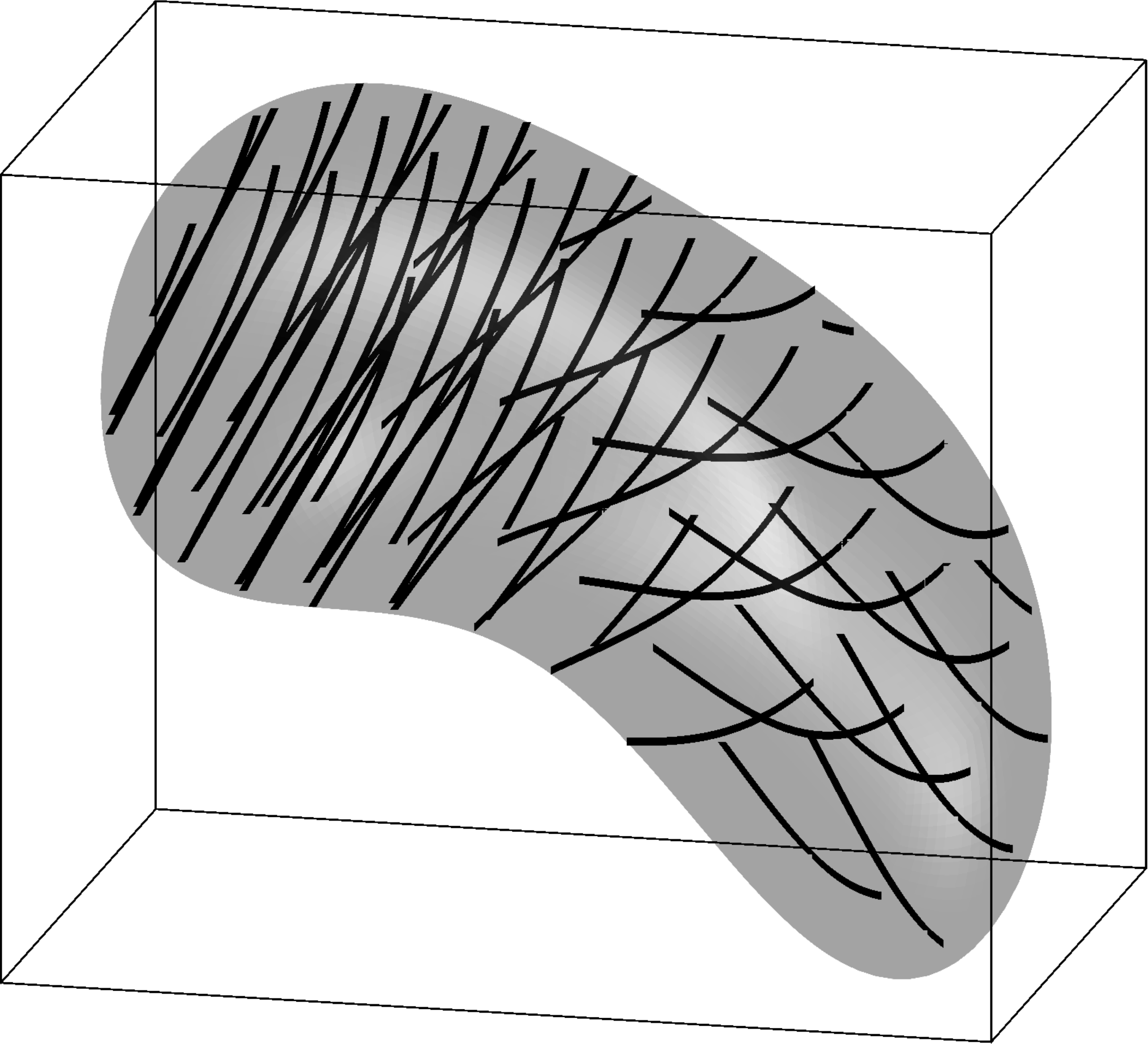}}\hfill\subfigure[fiber family $\Gamma_{\!\!\vek X}^{13}$]{\includegraphics[width=0.23\textwidth]{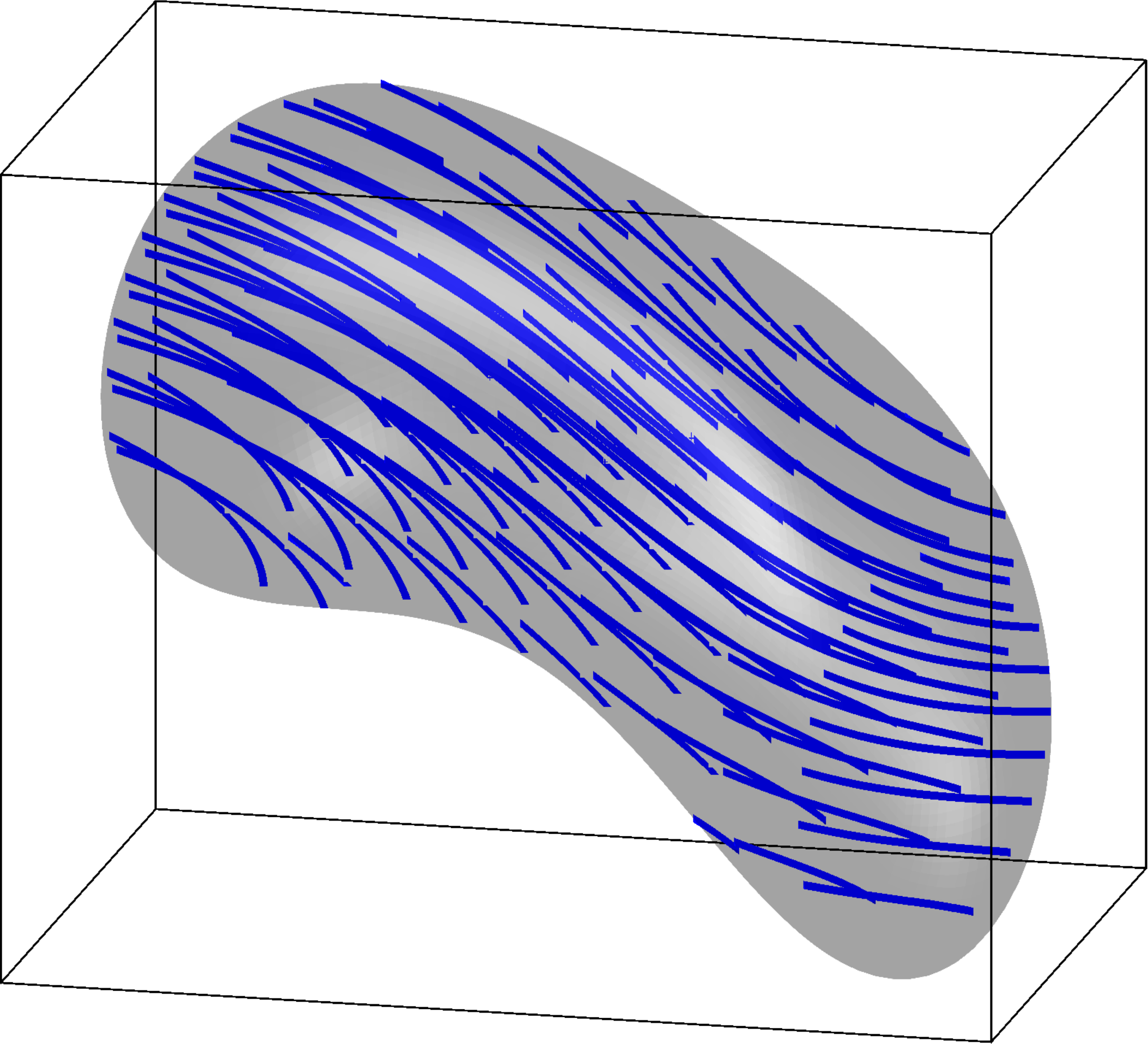}}\hfill\subfigure[$\Omega_{\vek x}$]{\includegraphics[width=0.4\textwidth]{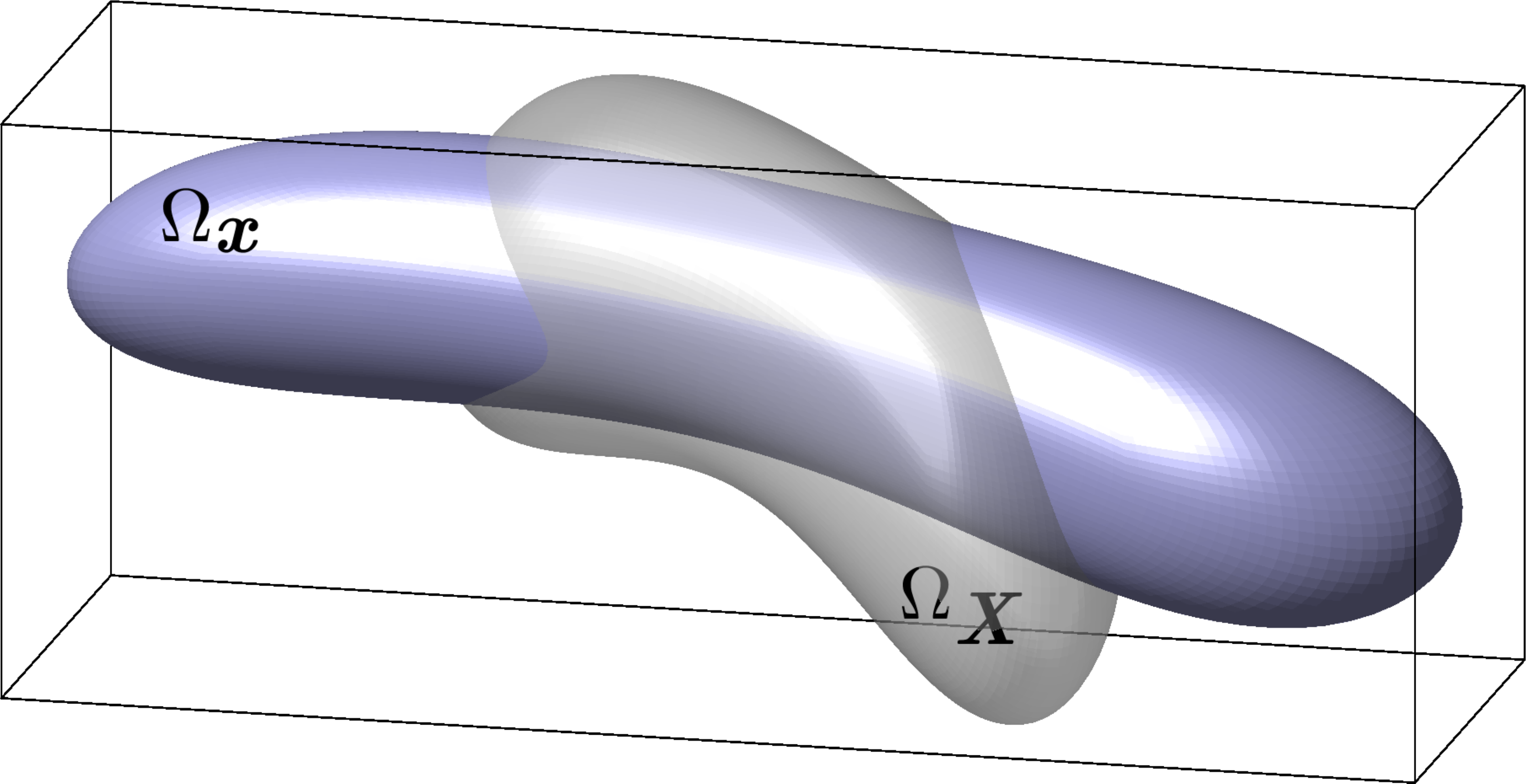}}

\caption{\label{fig:TC_PAMM_Fibers}Selected level sets of (a) $\phi_{1}$,
(b) $\phi_{2}$, and (c) $\phi_{3}$ in $\Omega_{\vek X}$, the implied
fiber families $\Gamma_{\!\!\vek X}^{12}$ and $\Gamma_{\!\!\vek X}^{13}$
are seen in (d) and (e), and the deformed bulk domain $\Omega_{\vek x}$
in (f).}
\end{figure}

The definition of the undeformed bulk domain $\Omega_{\vek X}$ is
based on mapping a unit sphere $\Omega_{\vek r}=\left\{ \vek r=[r,s,t]^{\mathrm{T}}\in\mathbb{R}^{3}:\left\Vert \vek r\right\Vert \leq1\right\} $
with
\begin{equation}
\vek X\!\left(\vek r\right)\!=\!\left[\!\!\!\begin{array}{c}
X\\
Y\\
Z
\end{array}\!\!\!\right]\!=\!\left[\!\!\!\begin{array}{l}
\frac{1}{20}\big(rst\cdot(rst+rt)+r^{2}\cdot(2s-t^{2}+t-1)+r\cdot(-t^{2}+t+19)\\
\qquad+s^{2}(1-t^{2})+s(3-t^{2})\big)+\frac{1}{10}\sin\left(r+0.5s+0.5t\right)\\
\frac{1}{80}\big(rst\cdot(-rst+rs+rt-st-r+s+t-1)+r^{2}\cdot(36s+2t^{2}-2t-4)\\
\qquad+r\cdot(4s^{2}+2t^{2}-2t-28)+40s\big)-\frac{1}{10}\sin\left(0.5r+s+0.5t\right)\\
\frac{1}{80}\big(r^{2}\cdot(40t-32)-32r+40t\Big)+\frac{1}{20}\sin\left(0.5r+0.5s+t\right)
\end{array}\!\!\!\right].\label{eq:MapOfBulkDomain}
\end{equation}
Figs.~\ref{fig:TC_PAMM_Domain}(a) and (b) show the domain before
and after the map; corresponding example meshes are sketched in Figs.~\ref{fig:TC_PAMM_Domain}(c)
and (d). The following level-set functions are introduced in order
to imply fiber families:
\begin{align}
\phi_{1}\left(\vek X\right) & =-\frac{7}{5}+2\cdot\sqrt{\frac{100}{81}\left(X+1\right)^{2}+\frac{100}{121}\left(Y-1\right)^{2}+\frac{25}{36}Z^{2}},\label{eq:TC_PAMM_phi1}\\
\phi_{2}\left(\vek X\right) & =\sin(X-2)+\cos Y+\sin(\frac{1}{5}+\frac{1}{2}Z)+4,\label{eq:TC_PAMM_phi2}\\
\phi_{3}\left(\vek X\right) & =\cos(\frac{\pi}{3}X)\cdot\sin(\frac{\pi}{4}Y)+\cos(\frac{\pi}{4}Y)\cdot\sin(\frac{\pi}{2}Z)+\cos(\frac{\pi}{2}Z)\cdot\sin(\frac{\pi}{3}X),\label{eq:TC_PAMM_phi3}
\end{align}
and selected level sets in $\Omega_{\vek X}$ are seen in Fig.~\ref{fig:TC_PAMM_Fibers}(a)
to (c). In fact, \emph{two} fiber families $\Gamma_{\!\!\vek X}^{12}$
and $\Gamma_{\!\!\vek X}^{13}$ implied by the pairs $\left\{ \phi_{1},\phi_{2}\right\} $
and $\left\{ \phi_{1},\phi_{3}\right\} $, respectively, are actually
considered, see Figs.~\ref{fig:TC_PAMM_Fibers}(d) and (e) for graphical
representations.

Boundary conditions are given as follows: On the whole boundary $\partial\Omega_{\vek X}$,
we prescribe displacements $\hat{\vek u}=[X,-\frac{1}{5}Y,-\frac{3}{10}Z]^{\mathrm{T}}$
as Dirichlet boundary conditions, see Fig.~\ref{fig:TC_PAMM_Fibers}(f)
for the deformed configuration $\Omega_{\vek x}$. Zero body forces
are specified for $\vek F_{\Omega}$, $\vek F_{\vek\Gamma_{\!12}}$
and $\vek F_{\vek\Gamma_{\!13}}$. The displacement field $\vek u\left(\vek X\right)$
inside $\Omega_{\vek X}$ is recovered by solving the non-linear boundary
value problem posed in the weak form in Section \ref{XX_DiscreteWeakForm}.

\begin{table}
\centering%
\begin{tabular}{|l|l|r|}
\hline 
bulk material & fiber material & $\Pi_{\mathrm{tot}}$ in $\MNm$\tabularnewline
\hline 
\hline 
compr.~St.~Venant & compr.~St.~Venant & $2.860616$\tabularnewline
\hline 
compr.~St.~Venant & incompr.~Neo-Hooke & $2.867409$\tabularnewline
\hline 
compr.~St.~Venant & incompr.~Mooney--Rivlin & $2.671173$\tabularnewline
\hline 
compr.~St.~Venant & incompr.~Ogden & $2.641411$\tabularnewline
\hline 
compr.~Neo-Hooke & incompr.~Neo-Hooke & $0.9010984$\tabularnewline
\hline 
compr.~Mooney--Rivlin & incompr.~Mooney--Rivlin & $0.7824019$\tabularnewline
\hline 
compr.~Ogden & incompr.~Ogden & $0.8120597$\tabularnewline
\hline 
\end{tabular}\caption{\label{tab:TC_PAMM_RefValues}Reference values for the stored elastic
energy $\Pi_{\mathrm{tot}}\left(\vek u\right)$ for test case 2 with
different bulk and fiber materials.}
\end{table}

\begin{figure}
\centering

\subfigure[convergence in $\epsRes$]{\includegraphics[width=0.45\textwidth]{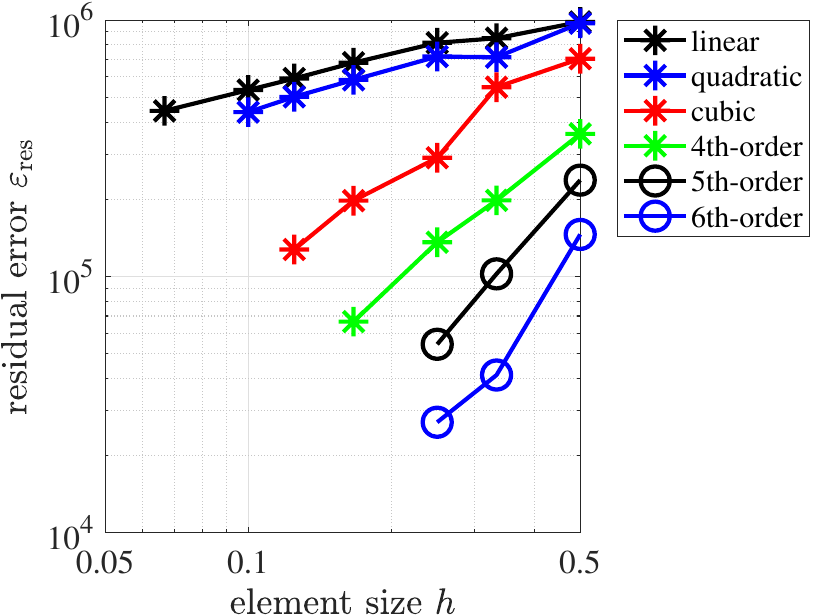}}\hfill\subfigure[convergence in $\epsEnergy$]{\includegraphics[width=0.45\textwidth]{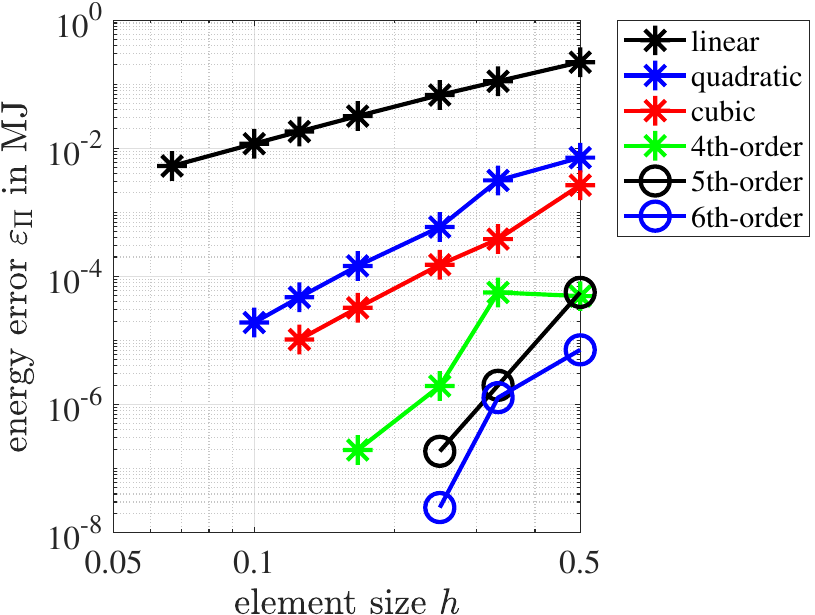}}

\caption{\label{fig:TC_PAMM_ResConv}Convergence results for test case 2; (a)
convergence in $\epsRes$ and (b) in $\epsEnergy$.}
\end{figure}

In the numerical analyses, we have again used sequences of meshes
with different resolutions and orders (from 1 to 6), enabling systematic
convergence studies in the error measures introduced above. Results
for the stored elastic energy $\Pi_{\mathrm{tot}}$ of different material
combinations of the bulk and the fibers are summarized in Table \ref{tab:TC_PAMM_RefValues}.
Note that the number of degrees of freedom per result was limited
to $500\,000$, therefore, the number of relevant digits in the table
is less than for the previous test case. Convergence results are seen
in Fig.~\ref{fig:TC_PAMM_ResConv}(a) for the residual error $\varepsilon_{\mathrm{res}}$
and (b) for the stored energy error $\epsEnergy$. Again, higher-order
convergence rates are observed as expected.

\subsection{Test case 3: Individual fibers without bulk material\label{XX_TestCase3}}

\begin{figure}
\centering

\subfigure[$\Omega_{\vek X}$]{\includegraphics[width=0.23\textwidth]{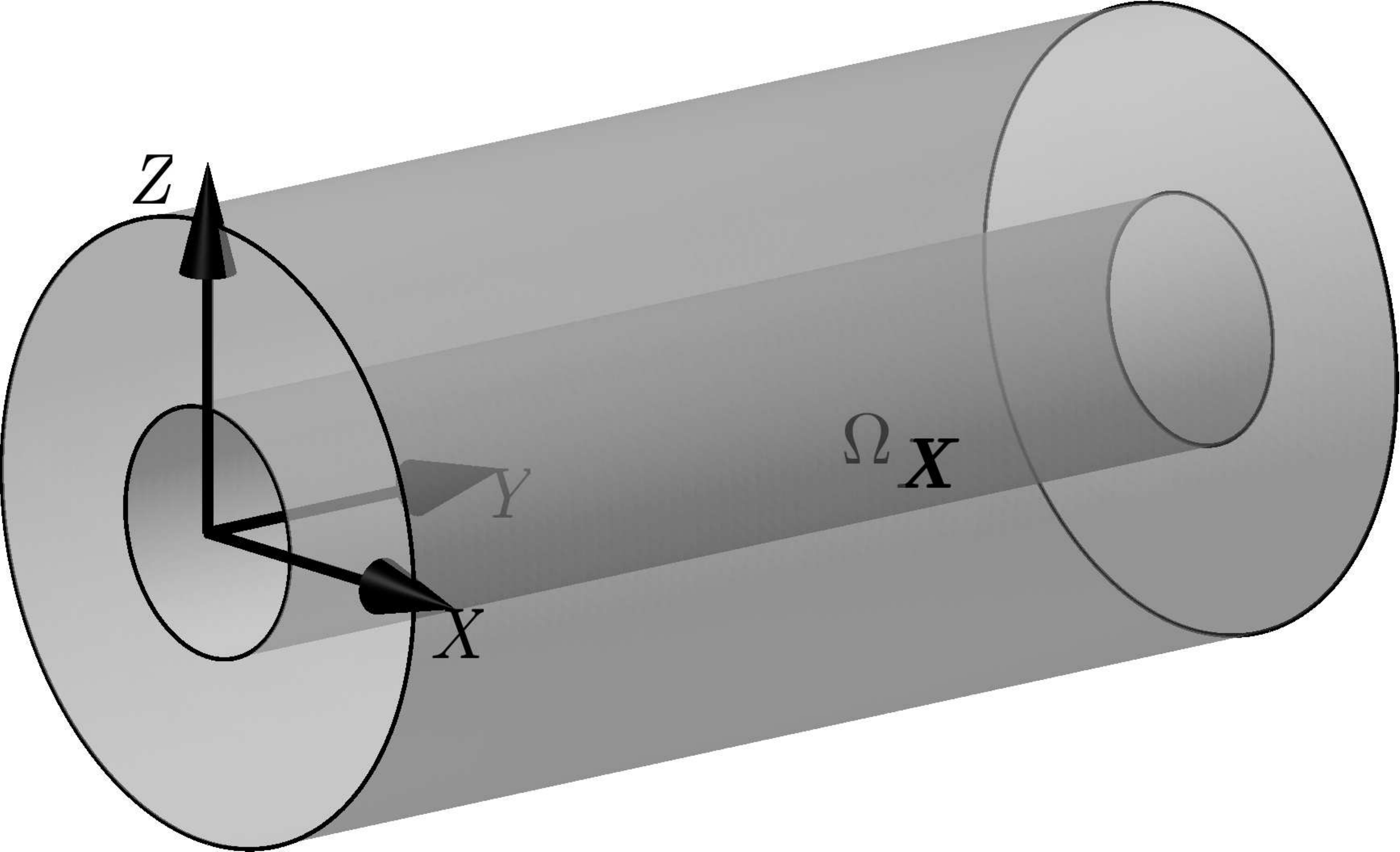}}\hfill\subfigure[$\phi_{1}$]{\includegraphics[width=0.23\textwidth]{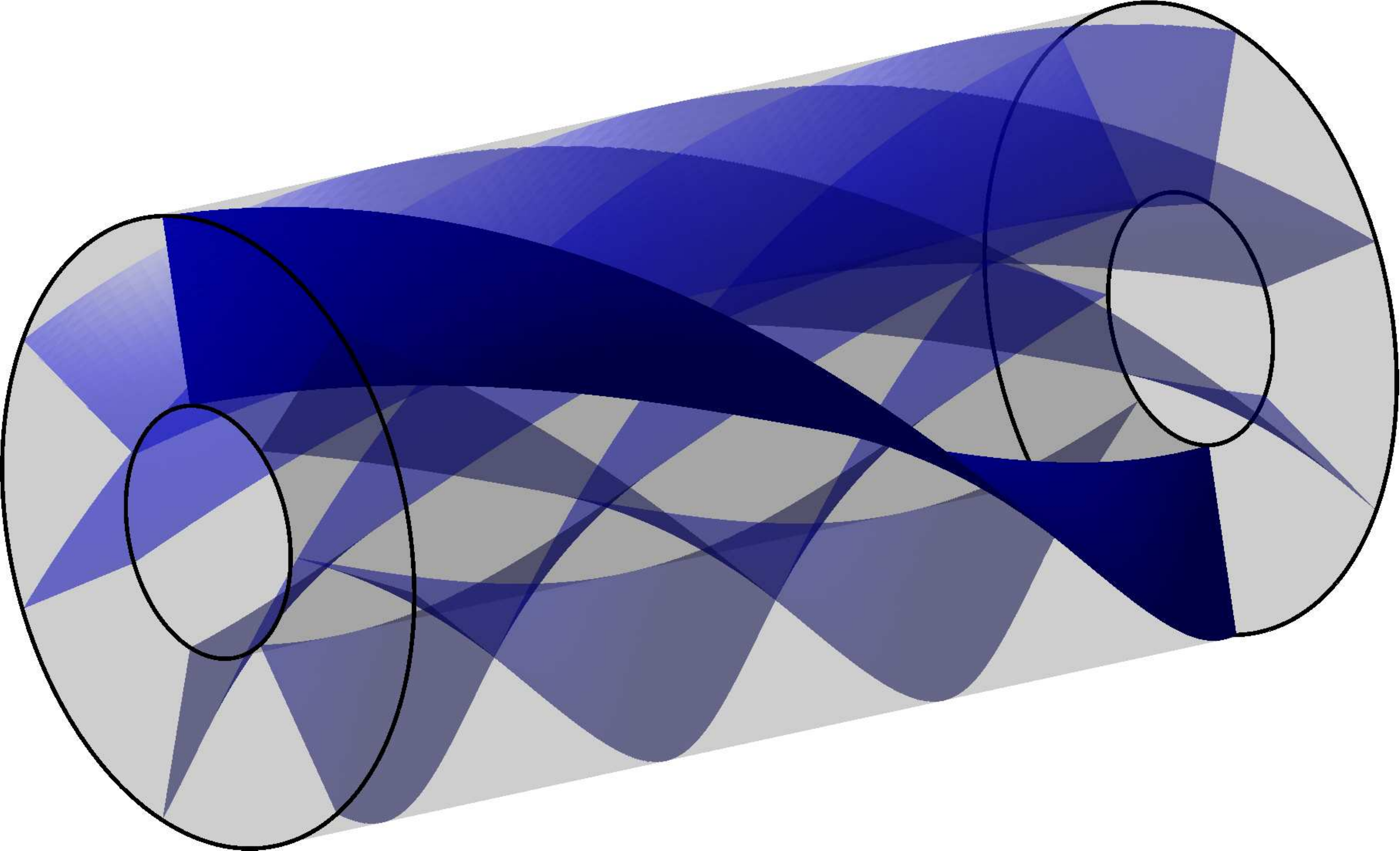}}\hfill\subfigure[$\phi_{2}$]{\includegraphics[width=0.23\textwidth]{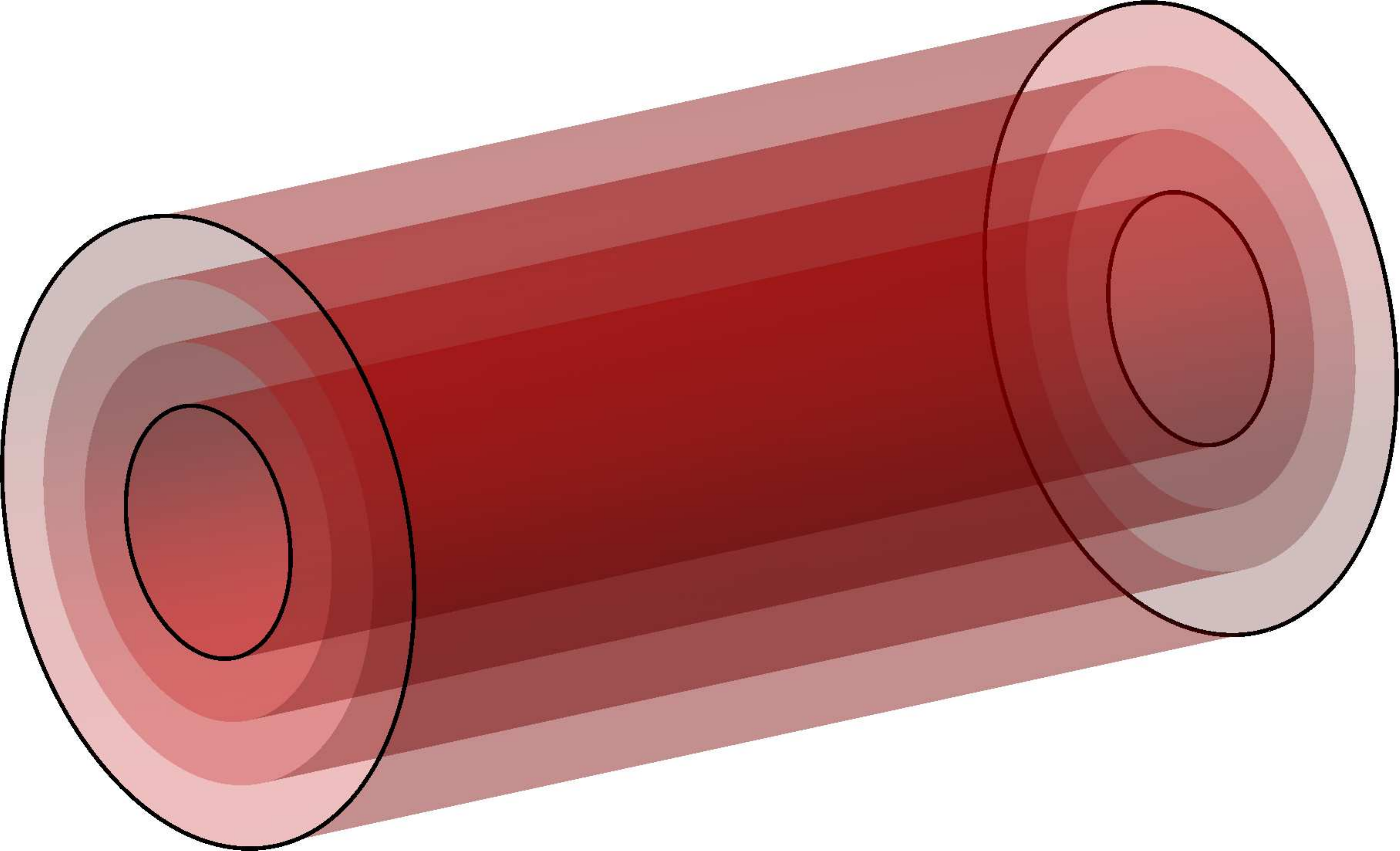}}\hfill\subfigure[$\vek\Gamma_{\!\!\vek X}^{12}$]{\includegraphics[width=0.23\textwidth]{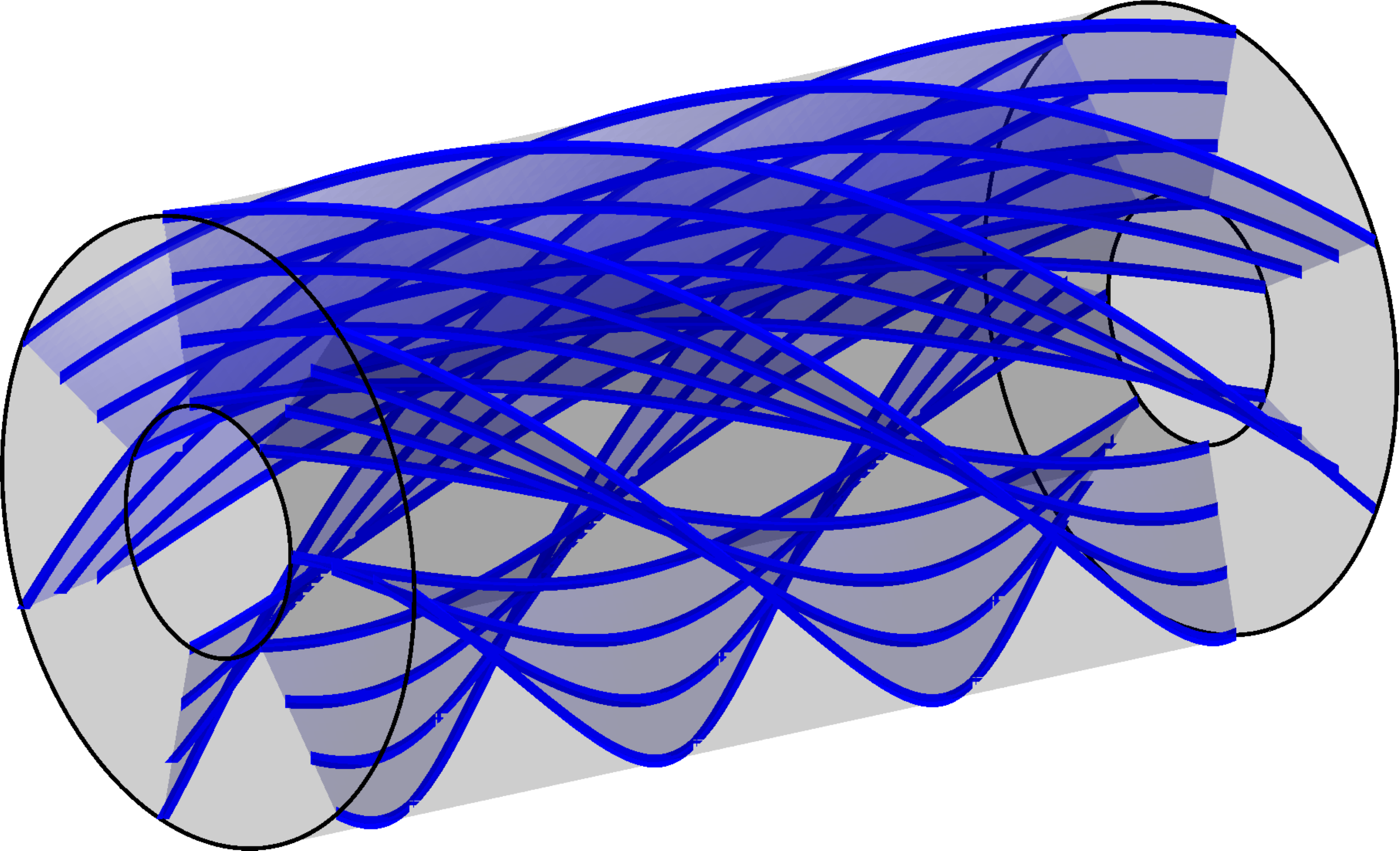}}

\caption{\label{fig:TC3_Setup}Setup of test case 3: (a) The undeformed bulk
domain $\Omega_{\vek X}$, selected isosurfaces of (b) $\phi_{1}$
and (c) $\phi_{2}$, (d) shows the implied fiber family $\vek\Gamma_{\!\!\vek X}^{12}$.}
\end{figure}

\begin{figure}
\centering

\subfigure[$\Omega_{\vek X}$ and $\Omega_{\vek x}$]{\includegraphics[width=0.45\textwidth]{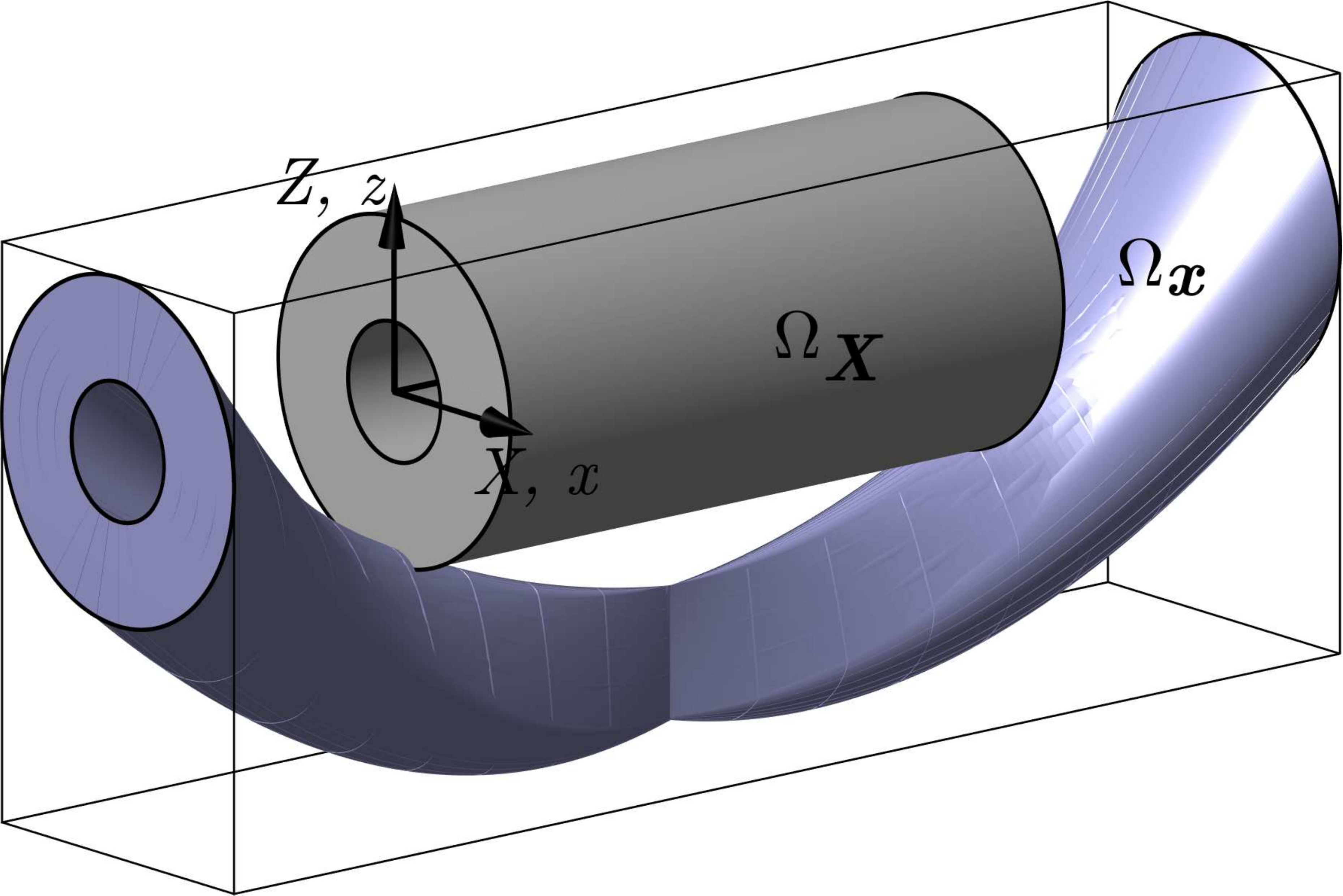}}\hfill\subfigure[$\vek\Gamma_{\!\!\vek X}^{12}$ and $\vek\Gamma_{\!\!\vek x}^{12}$]{\includegraphics[width=0.45\textwidth]{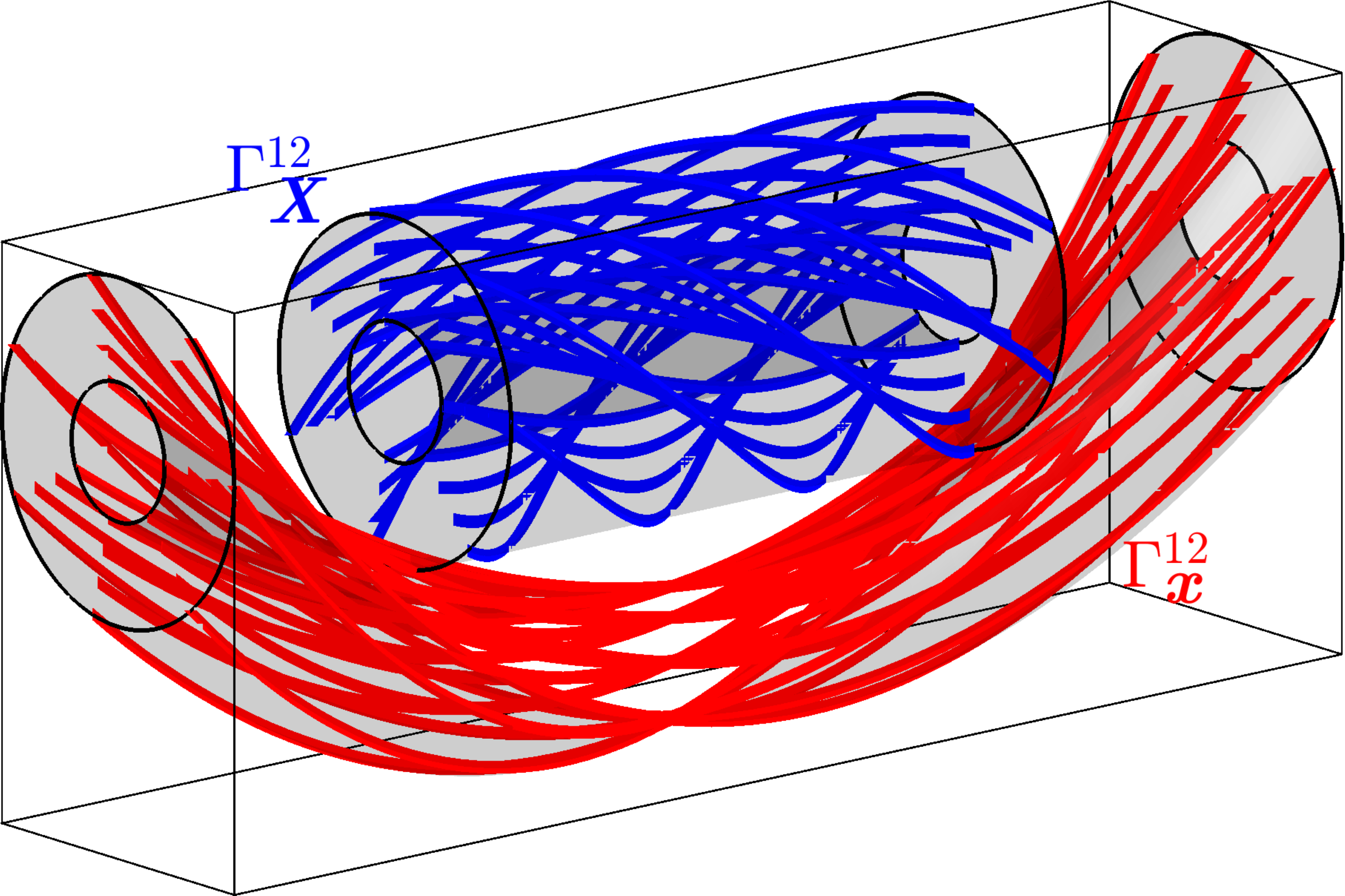}}

\caption{\label{fig:TC3_DomainDef}(a) The (un)deformed bulk domains $\Omega_{\vek X}$
(gray) and $\Omega_{\vek x}$ (blue), (b) highlights some of the decoupled,
embedded fibers in $\vek\Gamma_{\!\!\vek X}^{12}$ (blue) and $\vek\Gamma_{\!\!\vek x}^{12}$
(red).}
\end{figure}

For the next test case, two level-set functions are introduced,
\begin{align*}
\phi_{1}\left(\vek X\right) & =\mathrm{atan2}\left(Z,X\right)+\frac{\pi}{10}\cdot Y+2\pi\cdot k,\text{with }k\in\mathbb{N}:0\leq\phi_{1}<2\pi,\\
\phi_{2}\left(\vek X\right) & =\sqrt{X^{2}+Z^{2}}.
\end{align*}
The undeformed bulk domain $\Omega_{\vek X}$ is a tube centered around
the $Y$-axis, length $L=10$, inner radius $r_{\mathrm{in}}=1$ and
outer radius $r_{\mathrm{out}}=2.5$, hence
\[
\Omega_{\vek X}=\left\{ \vek X:\,1\leq\phi_{2}(\vek X)\leq2.5,\;0\leq Y\leq10\right\} .
\]
The bulk domain $\Omega_{\vek X}$, selected isosurfaces of $\phi_{1}$
and $\phi_{2}$, and the implied fiber family $\vek\Gamma_{\!\!\vek X}^{12}$
are seen in Fig.~\ref{fig:TC3_Setup}. The fibers are looking like
spirals in the tube undergoing a rotation of $180^{\circ}$ from one
side of the tube to the other. Note that in this test case, the bulk
domain does \emph{not} feature any mechanical properties on its own,
i.e., there is no three-dimensional solid associated to the bulk.
The fibers are composed of different materials: the compressible St.\,Venant--Kirchhoff
solid and the incompressible Neo-Hooke, Mooney--Rivlin, and 3-parameter
Ogden solids from Section \ref{XX_MaterialParameters}. They are loaded
by a body force of $\vek F_{\vek\Gamma_{\!12}}=\left[0,0,-0.1\;\si{\mega\newton}\right]^{\mathrm{T}}$.
The fibers are fixed on the two ends of the tube: there, displacements
are prescribed as $\vek u$=$\left[0,-5,0\right]$ at $Y=0$ and $\vek u$=$\left[0,5,0\right]$
at $Y=10$ .

\begin{table}
\centering%
\begin{tabular}{|l|r|}
\hline 
fiber material & $\Pi_{\vek\Gamma_{\!12}}$ in $\MNm$\tabularnewline
\hline 
\hline 
compr.~St.~Venant & $74.5386895350$\tabularnewline
\hline 
incompr.~Neo-Hooke & $44.5805459425$\tabularnewline
\hline 
incompr.~Mooney--Rivlin & $45.4154163003$\tabularnewline
\hline 
incompr.~Ogden & $46.2600497374$\tabularnewline
\hline 
\end{tabular}\caption{\label{tab:TC3_RefValues}Reference values for the stored elastic
energy $\Pi_{\vek\Gamma_{\!12}}\!\left(\vek u\right)$ for test case
3 with different fiber materials.}
\end{table}

\begin{figure}
\centering

\subfigure[convergence in $\epsRes$]{\includegraphics[width=0.45\textwidth]{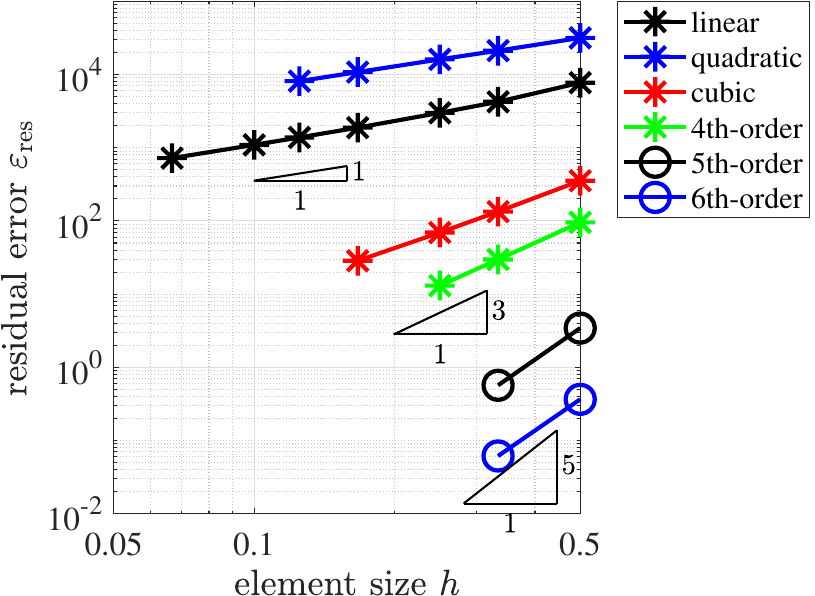}}\hfill\subfigure[convergence in $\epsEnergy$]{\includegraphics[width=0.45\textwidth]{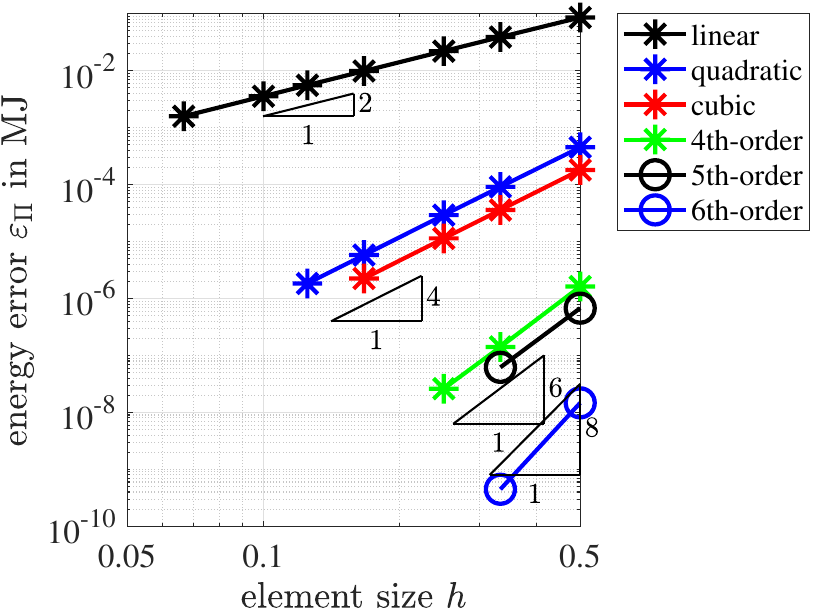}}

\caption{\label{fig:TC3_ResConv}Convergence results for test case 3; (a) convergence
in $\epsRes$ and (b) in $\epsEnergy$.}
\end{figure}

The (un)deformed configurations $\Omega_{\vek X}$ and $\Omega_{\vek x}$
are shown in Fig.~\ref{fig:TC3_DomainDef}(a), and for selected,
embedded fibers in (b). It is seen that the implied fibers are completely
decoupled and behave independently, each hanging in the form of a
catenary. Due to the special shape of the undeformed fibers it happens
that when they are in the deformed state, they all go through a straight
line in $Z$-direction at $X=0$, $Y=5$, see again Fig.~\ref{fig:TC3_DomainDef}.
It is clear that such a deformed configuration would be mechanically
impossible if some three-dimensional bulk material were present. Reference
values for the stored elastic energy for different fiber materials
are given in Table \ref{tab:TC3_RefValues}. Convergence results for
fibers composed of the incompressible Neo-Hooke material are plotted
in Fig.~\ref{fig:TC3_ResConv}, being representative for the convergence
behaviour of the other materials as well. Optimal convergence rates
are obtained in $\epsRes$ and $\epsEnergy$. It is noteworthy that
in the presence of a three-dimensional bulk material, for the same
boundary conditions, optimal convergence rates could \emph{not} be
expected when fixing a three-dimensional body on two opposite sides,
freely hanging inbetween.

\section{Conclusions\label{X_Conclusions}}

A general framework for the continuous embedding of one or more fiber
families in three-dimensional solids is proposed in a finite deformation
context. Pairs of level-set functions implicitly define the geometry
of each fiber family by intersections of their level sets. They also
provide the tangential differential operators required to formulate
the mechanics along the fibers, combining classical finite strain
theory with tangential differential calculus. Both bulk and fibers
are modeled as hyperelastic, and each fiber family admits independent
constitutive parameters. Mechanical quantities such as stress and
strain tensors are defined for the bulk and fibers, respectively.
The coupled bulk-fiber model is posed in strong and (discretized)
weak form, readily suitable for tailored finite element analyses.

The numerical results highlight the relation between discretely and
continuously embedding fibers and confirm optimal convergence rates.
It is also demonstrated that if the bulk domain is purely geometric
without assigning mechanical properties (i.e., no bulk material is
present), the model naturally reduces to the simultaneous analysis
of individual, decoupled fibers inside the bulk. The test cases may
serve as benchmarks, giving reference values for the stored elastic
energies to facilitate verifications.

The generality of the framework makes it applicable to materials and
structures whose anisotropic response is governed by embedded fibers,
including fiber\nobreakdash-reinforced composites, biomaterials, textiles,
and wood. Future work will address additional physics and modeling
features---such as imperfect bonding, viscoelastic or damageable
fibers, fiber-fiber interaction and contact, parameter identification---alongside
experimental validations in different applications.

\addcontentsline{toc}{section}{\refname}

\end{document}